\documentclass[reprint,amsfonts,amssymb,amsmath,showkeys,pra,nofootinbib, superscriptaddress,twocolumn,longbibliography,aps]{revtex4-2}

\usepackage[utf8]{inputenc}    
\usepackage[T1]{fontenc}
\usepackage{microtype}
\usepackage[english]{babel}
\usepackage{csquotes}           
\usepackage{xspace}             
\usepackage[left=16mm,right=16mm,top=35mm,columnsep=15pt,
            marginparwidth=2cm]{geometry}
\usepackage{placeins}           
\usepackage{adjustbox}
\usepackage{amsthm}
\usepackage{thmtools}
\usepackage{mathtools}          
\usepackage{physics}                                          
\usepackage[makeroom]{cancel}
\usepackage{bm}                
\usepackage{bbm}                
\usepackage{dsfont}             
\usepackage{mathrsfs}    

\usepackage{xcolor}
\usepackage{graphicx}
\usepackage{tikz}
\tikzset{every picture/.style=remember picture}  

\usepackage[normalem]{ulem}    
\usepackage[shortlabels]{enumitem}
\usepackage{lipsum}             

\usepackage[linesnumbered,ruled,vlined]{algorithm2e}
\SetKwInput{kwInit}{Init}

\usepackage[toc,page]{appendix}

\usepackage{changes}

\usepackage[colorlinks=true,citecolor=blue,linkcolor=magenta,
            pdfusetitle]{hyperref}

\usepackage{tikz}
\usetikzlibrary{arrows.meta}
\RequirePackage{amsmath}
\RequirePackage{tikz}
\usetikzlibrary{arrows.meta,backgrounds,fit}

\definecolor{samplerBlue}{HTML}{3566A8}
\definecolor{samplerTeal}{HTML}{008779}
\definecolor{samplerGold}{HTML}{BE7B25}
\definecolor{samplerInk}{HTML}{263745}

\tikzset{
  sampler/bit/.style={circle,draw=samplerInk,fill=white,line width=.55pt,
    minimum size=5.2mm,inner sep=0pt,font=\small},
  sampler/latent/.style={rounded corners=1pt,line width=.65pt,
    minimum width=6.5mm,minimum height=4.8mm,inner sep=0pt,font=\small},
  sampler/block/.style={rounded corners=3pt,line width=.45pt,
    dash pattern=on 1.7pt off 1.3pt,inner sep=2pt},
  sampler/link/.style={draw=samplerInk,line width=.65pt}
}

\newcommand{\BridgeSamplerGraph}{%
  \begin{tikzpicture}[x=1cm,y=1cm]
    \foreach \i/\x/\y in {5/.55/.40,6/0/-.28,4/1.1/-.28}
      \node[sampler/bit,draw=samplerTeal,fill=samplerTeal!7]
        (b\i) at (\x,\y) {$X_{\i}$};
    \foreach \i/\x/\y in {1/2.7/.68,2/2.15/0,3/3.25/0}
      \node[sampler/bit,draw=samplerBlue,fill=samplerBlue!7]
        (b\i) at (\x,\y) {$X_{\i}$};
    \foreach \i/\x/\y in {8/4.85/.40,7/4.3/-.28,9/5.4/-.28}
      \node[sampler/bit,draw=samplerGold,fill=samplerGold!9]
        (b\i) at (\x,\y) {$X_{\i}$};
    \begin{scope}[on background layer]
      \node[sampler/block,draw=samplerTeal!70,fill=samplerTeal!3,
        fit=(b4)(b5)(b6)] {};
      \node[sampler/block,draw=samplerBlue!70,fill=samplerBlue!3,
        fit=(b1)(b2)(b3)] {};
      \node[sampler/block,draw=samplerGold!75,fill=samplerGold!4,
        fit=(b7)(b8)(b9)] {};
    \end{scope}
    \foreach \i/\j in {1/2,1/3,2/3,4/5,4/6,5/6,7/8,7/9,8/9}
      \draw[draw=samplerInk!50,line width=.45pt] (b\i) -- (b\j);
    \draw[sampler/link] (b4) -- node[above=1pt,font=\scriptsize,
      inner sep=0pt] {$h_{24}$} (b2);
    \draw[sampler/link] (b3) -- node[above=1pt,font=\scriptsize,
      inner sep=0pt] {$h_{37}$} (b7);
    \node[text=samplerTeal,font=\small,inner sep=0pt] at (.55,-.83) {$B_2$};
    \node[text=samplerBlue,font=\small,inner sep=0pt] at (2.7,-.55) {$B_1$};
    \node[text=samplerGold,font=\small,inner sep=0pt] at (4.85,-.83) {$B_3$};
  \end{tikzpicture}%
}

\newcommand{\LatentSamplerGraph}{%
  \begin{tikzpicture}[x=.88cm,y=1cm]
    \node[sampler/latent,draw=samplerBlue,fill=samplerBlue!10]
      (g1) at (1.2,.95) {$g_1$};
    \node[sampler/latent,draw=samplerGold,fill=samplerGold!13]
      (g2) at (3.8,.95) {$g_2$};
    \foreach \i in {1,...,6}
      \node[sampler/bit,fill=samplerBlue!4]
        (y\i) at ({\i-1},0) {$Y_{\i}$};
    \begin{scope}[on background layer]
      \foreach \i in {1,...,6}{
        \draw[-{Stealth[length=1mm,width=.7mm]},draw=samplerBlue!80,
          line width=.45pt] (g1.south) -- (y\i.north);
        \draw[-{Stealth[length=1mm,width=.7mm]},draw=samplerGold!85,
          line width=.45pt] (g2.south) -- (y\i.north);
      }
    \end{scope}
  \end{tikzpicture}%
}

\definecolor{paperPurple}{HTML}{3B2E5D}
\definecolor{paperBlue}{HTML}{357DA3}
\definecolor{paperTeal}{HTML}{60CEAC}

\newtheorem{theorem}{Theorem}
\newtheorem{lemma}{Lemma}
\newtheorem{corollary}{Corollary}
\newtheorem{proposition}{Proposition}

\newtheorem{definition}{Definition}

\makeatletter
\newcommand{\appendixcontents}{%
  \begingroup
  \let\app@saved@contentsline\contentsline
  \let\contentsline\@gobblefour
  \def\appendix@toc{\let\contentsline\app@saved@contentsline}%
  \let\l@subsubsection\@gobbletwo
  \renewcommand{\tocname}{Appendix contents}%
  \tableofcontents
  \endgroup
}
\makeatother

\newcommand{\panelref}[2]{\hyperref[#1]{\ref*{#1}#2}}

\newcommand{\Var}{{\rm Var}}

\newcommand{\X}{\text{X}}

\renewcommand{\geq}{\geqslant}
\renewcommand{\leq}{\leqslant}

\def\be{\begin{equation}}
\def\ee{\end{equation}}
\def\te{\end{equation}}
\def\beq{\begin{equation}}
\def\eeq{\end{equation}}
\def\ba{\begin{eqnarray}}
\def\bea{\begin{eqnarray}}
\def\ea{\end{eqnarray}}
\def\eea{\end{eqnarray}}
\def\tea{\end{eqnarray}}

\def\bs{\begin{split}}          
\def\e{\end{split}}

\makeatletter
\renewcommand\onecolumngrid{
  \do@columngrid{one}{\@ne}
  \def\set@footnotewidth{\onecolumngrid}
  \def\footnoterule{\kern-6pt\hrule width 1.5in\kern6pt}
}
\renewcommand\twocolumngrid{
  \def\footnoterule{
    \dimen@\skip\footins\divide\dimen@\thr@@
    \kern-\dimen@\hrule width.5in\kern\dimen@}
  \do@columngrid{mlt}{\tw@}
}

\makeatother

\newtheorem*{jfremark*}{Remark}
\newtheorem*{jfintuition*}{Intuition}
\newtheorem*{jfexample*}{Example}

\begin{document}

\preprint{APS/123-QED}

\title{Train classically, deploy classically: spoofing quantum generative modeling?}

\author{Giulio Crognaletti}
\thanks{These authors contributed equally to this work.}
\affiliation{Department of Physics, University of Helsinki, FI-00014 Helsinki, Finland}

\author{Joachim Favre}
\thanks{These authors contributed equally to this work.}
\affiliation{Institute of Physics, \'Ecole Polytechnique F\'ed\'erale de Lausanne (EPFL), CH-1015 Lausanne, Switzerland}
\affiliation{Centre for Quantum Science and Engineering, \'Ecole Polytechnique F\'ed\'erale de Lausanne (EPFL), CH-1015 Lausanne, Switzerland}
\affiliation{Department of Computer Science, Princeton University, Princeton, NJ, USA}

\author{Mattia Robbiano}
\affiliation{Department of Physics, University of Helsinki, FI-00014 Helsinki, Finland}

\author{Cenk T\"uys\"uz}
\affiliation{European Organisation for Nuclear Research (CERN), 1211 Geneva, Switzerland}

\author{Mario Herrero-Gonzalez}
\affiliation{School of Informatics, University of Edinburgh, 10 Crichton Street, Edinburgh EH8 9AB, United Kingdom}

\author{Manuel S. Rudolph}
\affiliation{Institute of Physics, \'Ecole Polytechnique F\'ed\'erale de Lausanne (EPFL), CH-1015 Lausanne, Switzerland}
\affiliation{Centre for Quantum Science and Engineering, \'Ecole Polytechnique F\'ed\'erale de Lausanne (EPFL), CH-1015 Lausanne, Switzerland}

\author{Ricard Puig}
\affiliation{Institute of Physics, \'Ecole Polytechnique F\'ed\'erale de Lausanne (EPFL), CH-1015 Lausanne, Switzerland}
\affiliation{Centre for Quantum Science and Engineering, \'Ecole Polytechnique F\'ed\'erale de Lausanne (EPFL), CH-1015 Lausanne, Switzerland}

\author{Zolt\'an Zimbor\'as}
\thanks{These senior authors contributed equally to this work.}
\affiliation{Department of Physics, University of Helsinki, FI-00014 Helsinki, Finland}
\affiliation{HUN-REN Wigner Research Centre for Physics, Budapest, Hungary}

\author{Zo\"e Holmes}
\thanks{These senior authors contributed equally to this work.}
\affiliation{Institute of Physics, \'Ecole Polytechnique F\'ed\'erale de Lausanne (EPFL), CH-1015 Lausanne, Switzerland}
\affiliation{Centre for Quantum Science and Engineering, \'Ecole Polytechnique F\'ed\'erale de Lausanne (EPFL), CH-1015 Lausanne, Switzerland}

\date{\today}

\begin{abstract}
“Train classically, deploy quantumly” generative modeling promises the best of both worlds by combining efficient classical training at scale with classically hard quantum sampling. Recent works have reported large, classically trained quantum generative models while arguing that quantum hardware is still needed to sample from them. 
Here we develop classical samplers to spoof these models. We produce approximate samples from a trained 784-qubit IQP circuit, and 805 mode Boson sampler, with small estimated maximum mean discrepancy (MMD). Moreover, our sampler produces convincing images from data moments but poorer ones from trained-circuit moments, hinting that the training of the quantum models may not have succeeded.  
Our practical implementation is supported by a formal classical sampling algorithm with polynomial time guarantees in terms of the MMD.
By contrast, we show that for generalized losses targeting selected moments, even low-order ones, sampling from a distribution that reproduces these moments can be computationally hard under standard complexity-theoretic assumptions.
 We conclude by discussing the prospects for quantum advantage left by our results and highlighting questions of generalization for future work.
\end{abstract}

\maketitle

\section{Introduction}

\begin{figure*}[!t]
    \centering \input{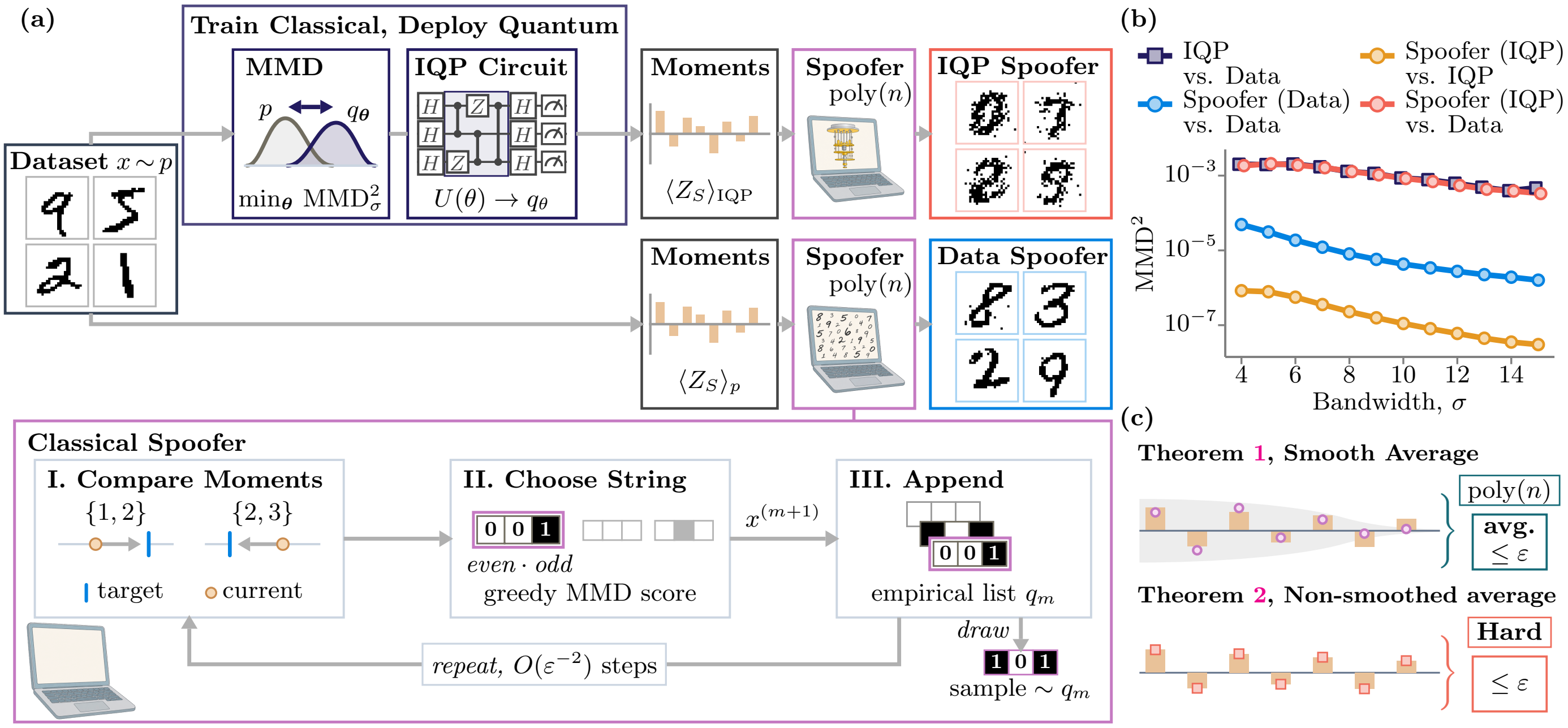}
    \caption{\textbf{Classical sampling from accessible moments.}
(a) Classical samplers applied to moments of a trained 784-qubit IQP circuit or directly to data moments. The inset illustrates the provable construction, which builds a synthetic list of strings. The displayed digits come from the practical Bernoulli-mixture heuristic.
(b) Estimated squared MMD versus kernel bandwidth. The sampler--circuit discrepancy is much smaller than the circuit--data discrepancy.
(c) Theorem~1 guarantees polynomial-time sampling at fixed MMD accuracy for $\sigma^2=\Theta(n)$, given sufficiently accurate access to low-order moments from the trained circuit. Theorem~2 establishes hardness when access is restricted to \textit{selected} low-order moments and the loss targets them.}
    \label{fig:schematic}
\end{figure*}

``Train classically, deploy quantumly'' (TCDQ) approaches to quantum generative modeling have attracted growing interest~\cite{recio2025train,bako2025fermionic,  kolarovszki2026generative, kurkin2026universality,tuysuz2026quantum, herrerogonzalez2026}.
Classical training offers efficient gradient evaluation through backpropagation and access to widely available computational resources. Quantum deployment then takes advantage of the inherently probabilistic nature of quantum measurement, which directly produces samples from the trained model. The hope for a computational advantage is supported by hardness results showing that, under standard complexity-theoretic assumptions, even approximately sampling from certain quantum output distributions is classically hard~\cite{bremner2016average,oszmaniec2022fermion,quesada2018gaussian,mhiri2026boson, kolarovszki2026general}.

The key is that evaluating the correlations needed for training can be easier than sampling from the full model distribution. For instantaneous quantum polynomial-time (IQP) circuits, commuting gates allow output parity expectations to be estimated by averaging over random classical bit strings~\cite{recio2025train}. Fermionic Born machines combine fermionic linear optics with non-Gaussian input states whose low-order occupation correlations remain classically accessible~\cite{bako2025fermionic}. In Gaussian bosonic Born machines, photon-number parity correlations can be computed from the mean field and covariance matrix~\cite{kolarovszki2026generative}.

These accessible correlations allow the maximum mean discrepancy (MMD)~\cite{gretton2012kernel} and its gradients to be estimated without drawing samples from the quantum circuit. This has enabled entirely classical training of IQP models with up to 1,000 qubits~\cite{recio2025train} and Gaussian bosonic models with up to 805 modes~\cite{kolarovszki2026generative}. These works then argue that we cannot attempt to sample from the resulting trained models without quantum hardware.

However, two questions remain about whether quantum hardware is actually needed to sample from these trained models.
First, the relevant sampling-hardness results~\cite{bremner2016average,oszmaniec2022fermion,quesada2018gaussian} concern the total variation distance (TVD), whereas the MMD objective used for training is generally dominated by averages of low-order moments. A classical sampler could therefore potentially reproduce the correlations emphasized by the training loss while sidestepping hardness restrictions by remaining far in total variation distance. Second, hardness results concern asymptotic circuit families, either in the worst case~\cite{bremner2011classical} or over specified random ensembles~\cite{bremner2016average,oszmaniec2022fermion}. They do not establish hardness for the particular circuits produced by training or at the moderate sizes currently considered. 

In this paper, we explore \textit{spoofing} classically trained quantum generative models, in the sense of using their circuit descriptions to generate classical samples that are approximately indistinguishable from ideal circuit samples under the MMD used to train and test the model. %whose training and test MMD losses match or improve on those expected from ideal circuit samples.
Concretely, we show that classical samplers can approximate the output distributions of TCDQ models in MMD, through both a provable construction and a practical heuristic. We start by presenting a polynomial-time classical algorithm that uses the moments of the trained quantum circuit to sample from a distribution close to the target Born distribution in MMD. The guarantee holds at any fixed accuracy with bandwidth $\sigma^2 \sim n$, provided that all parity expectations up to a sufficiently high but fixed order can be estimated to inverse-polynomial additive accuracy. However, it has a large exponent, that grows with the target accuracy, making it impractical.

We then adapt this construction into a more practical heuristic by replacing the point masses it uses with product Bernoulli distributions and optimizing all components jointly. We assess its performance numerically on both the original data and the trained IQP and bosonic models. We find that the estimated squared MMD between the spoofer and the trained circuit stays below $10^{-6}$ with the error only slightly larger when applied directly to the data.
Moreover, when applied to the training data directly, our sampler generates visually convincing images. However, when applied to the large-scale classically trained quantum models, the images appear sub-par, hinting at the training not evidently having succeeded.

However, we also identify fundamental limits to both approaches when access is restricted to selected moments and the loss is modified. Concretely, we construct a generalized squared MMD on selected two- and four-bit correlations whose target values are exactly known, and show that efficient classical sampling to sufficiently small constant loss would solve a hard approximate coloring problem~\cite{guruswami2013improved}. Thus, low-order correlations can define hard sampling tasks when the loss emphasizes particular moments. Of course, an efficient quantum sampler would solve the same coloring problem, so this construction does not by itself establish a quantum advantage. Nonetheless, it clarifies the limitations of our spoofing claims and prompts the question of whether losses targeting problem-specific correlations could support a separation between classical training and quantum deployment.

\section{Framework}
\label{sec:framework}

Generative modeling aims to learn a distribution from data and then generate new samples from it. Given samples from an unknown distribution $p_{\mathrm{data}}$ on $n$-bit strings, we consider a quantum Born machine that prepares a parameterized state $\rho_\theta$ and measures it to obtain a binary output. To accommodate different readouts, we associate each output $x$ with a positive measurement operator $E_x$, where $\sum_x E_x=\mathbb I$. The output probabilities are
\begin{equation}
    p_\theta(x)=\operatorname{Tr}(\rho_\theta E_x),
    \qquad x\in\{0,1\}^n.
    \label{eq:framework-born-rule}
\end{equation}
This includes computational-basis readout for qubit models and photon-number parity readout for bosonic models. Under TCDQ approaches~\cite{recio2025train,bako2025fermionic,kolarovszki2026generative}, one optimizes $\theta$ using classical computations and then executes the trained circuit on quantum hardware to generate samples.

To evaluate the training loss without quantum samples, the standard approach is to compare correlations in the model and data~\cite{rudolph2023trainability,recio2025train,herrero2025born}. A parity expectation measures the difference between the probabilities of observing an even or an odd number of ones in a chosen subset of bits. More precisely, for a distribution $p$ and a subset $S\subseteq[n]=\{1,\ldots,n\}$, we write
\begin{equation}
    \mu_p(S)=\mathbb{E}_{x\sim p}\!\left[(-1)^{\sum_{j\in S}x_j}\right].
    \label{eq:framework-parities}
\end{equation}
The data parities are estimated by averaging over the training set.
For qubit computational-basis measurements, $E_x=|x\rangle\langle x|$, and these parity expectations are the familiar Pauli-$Z$ correlators,
\begin{equation}
    \mu_{p_\theta}(S)
    = \left\langle \prod_{j\in S} Z_j \right\rangle_{\rho_\theta}
    = \operatorname{Tr}\!\left(\rho_\theta \prod_{j\in S} Z_j\right).
    \label{eq:framework-pauli-correlators}
\end{equation}

The squared MMD combines these comparisons into a single loss by averaging the squared differences between model and data parity expectations. Matching every parity expectation would reproduce the full distribution. The kernel determines how strongly each correlation contributes to the loss. For the Gaussian kernel $K_\sigma(x,y)=\exp[-\|x-y\|_2^2/(2\sigma^2)]$, we have~\cite{rudolph2023trainability,lerch2026iqp}
\begin{equation}
    \begin{aligned}
    \mathcal{L}(\theta)&=\mathrm{MMD}_\sigma^2(p_\theta,p_{\mathrm{data}})\\
    &=\sum_{S\subseteq[n]}w_\sigma(S)\bigl[\mu_{p_\theta}(S)-\mu_{p_{\mathrm{data}}}(S)\bigr]^2,
    \end{aligned}
    \label{eq:framework-mmd}
\end{equation}
where $w_\sigma(S)=a_\sigma^{|S|}(1-a_\sigma)^{n-|S|}$ and $a_\sigma=(1-e^{-1/(2\sigma^2)})/2$.
The bandwidth $\sigma$ controls which orders of correlation the loss emphasizes with increasing $\sigma$ emphasising lower order correlations and as $\sigma\to 0$ all correlators receive equal weight. When $\sigma^2=\Theta(n)$, the average subset size remains $O(1)$ as $n$ grows. Thus, at any fixed accuracy, it suffices to retain correlations up to an order that depends on the desired accuracy but is independent of $n$. In practice, one can estimate the loss by sampling subsets according to $w_\sigma(S)$ and averaging the squared differences between model and data parity expectations.

While general quantum generative models~\cite{liu2018differentiable,benedetti2019generative,coyle2020born,kyriienko2024protocols,tuysuz2024learning, demidik2025expressive, demidik2025sample} do not admit classically efficient moment estimation, several TCDQ architectures~\cite{recio2025train,bako2025fermionic,kolarovszki2026generative,kurkin2026universality,kurkin2025universality,huang2026spectral,ballo2026classical,banks2026qudit} provide classical access to the required model parities and their derivatives. Here we focus on the following two: IQP circuits and Gaussian bosonic Born machines. 

\paragraph*{IQP circuits.}
IQP circuits~\cite{shepherd2009temporally} prepare $U_\theta|0^n\rangle$, where $U_\theta=\exp(i\sum_A\theta_A X_A)$ and $X_A=\prod_{j\in A}X_j$ is a product of Pauli-$X$ operators. The rotations commute, and computational-basis measurement produces the output bits. Each parity expectation can be expressed as an average of bounded functions of uniformly random classical bit strings~\cite{recio2025train}. This gives Monte Carlo estimates in time polynomial in the circuit size and inverse additive error.

\paragraph*{Gaussian bosonic Born machines.}
Gaussian bosonic Born machines prepare an optical state from vacuum using trainable displacements, squeezers, and interferometers~\cite{kolarovszki2026generative}. We consider parity readout, which maps even photon counts to zero and odd counts to one. Once the state's mean vector and covariance matrix are computed, a parity expectation on $k$ modes can be evaluated from their corresponding entries in $O(k^3)$ time.

In TCDQ approaches, the trained circuit is then run on quantum hardware to generate samples. The hope is that this sampling step provides a quantum advantage despite the entirely classical training. This hope is supported by conditional hardness results for approximate sampling in TVD from suitable circuit ensembles and readouts~\cite{bremner2016average,oszmaniec2022fermion,quesada2018gaussian,kolarovszki2026generative}.

However, these hardness results concern a different notion of accuracy from the MMD used during training which only sees low order correlations. This prompts the question of whether a classical sampler could reproduce samples from the circuit at least to the low-order MMD accuracy that the model has been trained on. In fact, this is the sense in which we use ``spoofing'' throughout this work. That from the circuit description we can generate samples that the training or test losses (i.e., computed with the MMD) cannot distinguish from ideal samples drawn from the Born distribution of the corresponding circuit.
It leaves open the possibility that the two sets of samples could perform very differently on other losses, which, however, may not be accessible in the classical training stage. 

Under this definition, our objective is to minimize the MMD to the trained quantum circuit, spoofing the circuit rather than solving the underlying generative modeling task from the training data. Established classical generative models are designed to train directly on data and generate high-quality samples (i.e., matching circuit parities is not the goal). Each classical sampler we develop in this work is instead tailored for efficient and precise learning from parity expectations, allowing us to scale to large numbers of qubits and modes and obtain stable estimates down to small MMD values.

\section{Classical Deployment}
\label{sec:classical-deployment}

We now ask whether the moments available during classical training also suffice for classical deployment. Once the circuit parameters $\theta$ are fixed, our goal is to use classical estimates of its parity expectations to generate complete bit strings whose distribution $q$ is close to $p_\theta$ in MMD. We first give an algorithm with a provable accuracy guarantee and then adapt its construction into a practical sampler for large trained models.

\subsection{A Polynomial-time Classical Sampling Algorithm}
\label{subsec:guaranteed-deployment}

Here we show that for the low order MMD (i.e., $\sigma^2=\Theta(n)$) we can construct and sample from a distribution $q$ satisfying $\mathrm{MMD}_\sigma(p_\theta,q)\le\varepsilon$ in time polynomial in $n$ for any prescribed fixed $\varepsilon>0$. The construction uses only sufficiently accurate estimates of the circuit's low-order parity expectations. 
The algorithm and its proof appear in Appendix~\ref{jf:sec-apdx:problem-is-in-p}.

\begin{theorem}[Classical deployment at fixed accuracy (informal)]
\label{thm:classical-deployment}
Fix an accuracy $\varepsilon>0$ independently of $n$ and a Gaussian kernel with $\sigma^2=\Theta(n)$. Let $p$ be a distribution on $\{0,1\}^n$. Suppose all parity expectations $\mu_p(S)$ through a sufficiently high fixed order $|S|\le k$ can be estimated classically to sufficiently accurate inverse-polynomial additive precision in polynomial time. Then a classical algorithm can construct a sampler with output distribution $q$ satisfying
\begin{equation}
    \mathrm{MMD}_\sigma(p,q)\le\varepsilon
    \label{eq:guaranteed-deployment}
\end{equation}
in time polynomial in $n$. The cutoff $k$ and the polynomial runtime exponent depend on $\varepsilon$.
\end{theorem}

Crucially, our algorithm and guarantee allow us to prescribe the MMD error with respect to the trained circuit itself, in contrast to several `trivial' sampling strategies. For example, consider a sampler that draws uniformly from a training set of $N$ independent examples. 
Simply resampling these samples reproduces the circuit to within its discrepancy from the data, up to a correction of order $N^{-1/2}$ with high probability. This illustrates how a sampler can achieve small MMD while generating only previously observed strings and so having zero generalization power. In Appendix~\ref{jf:sec:uniform}, we present another `trivial' sampler by showing how uniform random bits can also achieve small MMD for \textit{certain} targets. In contrast, for any fixed $\varepsilon>0$, our construction above guarantees $\mathrm{MMD}_\sigma(p_\theta,q)\le\varepsilon$ in polynomial time for every target with the required moment access. Thus, even though resampling the training data or generating uniform random bits can yield a smaller asymptotic loss under some hypotheses, this algorithm unconditionally approximates the circuit to an arbitrarily small fixed tolerance.

In Appendix~\ref{sec-apdx:arguments-against-naive-algorithms}, we show that a naive implementation of two tempting approaches to constructing a sampler from low-order moments cannot generically be guaranteed to yield samples with low MMD to the target distribution: truncating the Fourier expansion and sampling small blocks of parities independently. The algorithm behind Theorem~\ref{thm:classical-deployment} instead builds a synthetic distribution that matches the low-order marginals of the target distribution, one bit string at a time, using the correlations it still needs to match to guide the choice of the next string.
For example, if two bits agree less often in our distribution than the circuit predicts, we favor adding a string in which they agree. Each string affects many correlations at once, so we balance these preferences using the same weights as the MMD. Once the set of bit strings is built, we generate a sample by drawing one of its entries uniformly at random.

More precisely, we start from one arbitrary string. After $m$ entries, the synthetic data set has the distribution
\begin{equation}
    q_m(x)=\frac{1}{m}\sum_{r=1}^{m}\delta_{x^{(r)}}(x),
    \label{eq:guaranteed-list-sampler}
\end{equation}
where $\delta_y$ is a point mass at $y$ and entries may repeat. To choose entry $m+1$, we compare the estimated target parities $\widehat\mu_p(S)$ with the empirical parities $\mu_{q_m}(S)$ through order $k$. 
We score each candidate by how well its parities compensate for these discrepancies, weighting each subset as in the MMD. This greedy rule is related to the Frank--Wolfe method~\cite{jaggi2013revisiting}.

The challenge is to find a good string among the $2^n$ possibilities. When $\sigma^2=\Theta(n)$, correlations up to a fixed order suffice at fixed accuracy, and the Gaussian kernel spreads the weight at each order evenly across all subsets of that size. This allows a classical algorithm to find a string with a nearly optimal score in time polynomial in $n$~\cite{arora1999polynomial}.
It follows that given sufficiently accurate estimates of the target correlations, $O(\varepsilon^{-2})$ strings suffice to achieve an MMD of at most $\varepsilon$, regardless of the number of bits. 

The algorithm presented here is strictly polynomial in $n$ but the runtime exponent grows extremely fast as we ask for higher accuracy and so we do not expect it to be practical. We therefore develop a heuristic that replaces each fixed string by a distribution over independently drawn bits and fits the bit probabilities for all entries jointly.

\subsection{Large-Scale Practical Implementation}
\label{subsec:practical-deployment}

\begin{figure}[t]
\centering
\includegraphics[width=\linewidth]{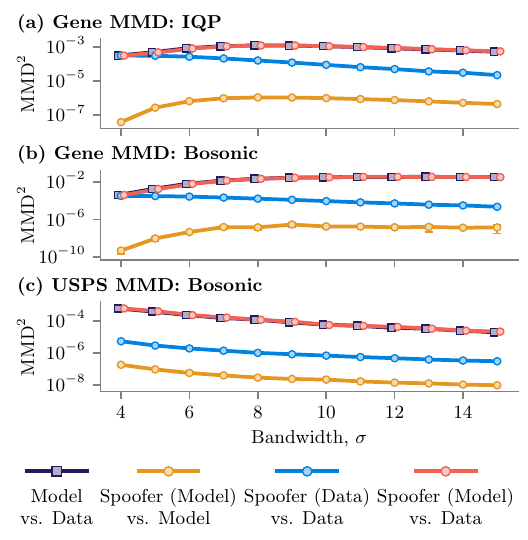}
\caption{\textbf{Classical spoofing of IQP and Gaussian bosonic models.}
Estimated MMD$^2$ as a function of the bandwidth $\sigma$ for (a) an IQP circuit trained on genomic data, (b) a Gaussian bosonic model trained on genomic data, and (c) a Gaussian bosonic model trained on USPS digits.
Each panel compares the trained quantum model, the data spoofer, and the model spoofer with the data. The yellow curve compares the model spoofer directly with the quantum model.
}
\label{fig:MMDs}
\end{figure}

Our practical sampler replaces the sum of point masses in Eq.~\eqref{eq:guaranteed-list-sampler} with an equally weighted sum of product distributions. Each component $r$ now allows the bits of a fixed string to fluctuate independently, with probability $p_{jr}=\Pr(X_j=1\mid R=r)$ of setting bit $j$ to one, where $R$ tells us which component was chosen. Writing $P$ for the collection of these probabilities, this mixture of product Bernoulli distributions is
\begin{equation}
    q_P(x)=\frac{1}{m}\sum_{r=1}^{m}\prod_{j=1}^{n}p_{jr}^{x_j}(1-p_{jr})^{1-x_j}.
    \label{eq:practical-mixture}
\end{equation}
The original point masses are recovered by making every bit deterministic by assigning probability one to its prescribed value. Allowing bit probabilities strictly between zero and one lets each component generate multiple strings. Although the bits are independent within each component, the shared choice of component allows the mixture to represent correlations.

To sample from the mixture, we first choose a component $r$ uniformly at random and then draw its bits independently. The model stores $nm$ probabilities, and generating one sample takes $O(n)$ operations once these probabilities are available.
The mixture also gives direct access to the parity expectations needed for training. Within component $r$, bit $j$ has mean parity $1-2p_{jr}$. Independence within the component turns a parity expectation into a product of these factors (details in Appendix~\ref{sec:emp_spoofer}), and averaging over components gives
\begin{equation}
    \mu_{q_P}(S)=\frac{1}{m}\sum_{r=1}^{m}\prod_{j\in S}(1-2p_{jr}).
    \label{eq:practical-parities}
\end{equation}
This expression is exact and differentiable, with evaluation cost $O(m|S|)$ for a nonempty subset $S$. Thus, both the loss and its gradients can be evaluated without drawing samples from the mixture.

\begin{figure*}[t]
\centering
\includegraphics[width=\linewidth]{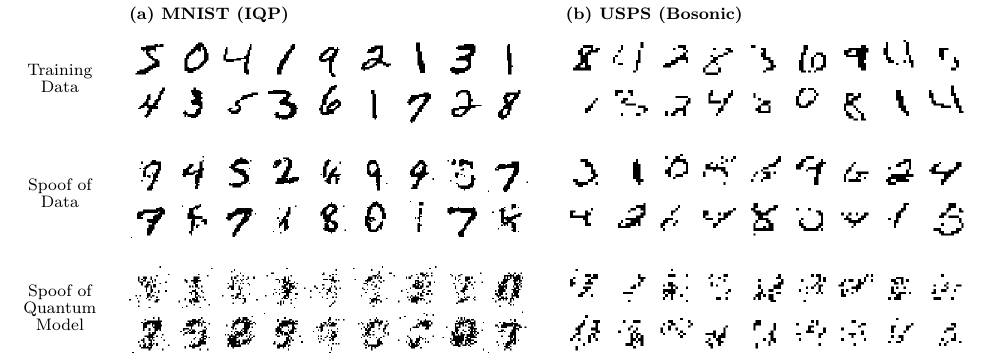}
\caption{\textbf{Digit samples from classical spoofers of IQP and Gaussian bosonic models.}
(a) Binarized MNIST digits for the 784-qubit IQP circuit.
(b) Binarized USPS digits for the 256-mode Gaussian bosonic model.
In each panel, the top row shows training data. The middle and bottom rows show samples from the Bernoulli classical spoofer of Sec.~\ref{subsec:practical-deployment} applied to the parity moments of the data and of the trained quantum circuit, respectively.}
\label{fig:digits}
\end{figure*}

We consider four quantum circuit targets: IQP circuits trained on MNIST and genomic data~\cite{recio2025train}, and Gaussian bosonic models trained on USPS digits and genomic data~\cite{kolarovszki2026generative}.
We first sanity check our sampler by applying it directly to the training data used in the original works, and then move on to applying it to the moments of the trained circuits.

In the following, we provide a brief summary of our model choices, and we refer to Appendix~\ref{sec:training} for details on the training procedure.
To keep the bit probabilities in their allowed range, we parameterize them as $p_{jr}=(1+e^{-\lambda_{jr}})^{-1}$ with unconstrained real parameters $\lambda_{jr}$ and consider a total of $m=10{,}000$ components. 
We initialize the probabilities near the target’s one-bit marginals, adding small random perturbations to break the symmetry between components $r=1,\dots, m$.
For each bandwidth, we estimate $\mathrm{MMD}_\sigma^2(q_P,p_\theta)$ from a batch of $5{,}000$ subsets sampled according to $w_\sigma(S)$, extracted from a pool of $1{,}000{,}000$ precomputed target parity expectations.
At each update, we draw a batch from this pool and average the squared differences between the mixture and target moments. We then estimate the gradient via backpropagation of the batch loss, and update all components jointly. We first fit low-order correlations, then progressively decrease the bandwidth $\sigma$ to emphasize higher-order ones.

Applied to the data moments themselves, our algorithm generates visibly convincing images of digits (see Fig.~\ref{fig:digits}), and its estimated squared MMD relative to the data lies at or below that of the trained circuits across the tested bandwidths (see Fig.~\ref{fig:MMDs}).
We cautiously interpret these observations as evidence that the algorithm is performing reliably.

Now we move to the trained circuits. For all four circuits, the target parity expectations at the retained orders can be computed exactly. For the IQP circuits this costs $O(2^{|S|}|S|n)$ per subset, which is exponential in the order but not in $n$, and for the bosonic models $O(|S|^3)$ per subset once the mean vector and covariance matrix of the state are known. This removes noise from estimating the target moments in both training and testing.
To assess the sampler, we evaluate its MMD using an independently generated test pool of $200{,}000$ randomly sampled parity subsets.
We find that the estimated squared MMD between the spoofer and the trained circuit stays below $10^{-6}$ for all four targets on the test pool, including at bandwidths not used during training (see Fig.~\ref{fig:schematic}(b) and Fig.~\ref{fig:MMDs}). The discrepancy between the spoofer and the data is larger, but closely follows that between the trained circuit and the data, with the corresponding curves predominantly overlapping.

A visual demonstration of our samples from the circuits and how they compare to our algorithm applied to the data itself is shown in Fig.~\ref{fig:digits}. Our diagnostics appear to indicate that we have successfully matched the low-order moments of the circuits, and we are capable of generating images recognizable as digits when applied to the data set directly. However, applied to the circuits, our algorithm often draws samples with almost recognizable but noisy content, which we suggest \textit{likely} reflect limitations in the trained circuits' fit to the data, not that of our sampler.
However, we emphasize that samples from the true underlying quantum distributions could differ from the ones we have drawn, through correlations not captured well by the MMD, and so could theoretically look better.

To check whether this behavior depends on our choice of sampler, we repeat the comparison with a tree-based Bayesian sampler in Appendix~\ref{app:bayesian-sampler}. This method generates bits sequentially from conditional probabilities inferred from the target moments. It shows the same qualitative behavior for MNIST. For all four targets, its estimated squared MMD to the circuit is smaller than the circuit's discrepancy from its training data across the tested bandwidths and it produces more convincing digits when applied directly to the data than to the circuit.

\section{Hardness Claims}
\label{sec:glimpses-of-hope}

Theorem~\ref{thm:classical-deployment} does not establish that every loss built from classically accessible moments admits efficient classical deployment. 
In particular, the classical construction at the core of it uses more than just a set of low order of the relevant correlations, it also uses access to all moments through the cutoff and the smooth distribution of the Gaussian weights. In particular, when $\sigma^2=\Theta(n)$, every term of a fixed order $r$ has weight $O(n^{-r})$. This washing out of the fine grained detail makes searching for each new string amenable to polynomial-time additive approximation~\cite{arora1999polynomial}. A loss that concentrates its weight on selected correlations could be harder.

To study such losses, we replace the Gaussian weights in Eq.~\eqref{eq:framework-mmd} by uniform weights on a selected family $\mathcal S=\{S_1,\ldots,S_\ell\}$ of $\ell=\operatorname{poly}(n)$ subsets. Let $\tau_1,\ldots,\tau_\ell$ be jointly realizable targets. That is, some distribution $p$ on $\{0,1\}^n$ satisfies $\mu_p(S_i)=\tau_i$ for every $i$. The resulting generalized squared MMD is
\begin{equation}
    L_{\mathcal S}(q)=\frac{1}{\ell}\sum_{i=1}^{\ell}\bigl[\mu_q(S_i)-\tau_i\bigr]^2.
    \label{eq:selected-moment-loss}
\end{equation}
The sampler receives only the subsets and their target values and its task is to produce a distribution with small loss.

\begin{theorem}[Hardness of matching selected correlations]
\label{thm:selected-moment-hardness}
There is a constant $a_0>0$ such that, unless $\mathrm{NP}\subseteq\mathrm{RP}$, no randomized polynomial-time algorithm can, for every such input, sample from a distribution $q$ satisfying $L_{\mathcal S}(q)<a_0$. 
This holds even when $|S_i| \in \{2, 4\}$ and $\tau_i= -1/3$ $\forall$ $i$.
\end{theorem}

The hardness follows by reduction from approximate graph coloring. We encode the four colors using two bits per vertex and, for each edge, select two two-bit parities and one four-bit parity that test whether its endpoints have the same color. For a four-colorable graph, uniformly permuting the four color labels of any fixed proper coloring gives a distribution in which every selected parity expectation equals $-1/3$. Thus, the target moments are known exactly without having to find a coloring. A sufficiently small generalized MMD then implies that a sample has few monochromatic edges with constant probability. Since this property can be checked efficiently, a polynomial-time sampler would yield a randomized polynomial-time algorithm for the hard approximate four-coloring problem, implying $\mathrm{NP}\subseteq\mathrm{RP}$~\cite{guruswami2013improved}. See Appendix~\ref{app:moment-matching-hardness} for more details.

The restriction to supplied moments is important for interpreting the contrast between Theorem~\ref{thm:selected-moment-hardness} and Theorem~\ref{thm:classical-deployment}. For the distribution obtained by relabeling one fixed coloring, the first-bit parity of any vertex pair is $1$ if the vertices have the same color and $-1/3$ otherwise. Access to these moments for \textit{all} pairs, including nonedges, would reveal the color classes and allow efficient classical sampling. If/how such limited access to moments can arise naturally in generative modeling remains open.

\section{Discussion}
\label{sec:discussion}

Our numerical results show that the moments used for classical training can also support practical classical approximations of large quantum generative models. Our practical sampler achieves estimated squared MMD of order $10^{-6}$ or smaller for all four targets, comprising IQP circuits trained on MNIST and genomic data and Gaussian bosonic models trained on USPS and genomic data. These small discrepancies persist on independently sampled test parities, including at bandwidths not used during training. Across all four targets, the sampler--circuit discrepancy is orders of magnitude smaller than the circuit--data discrepancy. A tree-based Bayesian sampler provides a separate check, again approximating each circuit more closely in MMD than the circuit fits its training data. Moreover, applying the Bernoulli mixtures directly to data moments gives a lower MMD with the data and more coherent MNIST and USPS digits. These comparisons suggest that the larger MMD from the data primarily reflects the trained quantum models' fit, with little additional discrepancy introduced by our classical samplers.

Theorem~\ref{thm:classical-deployment} backs up our numerical findings by establishing that classical approximation in the MMD is possible in polynomial time beyond the particular models tested numerically. Concretely, when $\sigma^2=\Theta(n)$, sufficiently accurate classical estimates of all parity expectations through a fixed cutoff allow a classical sampler to achieve any prescribed fixed MMD accuracy in polynomial time. Crucially, in contrast to trivial samplers (see Appendix~\ref{sec-apdx:arguments-against-naive-algorithms}) this result holds unconditionally to arbitrary constant precision. However, small MMD error can coexist with large total variation distance, the metric underlying the relevant sampling-hardness results~\cite{bremner2016average,oszmaniec2022fermion}. Our results therefore leave room for differences between classical and quantum samples that the training loss does not resolve. The practical question is whether those differences improve performance on a generative task.

Theorem~\ref{thm:selected-moment-hardness} places a limit on the scope of Theorem~\ref{thm:classical-deployment} by showing that the possibility of efficient classical sampling depends on both the choice of loss and which moments are accessible. In particular, when access is restricted to selected two- and four-bit moments, producing samples that approximately match them can already be computationally hard, as shown by a reduction from approximate graph coloring. However, an efficient quantum sampler would solve the same hard coloring problem, so this construction limits the scope of our spoofing claims without establishing a quantum advantage. 

The open challenge is thus to identify efficiently preparable quantum models that can be trained classically and sampled quantumly, yet whose loss remains difficult for a classical sampler to match given the moments available during training. This motivates choosing the dataset and loss together, so that the correlations emphasized by training reflect the task~\cite{sahin2026}. For example, recent results on the quantum approximate optimization algorithm (QAOA)~\cite{montanaro2024quantum} suggest that TCDQ optimization algorithms can outperform all the known classical ones for specific problems. Furthermore, a provable quantum–classical separation in approximate optimization has recently been established using decoded quantum interferometry (DQI) in an oracle setting~\cite{kramer2026provable}. 

Most fundamentally, we have attempted to sidestep the massive can of worms in the room that is generalization in generative modeling.  Generalization remains difficult to understand even in classical generative modeling, and the TCDQ setting is no exception.
Our practical comparisons do arguably offer some empirical hints here. Namely, both classical sampling methods (the Bernoulli approach in the main text and the tree-based approach in the appendices) often produce scattered pixels or broken strokes when applied to circuit moments, while fitting directly to data moments gives more coherent digits.
This potentially reflects limitations of the correlations learned by the circuit.
However, these are a limited set of examples and even for these we cannot rule out with certainty that samples from hardware might be better. 

Thus the ultimate arbiter here can only be quantum hardware. 
We need to sample the trained circuits on quantum hardware and benchmark them against classical spoofers, and actual state of the art classical generative models, on the same tasks. The comparison should also measure the time required to prepare each sampler and generate samples of comparable quality. Quantum hardware, at least without the overhead of error correction, could on some platforms offer a practical advantage through rapid sample generation even where efficient classical approximation is possible~\cite{madsen2022quantum}.

\section{Acknowledgments}
We thank Joseph Bowles for helpful discussions (and for gracefully putting up with us).
CT is supported by CERN through the CERN Quantum Technology Initiative. 
MHG acknowledges support from the UK Engineering and Physical Sciences Research Council (EPSRC) through grant EP/W524384/1.
RP acknowledges support from the SNF Quantum Flagship Replacement Scheme (Grant No. 215933).
MR gratefully acknowledge the financial support of the Finnish Foundation for Technology Promotion.
MR, GC and ZZ acknowledge the financial support of the Research Council of Finland through the Finnish Quantum Flagship project (358878, University of Helsinki).
ZH acknowledges support from the Sandoz Family Foundation-Monique de Meuron program for Academic Promotion. 

\section*{AI disclosure}
The authors acknowledge the use of generative AI tools (Claude Opus 5.5, ChatGPT 5 and 6, \ldots). They were used to improve existing results, write scientific code, iterate on early variant of the manuscript, and to proof read. All AI-assisted content was reviewed, verified, and revised by the authors, who take full responsibility for the content of this work.

\bibliography{quantum, references}

%apsrev4-2.bst 2019-01-14 (MD) hand-edited version of apsrev4-1.bst
%Control: key (0)
%Control: author (8) initials jnrlst
%Control: editor formatted (1) identically to author
%Control: production of article title (0) allowed
%Control: page (0) single
%Control: year (1) truncated
%Control: production of eprint (0) enabled
\begin{thebibliography}{41}%
\makeatletter
\providecommand \@ifxundefined [1]{%
 \@ifx{#1\undefined}
}%
\providecommand \@ifnum [1]{%
 \ifnum #1\expandafter \@firstoftwo
 \else \expandafter \@secondoftwo
 \fi
}%
\providecommand \@ifx [1]{%
 \ifx #1\expandafter \@firstoftwo
 \else \expandafter \@secondoftwo
 \fi
}%
\providecommand \natexlab [1]{#1}%
\providecommand \enquote  [1]{``#1''}%
\providecommand \bibnamefont  [1]{#1}%
\providecommand \bibfnamefont [1]{#1}%
\providecommand \citenamefont [1]{#1}%
\providecommand \href@noop [0]{\@secondoftwo}%
\providecommand \href [0]{\begingroup \@sanitize@url \@href}%
\providecommand \@href[1]{\@@startlink{#1}\@@href}%
\providecommand \@@href[1]{\endgroup#1\@@endlink}%
\providecommand \@sanitize@url [0]{\catcode `\\12\catcode `\$12\catcode `\&12\catcode `\#12\catcode `\^12\catcode `\_12\catcode `\%12\relax}%
\providecommand \@@startlink[1]{}%
\providecommand \@@endlink[0]{}%
\providecommand \url  [0]{\begingroup\@sanitize@url \@url }%
\providecommand \@url [1]{\endgroup\@href {#1}{\urlprefix }}%
\providecommand \urlprefix  [0]{URL }%
\providecommand \Eprint [0]{\href }%
\providecommand \doibase [0]{https://doi.org/}%
\providecommand \selectlanguage [0]{\@gobble}%
\providecommand \bibinfo  [0]{\@secondoftwo}%
\providecommand \bibfield  [0]{\@secondoftwo}%
\providecommand \translation [1]{[#1]}%
\providecommand \BibitemOpen [0]{}%
\providecommand \bibitemStop [0]{}%
\providecommand \bibitemNoStop [0]{.\EOS\space}%
\providecommand \EOS [0]{\spacefactor3000\relax}%
\providecommand \BibitemShut  [1]{\csname bibitem#1\endcsname}%
\let\auto@bib@innerbib\@empty
%</preamble>
\bibitem [{\citenamefont {Recio-Armengol}\ \emph {et~al.}(2025)\citenamefont {Recio-Armengol}, \citenamefont {Ahmed},\ and\ \citenamefont {Bowles}}]{recio2025train}%
  \BibitemOpen
  \bibfield  {author} {\bibinfo {author} {\bibfnamefont {E.}~\bibnamefont {Recio-Armengol}}, \bibinfo {author} {\bibfnamefont {S.}~\bibnamefont {Ahmed}},\ and\ \bibinfo {author} {\bibfnamefont {J.}~\bibnamefont {Bowles}},\ }\bibfield  {title} {\bibinfo {title} {Train on classical, deploy on quantum: scaling generative quantum machine learning to a thousand qubits},\ }\bibfield  {journal} {\bibinfo  {journal} {arXiv preprint arXiv:2503.02934}\ }\href {https://doi.org/10.48550/arXiv.2503.02934} {10.48550/arXiv.2503.02934} (\bibinfo {year} {2025})\BibitemShut {NoStop}%
\bibitem [{\citenamefont {Bak{\'o}}\ \emph {et~al.}(2025)\citenamefont {Bak{\'o}}, \citenamefont {Kolarovszki},\ and\ \citenamefont {Zimbor{\'a}s}}]{bako2025fermionic}%
  \BibitemOpen
  \bibfield  {author} {\bibinfo {author} {\bibfnamefont {B.}~\bibnamefont {Bak{\'o}}}, \bibinfo {author} {\bibfnamefont {Z.}~\bibnamefont {Kolarovszki}},\ and\ \bibinfo {author} {\bibfnamefont {Z.}~\bibnamefont {Zimbor{\'a}s}},\ }\bibfield  {title} {\bibinfo {title} {{Fermionic Born Machines: Classical training of quantum generative models based on Fermion Sampling}},\ }\bibfield  {journal} {\bibinfo  {journal} {arXiv preprint arXiv:2511.13844}\ }\href {https://doi.org/10.48550/arXiv.2511.13844} {10.48550/arXiv.2511.13844} (\bibinfo {year} {2025})\BibitemShut {NoStop}%
\bibitem [{\citenamefont {Kolarovszki}\ \emph {et~al.}(2026{\natexlab{a}})\citenamefont {Kolarovszki}, \citenamefont {Bak{\'o}}, \citenamefont {Oszmaniec}, \citenamefont {Oh},\ and\ \citenamefont {Zimbor{\'a}s}}]{kolarovszki2026generative}%
  \BibitemOpen
  \bibfield  {author} {\bibinfo {author} {\bibfnamefont {Z.}~\bibnamefont {Kolarovszki}}, \bibinfo {author} {\bibfnamefont {B.}~\bibnamefont {Bak{\'o}}}, \bibinfo {author} {\bibfnamefont {M.}~\bibnamefont {Oszmaniec}}, \bibinfo {author} {\bibfnamefont {C.}~\bibnamefont {Oh}},\ and\ \bibinfo {author} {\bibfnamefont {Z.}~\bibnamefont {Zimbor{\'a}s}},\ }\bibfield  {title} {\bibinfo {title} {Generative modeling with gaussian boson sampling: classically trainable bosonic born machines},\ }\bibfield  {journal} {\bibinfo  {journal} {arXiv preprint arXiv:2603.11195}\ }\href {https://doi.org/10.48550/arXiv.2603.11195} {10.48550/arXiv.2603.11195} (\bibinfo {year} {2026}{\natexlab{a}})\BibitemShut {NoStop}%
\bibitem [{\citenamefont {Kurkin}\ \emph {et~al.}(2026)\citenamefont {Kurkin}, \citenamefont {Chabaud}, \citenamefont {Kolarovszki}, \citenamefont {Bak{\'o}}, \citenamefont {Zimbor{\'a}s},\ and\ \citenamefont {Dunjko}}]{kurkin2026universality}%
  \BibitemOpen
  \bibfield  {author} {\bibinfo {author} {\bibfnamefont {A.}~\bibnamefont {Kurkin}}, \bibinfo {author} {\bibfnamefont {U.}~\bibnamefont {Chabaud}}, \bibinfo {author} {\bibfnamefont {Z.}~\bibnamefont {Kolarovszki}}, \bibinfo {author} {\bibfnamefont {B.}~\bibnamefont {Bak{\'o}}}, \bibinfo {author} {\bibfnamefont {Z.}~\bibnamefont {Zimbor{\'a}s}},\ and\ \bibinfo {author} {\bibfnamefont {V.}~\bibnamefont {Dunjko}},\ }\bibfield  {title} {\bibinfo {title} {Universality of classically trainable, quantum-deployed boson-sampling generative models},\ }\bibfield  {journal} {\bibinfo  {journal} {arXiv preprint arXiv:2603.11014}\ }\href {https://doi.org/https://arxiv.org/abs/2603.11014} {https://arxiv.org/abs/2603.11014} (\bibinfo {year} {2026})\BibitemShut {NoStop}%
\bibitem [{\citenamefont {T{\"u}ys{\"u}z}\ \emph {et~al.}(2026)\citenamefont {T{\"u}ys{\"u}z}, \citenamefont {Kyriienko},\ and\ \citenamefont {Grossi}}]{tuysuz2026quantum}%
  \BibitemOpen
  \bibfield  {author} {\bibinfo {author} {\bibfnamefont {C.}~\bibnamefont {T{\"u}ys{\"u}z}}, \bibinfo {author} {\bibfnamefont {O.}~\bibnamefont {Kyriienko}},\ and\ \bibinfo {author} {\bibfnamefont {M.}~\bibnamefont {Grossi}},\ }\bibfield  {title} {\bibinfo {title} {{Quantum Fourier Generative Models Trainable at Large Scale}},\ }\bibfield  {journal} {\bibinfo  {journal} {arXiv preprint arXiv:2606.28483}\ }\href {https://doi.org/10.48550/arXiv.2606.28483} {10.48550/arXiv.2606.28483} (\bibinfo {year} {2026})\BibitemShut {NoStop}%
\bibitem [{\citenamefont {Herrero-Gonzalez}\ \emph {et~al.}(2026)\citenamefont {Herrero-Gonzalez}, \citenamefont {Kashefi},\ and\ \citenamefont {Doosti}}]{herrerogonzalez2026}%
  \BibitemOpen
  \bibfield  {author} {\bibinfo {author} {\bibfnamefont {M.}~\bibnamefont {Herrero-Gonzalez}}, \bibinfo {author} {\bibfnamefont {E.}~\bibnamefont {Kashefi}},\ and\ \bibinfo {author} {\bibfnamefont {M.}~\bibnamefont {Doosti}},\ }\bibfield  {title} {\bibinfo {title} {Classically trained quantum generative models with shared training and fine tuning for quantum matter},\ }\bibfield  {journal} {\bibinfo  {journal} {arXiv preprint arXiv:2611.26577}\ }\href {https://doi.org/10.48550/arXiv.2611.26577} {10.48550/arXiv.2611.26577} (\bibinfo {year} {2026})\BibitemShut {NoStop}%
\bibitem [{\citenamefont {Bremner}\ \emph {et~al.}(2016)\citenamefont {Bremner}, \citenamefont {Montanaro},\ and\ \citenamefont {Shepherd}}]{bremner2016average}%
  \BibitemOpen
  \bibfield  {author} {\bibinfo {author} {\bibfnamefont {M.~J.}\ \bibnamefont {Bremner}}, \bibinfo {author} {\bibfnamefont {A.}~\bibnamefont {Montanaro}},\ and\ \bibinfo {author} {\bibfnamefont {D.~J.}\ \bibnamefont {Shepherd}},\ }\bibfield  {title} {\bibinfo {title} {{Average-Case Complexity Versus Approximate Simulation of Commuting Quantum Computations}},\ }\href {https://doi.org/10.1103/PhysRevLett.117.080501} {\bibfield  {journal} {\bibinfo  {journal} {Physical Review Letters}\ }\textbf {\bibinfo {volume} {117}},\ \bibinfo {pages} {080501} (\bibinfo {year} {2016})}\BibitemShut {NoStop}%
\bibitem [{\citenamefont {Oszmaniec}\ \emph {et~al.}(2022)\citenamefont {Oszmaniec}, \citenamefont {Dangniam}, \citenamefont {Morales},\ and\ \citenamefont {Zimboras}}]{oszmaniec2022fermion}%
  \BibitemOpen
  \bibfield  {author} {\bibinfo {author} {\bibfnamefont {M.}~\bibnamefont {Oszmaniec}}, \bibinfo {author} {\bibfnamefont {N.}~\bibnamefont {Dangniam}}, \bibinfo {author} {\bibfnamefont {M.~E.}\ \bibnamefont {Morales}},\ and\ \bibinfo {author} {\bibfnamefont {Z.}~\bibnamefont {Zimboras}},\ }\bibfield  {title} {\bibinfo {title} {{Fermion Sampling: A Robust Quantum Computational Advantage Scheme Using Fermionic Linear Optics and Magic Input States}},\ }\href {https://doi.org/10.1103/PRXQuantum.3.020328} {\bibfield  {journal} {\bibinfo  {journal} {PRX Quantum}\ }\textbf {\bibinfo {volume} {3}},\ \bibinfo {pages} {020328} (\bibinfo {year} {2022})}\BibitemShut {NoStop}%
\bibitem [{\citenamefont {Quesada}\ \emph {et~al.}(2018)\citenamefont {Quesada}, \citenamefont {Arrazola},\ and\ \citenamefont {Killoran}}]{quesada2018gaussian}%
  \BibitemOpen
  \bibfield  {author} {\bibinfo {author} {\bibfnamefont {N.}~\bibnamefont {Quesada}}, \bibinfo {author} {\bibfnamefont {J.~M.}\ \bibnamefont {Arrazola}},\ and\ \bibinfo {author} {\bibfnamefont {N.}~\bibnamefont {Killoran}},\ }\bibfield  {title} {\bibinfo {title} {Gaussian boson sampling using threshold detectors},\ }\href {https://doi.org/10.1103/PhysRevA.98.062322} {\bibfield  {journal} {\bibinfo  {journal} {Physical Review A}\ }\textbf {\bibinfo {volume} {98}},\ \bibinfo {pages} {062322} (\bibinfo {year} {2018})}\BibitemShut {NoStop}%
\bibitem [{\citenamefont {Mhiri}\ \emph {et~al.}(2026)\citenamefont {Mhiri}, \citenamefont {Thomas}, \citenamefont {Monbroussou}, \citenamefont {Chabaud}, \citenamefont {Holmes},\ and\ \citenamefont {Kashefi}}]{mhiri2026boson}%
  \BibitemOpen
  \bibfield  {author} {\bibinfo {author} {\bibfnamefont {H.}~\bibnamefont {Mhiri}}, \bibinfo {author} {\bibfnamefont {H.}~\bibnamefont {Thomas}}, \bibinfo {author} {\bibfnamefont {L.}~\bibnamefont {Monbroussou}}, \bibinfo {author} {\bibfnamefont {U.}~\bibnamefont {Chabaud}}, \bibinfo {author} {\bibfnamefont {Z.}~\bibnamefont {Holmes}},\ and\ \bibinfo {author} {\bibfnamefont {E.}~\bibnamefont {Kashefi}},\ }\bibfield  {title} {\bibinfo {title} {Boson sampling beyond the dilute regime: second moments and anti-concentration},\ }\bibfield  {journal} {\bibinfo  {journal} {arXiv preprint arXiv:2604.14323}\ }\href {https://doi.org/10.48550/arXiv.2604.14323} {10.48550/arXiv.2604.14323} (\bibinfo {year} {2026})\BibitemShut {NoStop}%
\bibitem [{\citenamefont {Kolarovszki}\ \emph {et~al.}(2026{\natexlab{b}})\citenamefont {Kolarovszki}, \citenamefont {Kaposi}, \citenamefont {Zimbor{\'a}s},\ and\ \citenamefont {Oszmaniec}}]{kolarovszki2026general}%
  \BibitemOpen
  \bibfield  {author} {\bibinfo {author} {\bibfnamefont {Z.}~\bibnamefont {Kolarovszki}}, \bibinfo {author} {\bibfnamefont {{\'A}.}~\bibnamefont {Kaposi}}, \bibinfo {author} {\bibfnamefont {Z.}~\bibnamefont {Zimbor{\'a}s}},\ and\ \bibinfo {author} {\bibfnamefont {M.}~\bibnamefont {Oszmaniec}},\ }\bibfield  {title} {\bibinfo {title} {General framework for anticoncentration and linear cross-entropy benchmarking in photonic quantum advantage experiments},\ }\bibfield  {journal} {\bibinfo  {journal} {arXiv preprint arXiv:2604.15258}\ }\href {https://doi.org/10.48550/arXiv.2604.15258} {10.48550/arXiv.2604.15258} (\bibinfo {year} {2026}{\natexlab{b}})\BibitemShut {NoStop}%
\bibitem [{\citenamefont {Gretton}\ \emph {et~al.}(2012)\citenamefont {Gretton}, \citenamefont {Borgwardt}, \citenamefont {Rasch}, \citenamefont {Sch{\"o}lkopf},\ and\ \citenamefont {Smola}}]{gretton2012kernel}%
  \BibitemOpen
  \bibfield  {author} {\bibinfo {author} {\bibfnamefont {A.}~\bibnamefont {Gretton}}, \bibinfo {author} {\bibfnamefont {K.~M.}\ \bibnamefont {Borgwardt}}, \bibinfo {author} {\bibfnamefont {M.~J.}\ \bibnamefont {Rasch}}, \bibinfo {author} {\bibfnamefont {B.}~\bibnamefont {Sch{\"o}lkopf}},\ and\ \bibinfo {author} {\bibfnamefont {A.}~\bibnamefont {Smola}},\ }\bibfield  {title} {\bibinfo {title} {{A Kernel Two-Sample Test}},\ }\href {https://jmlr.org/papers/v13/gretton12a.html} {\bibfield  {journal} {\bibinfo  {journal} {The Journal of Machine Learning Research}\ }\textbf {\bibinfo {volume} {13}},\ \bibinfo {pages} {723} (\bibinfo {year} {2012})}\BibitemShut {NoStop}%
\bibitem [{\citenamefont {Bremner}\ \emph {et~al.}(2011)\citenamefont {Bremner}, \citenamefont {Jozsa},\ and\ \citenamefont {Shepherd}}]{bremner2011classical}%
  \BibitemOpen
  \bibfield  {author} {\bibinfo {author} {\bibfnamefont {M.~J.}\ \bibnamefont {Bremner}}, \bibinfo {author} {\bibfnamefont {R.}~\bibnamefont {Jozsa}},\ and\ \bibinfo {author} {\bibfnamefont {D.~J.}\ \bibnamefont {Shepherd}},\ }\bibfield  {title} {\bibinfo {title} {Classical simulation of commuting quantum computations implies collapse of the polynomial hierarchy},\ }\href {https://royalsocietypublishing.org/doi/abs/10.1098/rspa.2010.0301} {\bibfield  {journal} {\bibinfo  {journal} {Proceedings of the Royal Society A: Mathematical, Physical and Engineering Sciences}\ }\textbf {\bibinfo {volume} {467}},\ \bibinfo {pages} {459} (\bibinfo {year} {2011})}\BibitemShut {NoStop}%
\bibitem [{\citenamefont {Guruswami}\ and\ \citenamefont {Sinop}(2013)}]{guruswami2013improved}%
  \BibitemOpen
  \bibfield  {author} {\bibinfo {author} {\bibfnamefont {V.}~\bibnamefont {Guruswami}}\ and\ \bibinfo {author} {\bibfnamefont {A.~K.}\ \bibnamefont {Sinop}},\ }\bibfield  {title} {\bibinfo {title} {Improved inapproximability results for maximum {$k$}-colorable subgraph},\ }\href {https://doi.org/10.4086/toc.2013.v009a011} {\bibfield  {journal} {\bibinfo  {journal} {Theory of Computing}\ }\textbf {\bibinfo {volume} {9}},\ \bibinfo {pages} {413} (\bibinfo {year} {2013})}\BibitemShut {NoStop}%
\bibitem [{\citenamefont {Rudolph}\ \emph {et~al.}(2024)\citenamefont {Rudolph}, \citenamefont {Lerch}, \citenamefont {Thanasilp}, \citenamefont {Kiss}, \citenamefont {Shaya}, \citenamefont {Vallecorsa}, \citenamefont {Grossi},\ and\ \citenamefont {Holmes}}]{rudolph2023trainability}%
  \BibitemOpen
  \bibfield  {author} {\bibinfo {author} {\bibfnamefont {M.~S.}\ \bibnamefont {Rudolph}}, \bibinfo {author} {\bibfnamefont {S.}~\bibnamefont {Lerch}}, \bibinfo {author} {\bibfnamefont {S.}~\bibnamefont {Thanasilp}}, \bibinfo {author} {\bibfnamefont {O.}~\bibnamefont {Kiss}}, \bibinfo {author} {\bibfnamefont {O.}~\bibnamefont {Shaya}}, \bibinfo {author} {\bibfnamefont {S.}~\bibnamefont {Vallecorsa}}, \bibinfo {author} {\bibfnamefont {M.}~\bibnamefont {Grossi}},\ and\ \bibinfo {author} {\bibfnamefont {Z.}~\bibnamefont {Holmes}},\ }\bibfield  {title} {\bibinfo {title} {Trainability barriers and opportunities in quantum generative modeling},\ }\href {https://doi.org/10.1038/s41534-024-00902-0} {\bibfield  {journal} {\bibinfo  {journal} {npj Quantum Information}\ }\textbf {\bibinfo {volume} {10}},\ \bibinfo {pages} {116} (\bibinfo {year} {2024})}\BibitemShut {NoStop}%
\bibitem [{\citenamefont {Herrero-Gonzalez}\ \emph {et~al.}(2025)\citenamefont {Herrero-Gonzalez}, \citenamefont {Coyle}, \citenamefont {McDowall}, \citenamefont {Grassie}, \citenamefont {Beentjes}, \citenamefont {Khamseh},\ and\ \citenamefont {Kashefi}}]{herrero2025born}%
  \BibitemOpen
  \bibfield  {author} {\bibinfo {author} {\bibfnamefont {M.}~\bibnamefont {Herrero-Gonzalez}}, \bibinfo {author} {\bibfnamefont {B.}~\bibnamefont {Coyle}}, \bibinfo {author} {\bibfnamefont {K.}~\bibnamefont {McDowall}}, \bibinfo {author} {\bibfnamefont {R.}~\bibnamefont {Grassie}}, \bibinfo {author} {\bibfnamefont {S.}~\bibnamefont {Beentjes}}, \bibinfo {author} {\bibfnamefont {A.}~\bibnamefont {Khamseh}},\ and\ \bibinfo {author} {\bibfnamefont {E.}~\bibnamefont {Kashefi}},\ }\bibfield  {title} {\bibinfo {title} {{The Born Ultimatum: Conditions for Classical Surrogation of Quantum Generative Models with Correlators}},\ }\bibfield  {journal} {\bibinfo  {journal} {arXiv preprint arXiv:2511.01845}\ }\href {https://doi.org/10.48550/arXiv.2511.01845} {10.48550/arXiv.2511.01845} (\bibinfo {year} {2025})\BibitemShut {NoStop}%
\bibitem [{\citenamefont {Lerch}\ \emph {et~al.}(2026)\citenamefont {Lerch}, \citenamefont {Bowles}, \citenamefont {Puig}, \citenamefont {Armengol}, \citenamefont {Holmes},\ and\ \citenamefont {Thanasilp}}]{lerch2026iqp}%
  \BibitemOpen
  \bibfield  {author} {\bibinfo {author} {\bibfnamefont {S.}~\bibnamefont {Lerch}}, \bibinfo {author} {\bibfnamefont {J.}~\bibnamefont {Bowles}}, \bibinfo {author} {\bibfnamefont {R.}~\bibnamefont {Puig}}, \bibinfo {author} {\bibfnamefont {E.}~\bibnamefont {Armengol}}, \bibinfo {author} {\bibfnamefont {Z.}~\bibnamefont {Holmes}},\ and\ \bibinfo {author} {\bibfnamefont {S.}~\bibnamefont {Thanasilp}},\ }\href {https://doi.org/10.48550/arXiv.2603.14576} {\bibinfo {title} {{IQP Born Machines under Data-dependent and Agnostic Initialization Strategies}}} (\bibinfo {year} {2026}),\ \Eprint {https://arxiv.org/abs/2603.14576} {arXiv:2603.14576} \BibitemShut {NoStop}%
\bibitem [{\citenamefont {Liu}\ and\ \citenamefont {Wang}(2018)}]{liu2018differentiable}%
  \BibitemOpen
  \bibfield  {author} {\bibinfo {author} {\bibfnamefont {J.-G.}\ \bibnamefont {Liu}}\ and\ \bibinfo {author} {\bibfnamefont {L.}~\bibnamefont {Wang}},\ }\bibfield  {title} {\bibinfo {title} {Differentiable learning of quantum circuit {Born machines}},\ }\href {https://doi.org/10.1103/PhysRevA.98.062324} {\bibfield  {journal} {\bibinfo  {journal} {Phys. Rev. A}\ }\textbf {\bibinfo {volume} {98}},\ \bibinfo {pages} {062324} (\bibinfo {year} {2018})}\BibitemShut {NoStop}%
\bibitem [{\citenamefont {Benedetti}\ \emph {et~al.}(2019)\citenamefont {Benedetti}, \citenamefont {Garcia-Pintos}, \citenamefont {Perdomo}, \citenamefont {Leyton-Ortega}, \citenamefont {Nam},\ and\ \citenamefont {Perdomo-Ortiz}}]{benedetti2019generative}%
  \BibitemOpen
  \bibfield  {author} {\bibinfo {author} {\bibfnamefont {M.}~\bibnamefont {Benedetti}}, \bibinfo {author} {\bibfnamefont {D.}~\bibnamefont {Garcia-Pintos}}, \bibinfo {author} {\bibfnamefont {O.}~\bibnamefont {Perdomo}}, \bibinfo {author} {\bibfnamefont {V.}~\bibnamefont {Leyton-Ortega}}, \bibinfo {author} {\bibfnamefont {Y.}~\bibnamefont {Nam}},\ and\ \bibinfo {author} {\bibfnamefont {A.}~\bibnamefont {Perdomo-Ortiz}},\ }\bibfield  {title} {\bibinfo {title} {A generative modeling approach for benchmarking and training shallow quantum circuits},\ }\href {https://doi.org/10.1038/s41534-019-0157-8} {\bibfield  {journal} {\bibinfo  {journal} {npj Quantum Information}\ }\textbf {\bibinfo {volume} {5}},\ \bibinfo {pages} {45} (\bibinfo {year} {2019})}\BibitemShut {NoStop}%
\bibitem [{\citenamefont {Coyle}\ \emph {et~al.}(2020)\citenamefont {Coyle}, \citenamefont {Mills}, \citenamefont {Danos},\ and\ \citenamefont {Kashefi}}]{coyle2020born}%
  \BibitemOpen
  \bibfield  {author} {\bibinfo {author} {\bibfnamefont {B.}~\bibnamefont {Coyle}}, \bibinfo {author} {\bibfnamefont {D.}~\bibnamefont {Mills}}, \bibinfo {author} {\bibfnamefont {V.}~\bibnamefont {Danos}},\ and\ \bibinfo {author} {\bibfnamefont {E.}~\bibnamefont {Kashefi}},\ }\bibfield  {title} {\bibinfo {title} {The {B}orn supremacy: quantum advantage and training of an {I}sing {B}orn machine},\ }\href {https://doi.org/10.1038/s41534-020-00288-9} {\bibfield  {journal} {\bibinfo  {journal} {npj Quantum Information}\ }\textbf {\bibinfo {volume} {6}},\ \bibinfo {pages} {60} (\bibinfo {year} {2020})}\BibitemShut {NoStop}%
\bibitem [{\citenamefont {Kyriienko}\ \emph {et~al.}(2024)\citenamefont {Kyriienko}, \citenamefont {Paine},\ and\ \citenamefont {Elfving}}]{kyriienko2024protocols}%
  \BibitemOpen
  \bibfield  {author} {\bibinfo {author} {\bibfnamefont {O.}~\bibnamefont {Kyriienko}}, \bibinfo {author} {\bibfnamefont {A.~E.}\ \bibnamefont {Paine}},\ and\ \bibinfo {author} {\bibfnamefont {V.~E.}\ \bibnamefont {Elfving}},\ }\bibfield  {title} {\bibinfo {title} {Protocols for trainable and differentiable quantum generative modeling},\ }\href {https://doi.org/10.1103/PhysRevResearch.6.033291} {\bibfield  {journal} {\bibinfo  {journal} {Physical Review Research}\ }\textbf {\bibinfo {volume} {6}},\ \bibinfo {pages} {033291} (\bibinfo {year} {2024})}\BibitemShut {NoStop}%
\bibitem [{\citenamefont {T{\"{u}}ys{\"{u}}z}\ \emph {et~al.}(2024)\citenamefont {T{\"{u}}ys{\"{u}}z}, \citenamefont {Demidik}, \citenamefont {Coopmans}, \citenamefont {Rinaldi}, \citenamefont {Croft}, \citenamefont {Haddad}, \citenamefont {Rosenkranz},\ and\ \citenamefont {Jansen}}]{tuysuz2024learning}%
  \BibitemOpen
  \bibfield  {author} {\bibinfo {author} {\bibfnamefont {C.}~\bibnamefont {T{\"{u}}ys{\"{u}}z}}, \bibinfo {author} {\bibfnamefont {M.}~\bibnamefont {Demidik}}, \bibinfo {author} {\bibfnamefont {L.}~\bibnamefont {Coopmans}}, \bibinfo {author} {\bibfnamefont {E.}~\bibnamefont {Rinaldi}}, \bibinfo {author} {\bibfnamefont {V.}~\bibnamefont {Croft}}, \bibinfo {author} {\bibfnamefont {Y.}~\bibnamefont {Haddad}}, \bibinfo {author} {\bibfnamefont {M.}~\bibnamefont {Rosenkranz}},\ and\ \bibinfo {author} {\bibfnamefont {K.}~\bibnamefont {Jansen}},\ }\bibfield  {title} {\bibinfo {title} {Learning to generate high-dimensional distributions with low-dimensional quantum boltzmann machines},\ }\bibfield  {journal} {\bibinfo  {journal} {arXiv preprint arXiv:2410.16363}\ }\href {https://doi.org/10.48550/arXiv.2410.16363} {10.48550/arXiv.2410.16363} (\bibinfo {year} {2024})\BibitemShut {NoStop}%
\bibitem [{\citenamefont {Demidik}\ \emph {et~al.}(2025{\natexlab{a}})\citenamefont {Demidik}, \citenamefont {T{\"u}ys{\"u}z}, \citenamefont {Piatkowski}, \citenamefont {Grossi},\ and\ \citenamefont {Jansen}}]{demidik2025expressive}%
  \BibitemOpen
  \bibfield  {author} {\bibinfo {author} {\bibfnamefont {M.}~\bibnamefont {Demidik}}, \bibinfo {author} {\bibfnamefont {C.}~\bibnamefont {T{\"u}ys{\"u}z}}, \bibinfo {author} {\bibfnamefont {N.}~\bibnamefont {Piatkowski}}, \bibinfo {author} {\bibfnamefont {M.}~\bibnamefont {Grossi}},\ and\ \bibinfo {author} {\bibfnamefont {K.}~\bibnamefont {Jansen}},\ }\bibfield  {title} {\bibinfo {title} {Expressive equivalence of classical and quantum restricted {B}oltzmann machines},\ }\href {https://www.nature.com/articles/s42005-025-02353-1} {\bibfield  {journal} {\bibinfo  {journal} {Communications Physics}\ }\textbf {\bibinfo {volume} {8}},\ \bibinfo {pages} {413} (\bibinfo {year} {2025}{\natexlab{a}})}\BibitemShut {NoStop}%
\bibitem [{\citenamefont {Demidik}\ \emph {et~al.}(2025{\natexlab{b}})\citenamefont {Demidik}, \citenamefont {T{\"u}ys{\"u}z}, \citenamefont {Grossi},\ and\ \citenamefont {Jansen}}]{demidik2025sample}%
  \BibitemOpen
  \bibfield  {author} {\bibinfo {author} {\bibfnamefont {M.}~\bibnamefont {Demidik}}, \bibinfo {author} {\bibfnamefont {C.}~\bibnamefont {T{\"u}ys{\"u}z}}, \bibinfo {author} {\bibfnamefont {M.}~\bibnamefont {Grossi}},\ and\ \bibinfo {author} {\bibfnamefont {K.}~\bibnamefont {Jansen}},\ }\bibfield  {title} {\bibinfo {title} {Sample-based training of quantum generative models},\ }\bibfield  {journal} {\bibinfo  {journal} {arXiv preprint arXiv:2511.11802}\ }\href {https://doi.org/10.48550/arXiv.2511.11802} {10.48550/arXiv.2511.11802} (\bibinfo {year} {2025}{\natexlab{b}})\BibitemShut {NoStop}%
\bibitem [{\citenamefont {Kurkin}\ \emph {et~al.}(2025)\citenamefont {Kurkin}, \citenamefont {Shen}, \citenamefont {Pielawa}, \citenamefont {Wang},\ and\ \citenamefont {Dunjko}}]{kurkin2025universality}%
  \BibitemOpen
  \bibfield  {author} {\bibinfo {author} {\bibfnamefont {A.}~\bibnamefont {Kurkin}}, \bibinfo {author} {\bibfnamefont {K.}~\bibnamefont {Shen}}, \bibinfo {author} {\bibfnamefont {S.}~\bibnamefont {Pielawa}}, \bibinfo {author} {\bibfnamefont {H.}~\bibnamefont {Wang}},\ and\ \bibinfo {author} {\bibfnamefont {V.}~\bibnamefont {Dunjko}},\ }\bibfield  {title} {\bibinfo {title} {Universality and kernel-adaptive training for classically trained, quantum-deployed generative models},\ }\href {https://arxiv.org/abs/2510.08476} {\bibfield  {journal} {\bibinfo  {journal} {arXiv preprint arXiv:2510.08476}\ } (\bibinfo {year} {2025})}\BibitemShut {NoStop}%
\bibitem [{\citenamefont {Huang}\ \emph {et~al.}(2026)\citenamefont {Huang}, \citenamefont {Maxwell}, \citenamefont {Belis}, \citenamefont {Peters}, \citenamefont {Pye},\ and\ \citenamefont {Bowles}}]{huang2026spectral}%
  \BibitemOpen
  \bibfield  {author} {\bibinfo {author} {\bibfnamefont {A.}~\bibnamefont {Huang}}, \bibinfo {author} {\bibfnamefont {W.}~\bibnamefont {Maxwell}}, \bibinfo {author} {\bibfnamefont {V.}~\bibnamefont {Belis}}, \bibinfo {author} {\bibfnamefont {E.}~\bibnamefont {Peters}}, \bibinfo {author} {\bibfnamefont {S.}~\bibnamefont {Pye}, \bibfnamefont {Jason~andJahangiri}},\ and\ \bibinfo {author} {\bibfnamefont {J.}~\bibnamefont {Bowles}},\ }\bibfield  {title} {\bibinfo {title} {{Spectral Born machines: classically trainable quantum generative models for discrete data}},\ }\bibfield  {journal} {\bibinfo  {journal} {arXiv preprint arXiv:2607.06675}\ }\href {https://doi.org/10.48550/arXiv.2607.06675} {10.48550/arXiv.2607.06675} (\bibinfo {year} {2026})\BibitemShut {NoStop}%
\bibitem [{\citenamefont {Ball{\'o}-Gimbernat}\ \emph {et~al.}(2026)\citenamefont {Ball{\'o}-Gimbernat}, \citenamefont {Tolotti}, \citenamefont {Domingo}, \citenamefont {Vilari{\~n}o},\ and\ \citenamefont {Garriga}}]{ballo2026classical}%
  \BibitemOpen
  \bibfield  {author} {\bibinfo {author} {\bibfnamefont {O.}~\bibnamefont {Ball{\'o}-Gimbernat}}, \bibinfo {author} {\bibfnamefont {E.}~\bibnamefont {Tolotti}}, \bibinfo {author} {\bibfnamefont {L.}~\bibnamefont {Domingo}}, \bibinfo {author} {\bibfnamefont {F.}~\bibnamefont {Vilari{\~n}o}},\ and\ \bibinfo {author} {\bibfnamefont {A.}~\bibnamefont {Garriga}},\ }\bibfield  {title} {\bibinfo {title} {Classical training of conditional instantaneous quantum polynomial-time born machines},\ }\href@noop {} {\bibfield  {journal} {\bibinfo  {journal} {arXiv preprint arXiv:2611.05483}\ } (\bibinfo {year} {2026})}\BibitemShut {NoStop}%
\bibitem [{\citenamefont {Banks}\ \emph {et~al.}(2026)\citenamefont {Banks}, \citenamefont {Crippa}, \citenamefont {Traube}, \citenamefont {Unger}, \citenamefont {Ertler},\ and\ \citenamefont {Lechner}}]{banks2026qudit}%
  \BibitemOpen
  \bibfield  {author} {\bibinfo {author} {\bibfnamefont {R.~J.}\ \bibnamefont {Banks}}, \bibinfo {author} {\bibfnamefont {A.}~\bibnamefont {Crippa}}, \bibinfo {author} {\bibfnamefont {M.}~\bibnamefont {Traube}}, \bibinfo {author} {\bibfnamefont {J.}~\bibnamefont {Unger}}, \bibinfo {author} {\bibfnamefont {C.}~\bibnamefont {Ertler}},\ and\ \bibinfo {author} {\bibfnamefont {W.}~\bibnamefont {Lechner}},\ }\bibfield  {title} {\bibinfo {title} {Qudit extension of parameterized iqp circuits: A generative quantum machine learning approach to integer data},\ }\href@noop {} {\bibfield  {journal} {\bibinfo  {journal} {arXiv preprint arXiv:2606.28236}\ } (\bibinfo {year} {2026})}\BibitemShut {NoStop}%
\bibitem [{\citenamefont {Shepherd}\ and\ \citenamefont {Bremner}(2009)}]{shepherd2009temporally}%
  \BibitemOpen
  \bibfield  {author} {\bibinfo {author} {\bibfnamefont {D.}~\bibnamefont {Shepherd}}\ and\ \bibinfo {author} {\bibfnamefont {M.~J.}\ \bibnamefont {Bremner}},\ }\bibfield  {title} {\bibinfo {title} {Temporally unstructured quantum computation},\ }\href {https://doi.org/10.1098/rspa.2008.0443} {\bibfield  {journal} {\bibinfo  {journal} {Proceedings of the Royal Society A: Mathematical, Physical and Engineering Sciences}\ }\textbf {\bibinfo {volume} {465}},\ \bibinfo {pages} {1413} (\bibinfo {year} {2009})}\BibitemShut {NoStop}%
\bibitem [{\citenamefont {Jaggi}(2013)}]{jaggi2013revisiting}%
  \BibitemOpen
  \bibfield  {author} {\bibinfo {author} {\bibfnamefont {M.}~\bibnamefont {Jaggi}},\ }\bibfield  {title} {\bibinfo {title} {Revisiting {Frank-Wolfe}: Projection-free sparse convex optimization},\ }in\ \href {https://proceedings.mlr.press/v28/jaggi13.html} {\emph {\bibinfo {booktitle} {Proceedings of the 30th International Conference on Machine Learning}}},\ \bibinfo {series} {Proceedings of Machine Learning Research}, Vol.~\bibinfo {volume} {28}\ (\bibinfo  {publisher} {PMLR},\ \bibinfo {year} {2013})\ pp.\ \bibinfo {pages} {427--435}\BibitemShut {NoStop}%
\bibitem [{\citenamefont {Arora}\ \emph {et~al.}(1999)\citenamefont {Arora}, \citenamefont {Karger},\ and\ \citenamefont {Karpinski}}]{arora1999polynomial}%
  \BibitemOpen
  \bibfield  {author} {\bibinfo {author} {\bibfnamefont {S.}~\bibnamefont {Arora}}, \bibinfo {author} {\bibfnamefont {D.}~\bibnamefont {Karger}},\ and\ \bibinfo {author} {\bibfnamefont {M.}~\bibnamefont {Karpinski}},\ }\bibfield  {title} {\bibinfo {title} {Polynomial time approximation schemes for dense instances of np-hard problems},\ }\href {https://doi.org/10.1006/jcss.1998.1605} {\bibfield  {journal} {\bibinfo  {journal} {Journal of Computer and System Sciences}\ }\textbf {\bibinfo {volume} {58}},\ \bibinfo {pages} {193} (\bibinfo {year} {1999})}\BibitemShut {NoStop}%
\bibitem [{\citenamefont {Sahin}\ \emph {et~al.}(2026)\citenamefont {Sahin}, \citenamefont {Tüysüz}, \citenamefont {Galvin}, \citenamefont {Wallis}, \citenamefont {Gregory}, \citenamefont {Edwards},\ and\ \citenamefont {Zoufal}}]{sahin2026}%
  \BibitemOpen
  \bibfield  {author} {\bibinfo {author} {\bibfnamefont {M.~E.}\ \bibnamefont {Sahin}}, \bibinfo {author} {\bibfnamefont {C.}~\bibnamefont {Tüysüz}}, \bibinfo {author} {\bibfnamefont {D.}~\bibnamefont {Galvin}}, \bibinfo {author} {\bibfnamefont {O.}~\bibnamefont {Wallis}}, \bibinfo {author} {\bibfnamefont {A.}~\bibnamefont {Gregory}}, \bibinfo {author} {\bibfnamefont {P.}~\bibnamefont {Edwards}},\ and\ \bibinfo {author} {\bibfnamefont {C.}~\bibnamefont {Zoufal}},\ }\bibfield  {title} {\bibinfo {title} {Which data samples matter when training a quantum model?},\ }\bibfield  {journal} {\bibinfo  {journal} {arXiv preprint arXiv:2611.13103}\ }\href {https://doi.org/10.48550/arXiv.2611.13103} {10.48550/arXiv.2611.13103} (\bibinfo {year} {2026})\BibitemShut {NoStop}%
\bibitem [{\citenamefont {Montanaro}\ and\ \citenamefont {Zhou}(2024)}]{montanaro2024quantum}%
  \BibitemOpen
  \bibfield  {author} {\bibinfo {author} {\bibfnamefont {A.}~\bibnamefont {Montanaro}}\ and\ \bibinfo {author} {\bibfnamefont {L.}~\bibnamefont {Zhou}},\ }\bibfield  {title} {\bibinfo {title} {Quantum speedups in solving near-symmetric optimization problems by low-depth {QAOA}},\ }\href {https://arxiv.org/abs/2411.04979} {\bibfield  {journal} {\bibinfo  {journal} {arXiv preprint arXiv:2411.04979}\ } (\bibinfo {year} {2024})}\BibitemShut {NoStop}%
\bibitem [{\citenamefont {Kramer}\ \emph {et~al.}(2026)\citenamefont {Kramer}, \citenamefont {Gil-Fuster}, \citenamefont {Jones}, \citenamefont {Eisert},\ and\ \citenamefont {Schreiber}}]{kramer2026provable}%
  \BibitemOpen
  \bibfield  {author} {\bibinfo {author} {\bibfnamefont {M.~J.}\ \bibnamefont {Kramer}}, \bibinfo {author} {\bibfnamefont {E.}~\bibnamefont {Gil-Fuster}}, \bibinfo {author} {\bibfnamefont {B.~D.~M.}\ \bibnamefont {Jones}}, \bibinfo {author} {\bibfnamefont {J.}~\bibnamefont {Eisert}},\ and\ \bibinfo {author} {\bibfnamefont {F.~J.}\ \bibnamefont {Schreiber}},\ }\bibfield  {title} {\bibinfo {title} {A provable quantum advantage for approximate optimization via decoded quantum interferometry},\ }\bibfield  {journal} {\bibinfo  {journal} {arXiv preprint arXiv:2610.02145}\ }\href {https://doi.org/10.48550/arXiv.2610.02145} {10.48550/arXiv.2610.02145} (\bibinfo {year} {2026})\BibitemShut {NoStop}%
\bibitem [{\citenamefont {Madsen}\ \emph {et~al.}(2022)\citenamefont {Madsen}, \citenamefont {Laudenbach}, \citenamefont {Askarani}, \citenamefont {Rortais}, \citenamefont {Vincent}, \citenamefont {Bulmer}, \citenamefont {Miatto}, \citenamefont {Neuhaus}, \citenamefont {Helt}, \citenamefont {Collins} \emph {et~al.}}]{madsen2022quantum}%
  \BibitemOpen
  \bibfield  {author} {\bibinfo {author} {\bibfnamefont {L.~S.}\ \bibnamefont {Madsen}}, \bibinfo {author} {\bibfnamefont {F.}~\bibnamefont {Laudenbach}}, \bibinfo {author} {\bibfnamefont {M.~F.}\ \bibnamefont {Askarani}}, \bibinfo {author} {\bibfnamefont {F.}~\bibnamefont {Rortais}}, \bibinfo {author} {\bibfnamefont {T.}~\bibnamefont {Vincent}}, \bibinfo {author} {\bibfnamefont {J.~F.}\ \bibnamefont {Bulmer}}, \bibinfo {author} {\bibfnamefont {F.~M.}\ \bibnamefont {Miatto}}, \bibinfo {author} {\bibfnamefont {L.}~\bibnamefont {Neuhaus}}, \bibinfo {author} {\bibfnamefont {L.~G.}\ \bibnamefont {Helt}}, \bibinfo {author} {\bibfnamefont {M.~J.}\ \bibnamefont {Collins}}, \emph {et~al.},\ }\bibfield  {title} {\bibinfo {title} {Quantum computational advantage with a programmable photonic processor},\ }\href {https://doi.org/10.1038/s41586-022-04725-x} {\bibfield  {journal} {\bibinfo  {journal} {Nature}\ }\textbf {\bibinfo {volume} {606}},\ \bibinfo {pages} {75} (\bibinfo {year} {2022})}\BibitemShut {NoStop}%
\bibitem [{\citenamefont {O'Donnell}(2021)}]{o2021analysis}%
  \BibitemOpen
  \bibfield  {author} {\bibinfo {author} {\bibfnamefont {R.}~\bibnamefont {O'Donnell}},\ }\bibfield  {title} {\bibinfo {title} {{Analysis of Boolean Functions}},\ }\bibfield  {journal} {\bibinfo  {journal} {arXiv preprint arXiv:2105.10386}\ }\href {https://doi.org/10.48550/arXiv.2105.10386} {10.48550/arXiv.2105.10386} (\bibinfo {year} {2021})\BibitemShut {NoStop}%
\bibitem [{\citenamefont {Bremner}\ \emph {et~al.}(2017)\citenamefont {Bremner}, \citenamefont {Montanaro},\ and\ \citenamefont {Shepherd}}]{bremner2017achieving}%
  \BibitemOpen
  \bibfield  {author} {\bibinfo {author} {\bibfnamefont {M.~J.}\ \bibnamefont {Bremner}}, \bibinfo {author} {\bibfnamefont {A.}~\bibnamefont {Montanaro}},\ and\ \bibinfo {author} {\bibfnamefont {D.~J.}\ \bibnamefont {Shepherd}},\ }\bibfield  {title} {\bibinfo {title} {Achieving quantum supremacy with sparse and noisy commuting quantum computations},\ }\href {https://doi.org/10.22331/q-2017-04-25-8} {\bibfield  {journal} {\bibinfo  {journal} {Quantum}\ }\textbf {\bibinfo {volume} {1}},\ \bibinfo {pages} {8} (\bibinfo {year} {2017})}\BibitemShut {NoStop}%
\bibitem [{\citenamefont {Armengol}\ and\ \citenamefont {Bowles}(2026)}]{armengol2026}%
  \BibitemOpen
  \bibfield  {author} {\bibinfo {author} {\bibfnamefont {E.}~\bibnamefont {Armengol}}\ and\ \bibinfo {author} {\bibfnamefont {J.}~\bibnamefont {Bowles}},\ }\bibfield  {title} {\bibinfo {title} {{IQPopt}: Fast optimization of instantaneous quantum polynomial circuits in {JAX}},\ }\bibfield  {journal} {\bibinfo  {journal} {arXiv preprint arXiv:2501.04776}\ }\href {https://doi.org/10.48550/arXiv.2501.04776} {10.48550/arXiv.2501.04776} (\bibinfo {year} {2026})\BibitemShut {NoStop}%
\bibitem [{\citenamefont {Fino}\ and\ \citenamefont {Algazi}(1976)}]{fino1976}%
  \BibitemOpen
  \bibfield  {author} {\bibinfo {author} {\bibfnamefont {B.~J.}\ \bibnamefont {Fino}}\ and\ \bibinfo {author} {\bibfnamefont {V.~R.}\ \bibnamefont {Algazi}},\ }\bibfield  {title} {\bibinfo {title} {Unified matrix treatment of the fast {Walsh-Hadamard} transform},\ }\href {https://doi.org/10.1109/TC.1976.1674569} {\bibfield  {journal} {\bibinfo  {journal} {IEEE Transactions on Computers}\ }\textbf {\bibinfo {volume} {C-25}},\ \bibinfo {pages} {1142} (\bibinfo {year} {1976})}\BibitemShut {NoStop}%
\bibitem [{\citenamefont {Koller}\ and\ \citenamefont {Friedman}(2009)}]{koller2009}%
  \BibitemOpen
  \bibfield  {author} {\bibinfo {author} {\bibfnamefont {D.}~\bibnamefont {Koller}}\ and\ \bibinfo {author} {\bibfnamefont {N.}~\bibnamefont {Friedman}},\ }\href@noop {} {\emph {\bibinfo {title} {Probabilistic Graphical Models: Principles and Techniques}}}\ (\bibinfo  {publisher} {MIT Press},\ \bibinfo {address} {Cambridge, MA},\ \bibinfo {year} {2009})\BibitemShut {NoStop}%
\bibitem [{\citenamefont {Chow}\ and\ \citenamefont {Liu}(1968)}]{chow1968}%
  \BibitemOpen
  \bibfield  {author} {\bibinfo {author} {\bibfnamefont {C.~K.}\ \bibnamefont {Chow}}\ and\ \bibinfo {author} {\bibfnamefont {C.~N.}\ \bibnamefont {Liu}},\ }\bibfield  {title} {\bibinfo {title} {Approximating discrete probability distributions with dependence trees},\ }\href {https://doi.org/10.1109/TIT.1968.1054142} {\bibfield  {journal} {\bibinfo  {journal} {IEEE Transactions on Information Theory}\ }\textbf {\bibinfo {volume} {14}},\ \bibinfo {pages} {462} (\bibinfo {year} {1968})}\BibitemShut {NoStop}%
\end{thebibliography}%

% \bibliography{quantum}

\onecolumngrid
\newpage
\appendix
\appendixcontents

\newpage

\section{Preliminaries and quantum generative model families}
\label{sec:qcbm-families}

A quantum circuit Born machine defines a trainable probability distribution by measuring a parameterized quantum state. At fixed parameters, we write its binary output distribution as $p(x)=\operatorname{Tr}(\rho M_x)$, where $x\in\{0,1\}^n$, $\rho$ is the prepared state, and the positive operators $M_x$, satisfying $\sum_x M_x=I$, describe the binary readout. The samplers use the parity expectations in Eq.~\eqref{eq:framework-parities}. We first collect the Fourier identities used in the proofs, then describe how to compute or estimate individual parities for each model family. The computational costs count arithmetic operations and the estimation guarantees use additive error.

\subsection{Fourier and MMD preliminaries}
\label{jf:apdx-sec:fourier}

For $s\in\{0,1\}^n$, let $S=\operatorname{supp}s$ be its support and $|s|=|S|$ its Hamming weight. We identify $\{0,1\}^n$ with the vector space $\mathbb F_2^n$, write $\oplus$ for coordinatewise addition modulo two, and set $\chi_s(x)=(-1)^{s\cdot x}$. The vector $e_j$ has its only nonzero entry at coordinate $j$. For a real function $f$ on $\{0,1\}^n$, we use the unnormalized Fourier transform
\begin{align}
    \widetilde f(s)&=\sum_{x\in\{0,1\}^n} f(x)\chi_s(x).
    \label{eq:qcbm-parity-moments}
\end{align}
Throughout the appendices, a tilde over a function will always refer to its unnormalized Fourier transform. For a probability distribution $p$, $\widetilde p(s)=\mu_p(S)$ by Eq.~\eqref{eq:framework-parities}. In particular, $\widetilde p(0)=1$ and $|\widetilde p(s)|\leq 1$. The characters satisfy
\begin{align}
    \sum_x \chi_s(x)\chi_t(x)
    &=\prod_{j=1}^n\bigl(1+(-1)^{s_j+t_j}\bigr)=2^n\delta_{s,t}.
    \label{eq:appendix-character-orthogonality}
\end{align}
Thus the Fourier inversion and Parseval identities in this normalization are
\begin{align}
    f(x)&=2^{-n}\sum_s\widetilde f(s)\chi_s(x),\label{eq:appendix-fourier-inversion}\\
    \sum_x f(x)^2&=2^{-n}\sum_s\widetilde f(s)^2.\label{eq:appendix-parseval}
\end{align}

We write $\|f\|_r=(\sum_x|f(x)|^r)^{1/r}$ for the counting-measure norm and $\|f\|_{(n),r}=2^{-n/r}\|f\|_r$ for the norm with respect to the uniform measure. The Fourier mass of $f$ and its mass at order $k$ are
\begin{align}
    M(f)&=\sum_s\widetilde f(s)^2=2^n\|f\|_2^2,\label{jf:def:fourier-mass-1}\\
    M_{=k}(f)&=\sum_{|s|=k}\widetilde f(s)^2.\label{jf:def:fourier-mass-2}
\end{align}
We use the analogous notation for ranges of orders, for example $M_{>k}(f)=\sum_{r>k}M_{=r}(f)$. For probability distributions we write $\alpha=M(p)$. The functions $f^{\leq k}$ and $f^{>k}$ retain the Fourier coefficients in the indicated ranges, with all other coefficients set to zero. Thus $f=f^{\leq k}+f^{>k}$ by Fourier inversion.

For $0\leq \rho\leq 1$, the noise operator $T_\rho$ multiplies each Fourier coefficient by $\rho^{|s|}$. In the basis of bit strings,
\begin{align}
    (T_\rho f)(x)&=\mathbb E_E[f(x\oplus E)],\label{jf:def:noisy}\\
    \widetilde{T_\rho f}(s)&=\widetilde f(s)\,\mathbb E_E[\chi_s(E)]
    =\rho^{|s|}\widetilde f(s),\label{eq:appendix-noise-fourier}
\end{align}
where the bits of $E$ are independent and equal one with probability $(1-\rho)/2$.

\begin{lemma}[Degree bound from hypercontractivity]
\label{jf:lma:bonami-2-1}
If $\widetilde f(s)=0$ for $|s|>d$, then $2^n\|f\|_2^2\leq 9^d\|f\|_1^2$.
\end{lemma}
\begin{proof}
The degree-$d$ form of the Bonami inequality gives $\|f\|_{(n),4}\leq 3^{d/2}\|f\|_{(n),2}$~\cite[Theorem 9.21]{o2021analysis}. Hölder's inequality and conversion to counting-measure norms give
\begin{align}
    \|f\|_2^2 &= \sum_x |f(x)|^{4/3}|f(x)|^{2/3}
    \leq \|f\|_4^{4/3}\|f\|_1^{2/3}\\
    &\leq 2^{-n/3}3^{2d/3}\|f\|_2^{4/3}\|f\|_1^{2/3}.
\end{align}
For $f\neq 0$, divide by $\|f\|_2^{4/3}$ and cube to obtain the bound. It also holds for $f=0$.
\end{proof}

\paragraph{Gaussian MMD.}
\label{jf:apdx-sec:mmd}
For the weights in Eq.~\eqref{eq:framework-mmd}, we use $\lambda_\sigma(k)=a_\sigma^k(1-a_\sigma)^{n-k}$, so $w_\sigma(S)=\lambda_\sigma(|S|)$. These weights describe a random subset $S$ formed by including each coordinate independently with probability $a_\sigma$. In particular,
\begin{align}
    \sum_{S\subseteq[n]}w_\sigma(S)&=1,\qquad |S|\sim\mathrm{Binomial}(n,a_\sigma),\label{eq:appendix-mmd-weight-law}\\
    a_\sigma&=\frac{1-e^{-1/(2\sigma^2)}}{2}\leq \frac{1}{4\sigma^2}.\label{eq:appendix-mmd-bit-weight}
\end{align}
The last inequality uses $1-e^{-u}\leq u$ for $u\geq0$. Truncating the sum in Eq.~\eqref{eq:framework-mmd} at order $k$ defines
\begin{align}
    \mathrm{MMD}_{\sigma,\leq k}(p,q)^2
    &=\sum_{\substack{S\subseteq[n]\\|S|\leq k}}w_\sigma(S)[\mu_p(S)-\mu_q(S)]^2.
    \label{eq:appendix-truncated-mmd}
\end{align}
The full MMD is the Euclidean norm of the vector of weighted parity differences, which gives the triangle inequality. Also, $|\widetilde p(s)-\widetilde q(s)|\leq\sum_x|p(x)-q(x)|$ by Eq.~\eqref{eq:qcbm-parity-moments}. Using Eq.~\eqref{eq:appendix-mmd-weight-law} gives the total variation bound
\begin{align}
    \mathrm{MMD}_\sigma(p,q)&\leq \|p-q\|_1=2\,\mathrm{TV}(p,q).
    \label{jf:thm:mmd-tvd-bound}
\end{align}

The Gaussian MMD can also be written in terms of marginals. With $r_\sigma=1-2a_\sigma=e^{-1/(2\sigma^2)}$, the kernel factors over the coordinates as
\begin{align}
    K_\sigma(x,y)&=\prod_{j=1}^n \bigl[r_\sigma+(1-r_\sigma)\delta_{x_j,y_j}\bigr]\\
    &=\sum_{\Gamma\subseteq[n]}(1-r_\sigma)^{|\Gamma|}r_\sigma^{n-|\Gamma|}\delta_{x_\Gamma,y_\Gamma}.
\end{align}
In the kernel expression $\mathrm{MMD}_\sigma(p,q)^2=\sum_{x,y}(p-q)(x)K_\sigma(x,y)(p-q)(y)$, the factor $\delta_{x_\Gamma,y_\Gamma}$ fixes a common marginal configuration. Summing independently over the unused coordinates in $x$ and $y$ then gives
\begin{align}
    \mathrm{MMD}_\sigma(p,q)^2
    &=\sum_{\Gamma\subseteq[n]}(1-r_\sigma)^{|\Gamma|}r_\sigma^{n-|\Gamma|}
      \sum_{z\in\{0,1\}^{|\Gamma|}}[p_\Gamma(z)-q_\Gamma(z)]^2,
    \label{eq:appendix-mmd-marginals}
\end{align}
where $p_\Gamma$ and $q_\Gamma$ are the marginals on $\Gamma$.

\subsection{IQP circuits}
\label{subsec:iqp}

A two-local instantaneous quantum polynomial (IQP) circuit on $n$ qubits is specified by trainable single-qubit angles $\{\theta_j\}_{j=1}^{n}$ and pair angles $\{\phi_{jk}\}_{1\le j<k\le n}$:
\begin{equation}
U=H^{\otimes n}\left(\prod_{j=1}^{n}e^{i\theta_j Z_j}\right)\left(\prod_{1\le j<k\le n}e^{i\phi_{jk}Z_jZ_k}\right)H^{\otimes n}.
\label{eq:iqp-circuit}
\end{equation}
Here, $H$ is the Hadamard gate and $Z_j$ is the Pauli-$Z$ operator acting on qubit $j$. The central gates commute, and setting selected $\phi_{jk}$ to zero restricts the interaction graph. Preparing $|0^n\rangle$ and measuring every output qubit in the computational basis gives $p(x)=|\langle x|U|0^n\rangle|^2$, corresponding to $M_x=|x\rangle\langle x|$. The Fourier coefficients are therefore
\begin{equation}
\widetilde p(s)=\langle 0^n|U^\dagger Z^s U|0^n\rangle,
\qquad
Z^s=\bigotimes_{j=1}^{n}Z_j^{s_j}.
\label{eq:iqp-parity-moments}
\end{equation}

For a coefficient of order $r=|s|\ge1$, the two-local structure permits exact evaluation in $O(nr\,2^r)$ arithmetic operations by summing over the selected spins and analytically eliminating the others. This cost is polynomial in system size at fixed order, although the direct sum grows exponentially with $r$. Alternatively, the classical estimator in \cite{recio2025train} expresses $\widetilde p(s)$ as the expectation of a random variable in $[-1,1]$. Averaging $T$ independent draws gives an unbiased estimate with variance at most $1/T$. An additive error $\epsilon$ with failure probability at most $\delta$ requires $O(\epsilon^{-2}\log(2/\delta))$ draws, giving total cost $O(nr\,\epsilon^{-2}\log(2/\delta))$ for dense two-local circuits.

\subsection{Gaussian bosonic Born machines}
\label{subsec:bosonic}

Gaussian Bosonic Born Machines prepare $\rho(\boldsymbol w)$ from vacuum on $n$ modes using $L$ trainable Gaussian layers \cite{kolarovszki2026generative}, parameterized by
\begin{equation}
\boldsymbol w=(\boldsymbol w^{(1)},\ldots,\boldsymbol w^{(L)}),
\qquad
\boldsymbol w^{(k)}=\bigl(\boldsymbol\zeta^{(k)},\boldsymbol\theta_1^{(k)},\boldsymbol r^{(k)},\boldsymbol\theta_2^{(k)}\bigr).
\label{eq:bosonic-parameters}
\end{equation}
Here, $\boldsymbol\zeta^{(k)}$ controls displacements, $\boldsymbol r^{(k)}$ squeezing, and $\boldsymbol\theta_1^{(k)},\boldsymbol\theta_2^{(k)}$ the beam-splitter and phase-shifter angles of two interferometers. These parameters determine the quadrature mean $\boldsymbol\mu(\boldsymbol w)$ and covariance $\Sigma(\boldsymbol w)$.

Parity readout distinguishes even from odd photon occupation; threshold readout distinguishes vacuum from nonzero occupation. We focus on parity:
\begin{equation}
M_x=\bigotimes_{j=1}^{n}\frac{I+(-1)^{x_j}\Pi_j}{2},
\qquad
\Pi_j=(-1)^{\hat n_j},
\label{eq:bosonic-readout}
\end{equation}
where $\hat n_j$ is the photon-number operator. For canonical quadratures $\boldsymbol\chi=(\hat x_1,\ldots,\hat x_n,\hat p_1,\ldots,\hat p_n)^T$, satisfying $[\hat x_j,\hat p_k]=i\delta_{jk}$, we use
\begin{equation}
\mu_a=\operatorname{Tr}(\rho\chi_a),
\qquad
\Sigma_{ab}=\operatorname{Tr}\!\left[\rho\{\chi_a-\mu_a I,\chi_b-\mu_b I\}\right].
\label{eq:bosonic-covariance}
\end{equation}
Vacuum has $\boldsymbol\mu=0$ and $\Sigma=I_{2n}$. Suppressing parameter dependence and writing $A=\operatorname{supp}(s)$ gives
\begin{equation}
\widetilde p(s)=\operatorname{Tr}\!\left(\rho\prod_{j\in A}\Pi_j\right)=\frac{\exp\!\left(-\boldsymbol\mu_A^T\Sigma_A^{-1}\boldsymbol\mu_A\right)}{\sqrt{\det\Sigma_A}},
\label{eq:bosonic-parity-moments}
\end{equation}
where $\boldsymbol\mu_A$ and $\Sigma_A$ retain both quadratures of each selected mode.

Computing the final Gaussian moments costs $O(Ln^3)$ time and $O(n^2)$ memory. Each parity coefficient of order $r=|s|\ge1$ then costs $O(r^3)$, without sampling variance~\cite{kolarovszki2026generative}. Threshold readout instead admits direct exact evaluation in $O(r^3 2^r)$. Importance sampling of its inclusion--exclusion expansion also gives an unbiased estimator: selecting each mode independently with probability $2/3$ yields a sample magnitude bounded by $3^r$, and hence variance at most $9^r/T$ for an average of $T$ draws. This controls statistical error, but the resulting worst-case guarantee retains exponential order dependence.

\section{Classical deployment at fixed MMD accuracy}
\label{app:jf-results}
In Sec.~\ref{jf:sec-apdx:problem-is-in-p}, we prove Theorem~\ref{thm:classical-deployment} by constructing the synthetic list in Eq.~\eqref{eq:guaranteed-list-sampler}. Section~\ref{jf:sec-apdx:spoofing-uniform-product} gives the MMD guarantees for resampling the training data, drawing uniform bits, and sampling from the product of the target's one-bit marginals.

\subsection{Proof of Theorem~\ref{thm:classical-deployment}}
\label{jf:sec-apdx:problem-is-in-p}

\noindent\textbf{Theorem~\ref{thm:classical-deployment} (Classical deployment at fixed accuracy).} \textit{Fix $\varepsilon>0$ and $c>0$, and suppose $\sigma^2\geq cn$. Write $\varepsilon_0=\min\{\varepsilon,1\}$ and $k=\min\{n,\lceil 2/(c\varepsilon_0^2)\rceil\}$. Let $p$ be a distribution on $\{0,1\}^n$. Suppose that, in time polynomial in $n$, each parity expectation $\mu_p(S)$ with $|S|\leq k$ can be estimated to additive error $\varepsilon_0^2/(16n)$. Given estimates that simultaneously satisfy this error bound, the algorithm constructs a list of $\lceil 16/\varepsilon_0^2\rceil$ strings in time polynomial in $n$. The law $q$ obtained by drawing a list entry uniformly satisfies $\mathrm{MMD}_\sigma(p,q)\leq\varepsilon$.}

\begin{proof}
We first bound the contribution from the orders above $k$. Since parity expectations lie in $[-1,1]$, Eq.~\eqref{eq:appendix-mmd-weight-law} gives, for any distribution $q$,
\begin{align}
    \mathrm{MMD}_\sigma(p,q)^2-\mathrm{MMD}_{\sigma,\leq k}(p,q)^2
    &\leq 4\Pr(K>k),\qquad K\sim\mathrm{Binomial}(n,a_\sigma).
    \label{eq:deployment-mmd-tail}
\end{align}
For $k<n$, Markov's inequality and Eq.~\eqref{eq:appendix-mmd-bit-weight} give
\begin{align}
    4\Pr(K>k)&\leq \frac{4na_\sigma}{k+1}\leq \frac{1}{c(k+1)}\leq \frac{\varepsilon_0^2}{2}.
    \label{eq:deployment-cutoff}
\end{align}
For $k=n$ the tail is zero.

Let $\delta=\varepsilon_0^2/(16n)$ and clip the estimates $\widehat\mu_p(S)$ to $[-1,1]$, which preserves their error bound. Start the list with an arbitrary string $x^{(1)}$. Given its law $q_m$ after $m$ entries, define the scores
\begin{align}
    G_m(x)&=\sum_{|S|\leq k} w_\sigma(S)[\mu_p(S)-\mu_{q_m}(S)]\,\chi_{\mathbf 1_S}(x),\\
    \widehat G_m(x)&=\sum_{|S|\leq k} w_\sigma(S)[\widehat\mu_p(S)-\mu_{q_m}(S)]\,\chi_{\mathbf 1_S}(x),
    \label{eq:deployment-estimated-score}
\end{align}
where $\mathbf 1_S$ is the indicator vector of $S$. Intuitively, ignoring the fact that it is not an actual inner product because it lacks one property that is not meaningful in our case, $\langle f, g\rangle = \sum_{|S| \leq k} w_{\sigma}(S) \mu_f(S) \mu_g(S)$ is an inner product associated to the squared quasinorm $\mathrm{MMD}_{\sigma,\leq k}(p,q)^2 = \langle p-q,p-q\rangle$. Hence, $G_m(x) = \langle p -q_m, \delta_x\rangle$ scores the alignment of $\delta_x$ in the direction of perfect update $p -q_m$, and $\widehat G_m$ is an approximation to $G_m$ using the noisy parity estimates of $p$. We look for a next entry $x^{(m+1)}$ that is close to optimal in the sense that it satisfies $\widehat G_m(x^{(m+1)})\geq \max_x\widehat G_m(x)-\tau$ with $\tau=\varepsilon_0^2/8$. Appending this string sets $q_{m+1}=(1-\gamma_m)q_m+\gamma_m\delta_{x^{(m+1)}}$, where $\gamma_m=1/(m+1)$ to give equal weight to each list entry.

To find the next entry, expand $\chi_{\mathbf 1_S}(x)=\prod_{j\in S}(1-2x_j)$ on the Boolean cube. Grouping the monomials by their support gives the degree-at-most-$k$ multilinear polynomial
\begin{align}
    n^k\widehat G_m(x) &= \sum_{|T|\leq k} b_T\prod_{j\in T}x_j,\\
    b_T&= n^k(-2)^{|T|}\sum_{\substack{S\supseteq T\\ |S|\leq k}}
      w_\sigma(S)[\widehat\mu_p(S)-\mu_{q_m}(S)].
    \label{eq:deployment-polynomial}
\end{align}
The bracket is at most two in absolute value. Since the weight of all subsets containing $T$ is $a_\sigma^{|T|}$, Eq.~\eqref{eq:appendix-mmd-bit-weight} yields
\begin{align}
    |b_T| &\leq n^k 2^{|T|+1}\sum_{S\supseteq T}w_\sigma(S)\\
          &=2n^k(2a_\sigma)^{|T|}\\
          &\leq 2n^{k-|T|}(2c)^{-|T|}.
\end{align}
These are the coefficient bounds for a smooth integer program of degree $k$. The approximation scheme of Arora, Karger, and Karpinski~\cite{arora1999polynomial} finds a Boolean assignment with additive error at most $\tau n^k$ for this scaled polynomial in polynomial time for fixed $k$, $\tau$, and coefficient bound factor. Dividing by $n^k$ gives the required score guarantee. Both the score coefficients and the current empirical parities can be computed from the list and the $O(n^k)$ target estimates in polynomial time.

We next bound the error of the update. The score estimates obey $|\widehat G_m(x)-G_m(x)|\leq\delta$ for every $x$ by Eq.~\eqref{eq:appendix-mmd-weight-law}. As the maximum of $\widehat G_m$ is at least its mean under $p$,
\begin{align}
    G_m(x^{(m+1)}) &\geq \widehat G_m(x^{(m+1)})-\delta\\
    &\geq \mathbb E_{X\sim p}[\widehat G_m(X)]-\tau-\delta\\
    &\geq \mathbb E_{X\sim p}[G_m(X)]-\tau-2\delta.
    \label{eq:deployment-greedy-cross}
\end{align}
Write $b=\tau+2\delta$. We prove by induction on the list length $m$ that $D_m=\mathrm{MMD}_{\sigma,\leq k}(p,q_m)^2\leq b+(4-b)/m$. For $m=1$, $D_1\leq 4$ because each parity difference is at most two and the weights sum to one. Assume the bound for $m$. Expanding the square after the update gives
\begin{align}
    D_{m+1}
    &= (1-\gamma_m)^2 D_m + \gamma_m^2 \mathrm{MMD}_{\sigma,\leq k}(p,\delta_{x^{(m+1)}})^2\\
    &\quad +2\gamma_m(1-\gamma_m)
      \sum_{|S|\leq k} w_\sigma(S) [\mu_p(S)-\mu_{q_m}(S)]
      [\mu_p(S)-\chi_{\mathbf 1_S}(x^{(m+1)})].
\end{align}
The sum on the last line is $\mathbb E_{X\sim p}[G_m(X)]-G_m(x^{(m+1)})\leq b$ by Eq.~\eqref{eq:deployment-greedy-cross}. The squared MMD to a point mass is at most $4$. Substituting these bounds and $\gamma_m=1/(m+1)$ yields
\begin{align}
    D_{m+1}&\leq (1-\gamma_m)^2\left(b+\frac{4-b}{m}\right)
     +2\gamma_m(1-\gamma_m)b+4\gamma_m^2\\
    &=\frac{m^2 b+m(4-b)+2mb+4}{(m+1)^2}
    =b+\frac{4-b}{m+1}.
    \label{eq:deployment-list-error}
\end{align}
This closes the induction. At $m=\lceil16/\varepsilon_0^2\rceil$, we have $b\leq\varepsilon_0^2/4$ and $4/m\leq\varepsilon_0^2/4$. Combining Eq.~\eqref{eq:deployment-list-error} with Eqs.~\eqref{eq:deployment-mmd-tail} and \eqref{eq:deployment-cutoff} gives $\mathrm{MMD}_\sigma(p,q_m)^2\leq\varepsilon_0^2$. For fixed $\varepsilon$ and $c$, the number of iterations and the cutoff are bounded independently of $n$. Each sample requires drawing a uniform list index and returning its $n$-bit string.
\end{proof}

\subsection{MMD guarantees for empirical, uniform, and product sampling}
\label{jf:sec-apdx:spoofing-uniform-product}
The sampler in Theorem~\ref{thm:classical-deployment} constructs a synthetic list at a prescribed accuracy. Resampling the training set also draws from a finite list, and Proposition~\ref{prop:deployment-empirical} relates the resulting MMD to the circuit's distance from the data distribution. For targets with small Fourier mass, Proposition~\ref{jf:thm:uniform-is-close} gives a guarantee for uniform bits. Matching the one-bit marginals cancels the first-order terms and gives the product bound in Proposition~\ref{jf:thm:mmd-product}. Proposition~\ref{prop:deployment-product-estimates} extends the analysis to estimated marginals and approximately factorizable parities.

\subsubsection{Empirical resampling}

\begin{proposition}[Resampling the training set]
\label{prop:deployment-empirical}
Let $X^{(1)},\ldots,X^{(N)}$ be independent draws from $p_{\mathrm{data}}$ and let $\widehat p_N=N^{-1}\sum_{r=1}^N\delta_{X^{(r)}}$. For $\sigma>0$ and $0<\delta<1$, with probability at least $1-\delta$ over the training set,
\begin{align}
    \left|\mathrm{MMD}_\sigma(p_\theta,\widehat p_N)-\mathrm{MMD}_\sigma(p_\theta,p_{\mathrm{data}})\right|
    &\leq \frac{1}{\sqrt{N\delta}}.
    \label{eq:deployment-empirical-error}
\end{align}
The bound also applies when $p_\theta$ is trained on the same examples. Sampling from $\widehat p_N$ returns only strings in the training set.
\end{proposition}
\begin{proof}
The expression for $\widehat p_N$ gives its support and its parity expectations. For each $S\subseteq[n]$, independence gives
\begin{align}
    \mu_{\widehat p_N}(S)&=\frac{1}{N}\sum_{r=1}^{N}\chi_{\mathbf 1_S}(X^{(r)}),\\
    \mathbb E[\mu_{\widehat p_N}(S)]&=\mu_{p_{\mathrm{data}}}(S),\\
    \operatorname{Var}[\mu_{\widehat p_N}(S)]&=\frac{1-\mu_{p_{\mathrm{data}}}(S)^2}{N}\leq \frac{1}{N}.
\end{align}
Using Eq.~\eqref{eq:framework-mmd} and the normalization in Eq.~\eqref{eq:appendix-mmd-weight-law},
\begin{align}
    \mathbb E[\mathrm{MMD}_\sigma(\widehat p_N,p_{\mathrm{data}})^2]
    &=\sum_S w_\sigma(S)\operatorname{Var}[\mu_{\widehat p_N}(S)]
    \leq \frac{1}{N}.
\end{align}
Markov's inequality implies that $\mathrm{MMD}_\sigma(\widehat p_N,p_{\mathrm{data}})\leq 1/\sqrt{N\delta}$ with probability at least $1-\delta$. On this event, the reverse triangle inequality gives Eq.~\eqref{eq:deployment-empirical-error} for every $p_\theta$, including a model chosen as a function of the training set.
\end{proof}

\subsubsection{Uniform sampling}
\label{jf:sec:uniform}
\label{jf:sec-apdx:spoofing-uniform}

Sampling fluctuations in the empirical parities determine the resampling bound. For uniform sampling, the relevant quantity is the target's Fourier mass at the orders the Gaussian kernel emphasizes. Since the kernel weights all parities of a given order equally, we bound their total mass at each order.

\begin{lemma}[Fourier mass at a fixed order]
\label{jf:thm:small-mass-for-head}
Let $f$ be real-valued on $\{0,1\}^n$ with $M(f)\leq\alpha$, where $\alpha\geq 2$. For $L=\max\{1,\|f\|_1\}$ and $0\leq k\leq n$,
\begin{align}
    M_{=k}(f)&\leq 4 L^2(\log_2\alpha)^k.
    \label{eq:deployment-level-mass}
\end{align}
\end{lemma}
\begin{proof}
For $0<\rho\leq1$, Eqs.~\eqref{eq:appendix-noise-fourier} and \eqref{eq:appendix-parseval} give
\begin{align}
    \rho^{2k}M_{=k}(f)
    &\leq \sum_s \rho^{2|s|}\widetilde f(s)^2
    =4^n\|T_\rho f\|_{(n),2}^2\\
    &\leq 4^n\|f\|_{(n),1+\rho^2}^2,
\end{align}
where the last step is the $(1+\rho^2,2)$ hypercontractive inequality on the Boolean cube~\cite[p.~248]{o2021analysis}. Hölder's inequality interpolates the norm at $1+\rho^2$ between the norms at one and two. With $t=(1-\rho^2)/(1+\rho^2)$, we have $(1+\rho^2)^{-1}=t+(1-t)/2$ and
\begin{align}
    \|f\|_{(n),1+\rho^2}
    &\leq \|f\|_{(n),1}^t\|f\|_{(n),2}^{1-t}\\
    &\leq 2^{-n}L^t\alpha^{(1-t)/2}
    \leq 2^{-n}L\alpha^{\rho^2/(1+\rho^2)}.
\end{align}
Here $\|f\|_{(n),1}\leq 2^{-n}L$ by definition and $\|f\|_{(n),2}\leq 2^{-n}\sqrt{\alpha}$ by Parseval. Choosing $\rho^2=1/\log_2\alpha$ gives
\begin{align}
    M_{=k}(f)&\leq \rho^{-2k}L^2\alpha^{2\rho^2/(1+\rho^2)}
    =(\log_2\alpha)^k L^2\, 2^{2/(1+\rho^2)}
    \leq 4L^2(\log_2\alpha)^k.
\end{align}
\end{proof}

Under the uniform law every nonconstant parity has mean zero. The MMD to the target therefore involves exactly the positive-order masses controlled by Lemma~\ref{jf:thm:small-mass-for-head}.

\begin{proposition}[Uniform approximation]
\label{jf:thm:uniform-is-close}
\label{jf:thm:mmd-uniform}
Let $u(x)=2^{-n}$ and let $p$ have Fourier mass $\alpha=M(p)$. If $2\leq\alpha\leq 2^{2\sigma^2}$, then
\begin{align}
    \mathrm{MMD}_\sigma(p,u)^2&\leq \frac{2\log_2\alpha}{\sigma^2}.
    \label{eq:deployment-uniform-bound}
\end{align}
For bounded $\alpha$ and $\sigma^2=\Theta(n)$, the squared MMD is $O(n^{-1})$, including the case $\alpha<2$. More generally, $\mathrm{MMD}_\sigma(p,u)=o(1)$ if $\log_2\alpha=o(n)$ and $\sigma^2=\Theta(n)$.
\end{proposition}
As shown in Sec.~\ref{jf:sec-apdx:alpha}, $\log_2(\alpha) \leq c n$ with probability at least $1 - 2\cdot2^{-cn}$ over random fully connected IQP circuits and for any constant $c > 0$, so the proposition's vanishing-MMD guarantee applies to a vast majority of IQPs.
\begin{proof}
By Eq.~\eqref{eq:appendix-character-orthogonality}, $\widetilde u(s)=\delta_{s,0}$. The zeroth order cancels, so
\begin{align}
    \mathrm{MMD}_\sigma(p,u)^2&=\sum_{k=1}^n\lambda_\sigma(k)M_{=k}(p).
    \label{jf:eq:mmd-of-uniform}
\end{align}
For $2\leq\alpha\leq 2^{2\sigma^2}$, Eq.~\eqref{eq:appendix-mmd-bit-weight} gives $a_\sigma\log_2\alpha\leq (\log_2\alpha)/(4\sigma^2)\leq 1/2$. Since $\|p\|_1=1$, Lemma~\ref{jf:thm:small-mass-for-head} gives
\begin{align}
    \mathrm{MMD}_\sigma(p,u)^2
    &\leq 4\sum_{k=1}^n \lambda_\sigma(k)(\log_2\alpha)^k\\
    &\leq 4\sum_{k=1}^\infty(a_\sigma\log_2\alpha)^k
    =\frac{4a_\sigma\log_2\alpha}{1-a_\sigma\log_2\alpha}\\
    &\leq 8a_\sigma\log_2\alpha\leq \frac{2\log_2\alpha}{\sigma^2}.
\end{align}
For bounded $\alpha$, Eq.~\eqref{jf:eq:mmd-of-uniform} also gives $\mathrm{MMD}_\sigma(p,u)^2\leq a_\sigma(\alpha-1)$, since $\lambda_\sigma(k)\leq a_\sigma$ for $k\geq1$. Together these bounds give the stated limits.
\end{proof}

\subsubsection{Product sampling}
\label{jf:sec-apdx:spoofing-product}

The uniform law is a product of fair bits. To cancel the first-order terms in Eq.~\eqref{eq:framework-mmd} as well, take the product of the target's one-bit marginals $p^{\pi}$ (read $p$ product),
\begin{align}
    p^\pi(x)&=\prod_{j=1}^n\frac{1+(-1)^{x_j}\widetilde p(e_j)}{2},\label{eq:deployment-product-law}\\
    \widetilde{p^\pi}(s)&=\prod_{j:s_j=1}\widetilde p(e_j).
    \label{eq:deployment-product-parities}
\end{align}
The second identity follows by factoring the parity expectation over the independent bits. To reuse Lemma~\ref{jf:thm:small-mass-for-head}, we use this factorization to bound the total Fourier mass of $p-p^\pi$.

\begin{proposition}[Product approximation]
\label{jf:thm:mmd-product}
For a distribution $p$ with $\alpha=M(p)$, if $8\leq\alpha\leq 2^{\sigma^2/3}$, then
\begin{align}
    \mathrm{MMD}_\sigma(p,p^\pi)^2 &\leq 72\left(\frac{\log_2\alpha}{\sigma^2}\right)^2.
    \label{eq:deployment-product-bound}
\end{align}
For bounded $\alpha$ and $\sigma^2=\Theta(n)$, the squared MMD is $O(n^{-2})$, including the case $\alpha<8$. More generally, $\mathrm{MMD}_\sigma(p,p^{\pi})=o(1)$ if $\log_2\alpha=o(n)$ and $\sigma^2=\Theta(n)$.
\end{proposition}
As explained above, it is shown in Sec.~\ref{jf:sec-apdx:alpha} that $\log_2(\alpha) \leq cn$ with probability at least $1 - 2\cdot 2^{-cn}$ over random fully connected IQP circuits and for any constant $c >0$, and hence this vanishing-MMD guarantee applies to a vast majority of IQPs. 
\begin{proof}
The zeroth and first orders agree by Eq.~\eqref{eq:deployment-product-parities}, leaving
\begin{align}
    \mathrm{MMD}_\sigma(p,p^\pi)^2&=\sum_{k=2}^n\lambda_\sigma(k)M_{=k}(p-p^\pi).
    \label{eq:deployment-product-mmd}
\end{align}
The same factorization gives
\begin{align}
    M(p^\pi)&=\prod_{j=1}^n(1+\widetilde p(e_j)^2)
        \leq \exp\left(\sum_{j=1}^n \widetilde p(e_j)^2\right)
        =\exp(M_{=1}(p)).
    \label{eq:deployment-product-mass}
\end{align}
When $\alpha\geq8$, Lemma~\ref{jf:thm:small-mass-for-head} bounds $M_{=1}(p)$ by $4\log_2\alpha$. Thus $M(p^\pi)\leq\alpha^{4\log_2 e}$, and the triangle inequality for the Euclidean norm of Fourier coefficients gives
\begin{align}
    M(p-p^\pi)^{1/2}&\leq \sqrt{\alpha}+\alpha^{2\log_2 e}\leq\alpha^3.
\end{align}
For the last inequality, divide by $\alpha^{2\log_2 e}$. The left side is then bounded by $1+8^{1/2-2\log_2 e}\leq 8^{3-2\log_2 e}\leq \alpha^{3-2\log_2 e}$. We also have $\|p-p^\pi\|_1\leq2$. Applying Lemma~\ref{jf:thm:small-mass-for-head} to the difference yields $M_{=k}(p-p^\pi)\leq16(6\log_2\alpha)^k$. The upper bound on $\alpha$ and Eq.~\eqref{eq:appendix-mmd-bit-weight} give $6a_\sigma\log_2\alpha\leq1/2$. Substituting in Eq.~\eqref{eq:deployment-product-mmd} and summing the geometric series gives
\begin{align}
    \mathrm{MMD}_\sigma(p,p^\pi)^2
    &\leq 16\sum_{k=2}^\infty (6a_\sigma\log_2\alpha)^k\\
    &=\frac{16(6a_\sigma\log_2\alpha)^2}{1-6a_\sigma\log_2\alpha}\\
    &\leq 1152(a_\sigma\log_2\alpha)^2
    \leq 72\left(\frac{\log_2\alpha}{\sigma^2}\right)^2.
\end{align}
For bounded $\alpha$, Eq.~\eqref{eq:deployment-product-mass} gives $M(p^\pi)\leq e^\alpha$. Since $\lambda_\sigma(k)\leq a_\sigma^2$ for $k\geq 2$, Eq.~\eqref{eq:deployment-product-mmd} gives $\mathrm{MMD}_\sigma(p,p^\pi)^2\leq a_\sigma^2(\sqrt{\alpha}+e^{\alpha/2})^2=O(n^{-2})$ at $\sigma^2=\Theta(n)$.
\end{proof}

In practice the one-bit marginals may be estimated. The product formula in Eq.~\eqref{eq:deployment-product-parities} lets us bound how their errors accumulate in each parity.

\begin{proposition}[Estimated one-bit marginals]
\label{prop:deployment-product-estimates}
Let $p^{\pi a}$ be the product law in Eq.~\eqref{eq:deployment-product-law} with $\widetilde p(e_j)$ replaced by an estimate $\widehat\mu_p(\{j\})$ within $n^{-t}$ of $\widetilde p(e_j)$, where $t>1$. Clip each estimate to $[-1,1]$. Then for every $\sigma>0$,
\begin{align}
    \mathrm{MMD}_\sigma(p^\pi,p^{\pi a})&\leq n^{1-t}.
    \label{eq:deployment-product-stability}
\end{align}
In particular the product sampler using estimated marginals has vanishing MMD error when $\log_2 M(p)=o(n)$ and $\sigma^2=\Theta(n)$. If the target has approximately factorizable parities, in the sense that $|\widetilde p(s)-\prod_{j:s_j=1}\widetilde p(e_j)|\leq\epsilon(n)$ for all $|s|\geq 2$, then for any bandwidth
\begin{align}
    \mathrm{MMD}_\sigma(p,p^{\pi a})&\leq \epsilon(n)+n^{1-t}.
    \label{eq:deployment-product-factorizable}
\end{align}
For example, Assumption~1 of Ref.~\cite{lerch2026iqp} gives this condition with $\epsilon(n)=C/n$ for $n\geq C$.
\end{proposition}
\begin{proof}
Write $b_j=\widetilde p(e_j)$ and $\widehat b_j=\widehat\mu_p(\{j\})$ after clipping. Since $|b_j|\leq 1$, clipping preserves the error bound. For $S=\operatorname{supp}s$, replace the factors in Eq.~\eqref{eq:deployment-product-parities} one at a time. The resulting telescoping difference is
\begin{align}
    \widetilde{p^{\pi a}}(s)-\widetilde{p^\pi}(s)
    &=\sum_{j\in S}(\widehat b_j-b_j)
      \prod_{\substack{i\in S\\i<j}}\widehat b_i
      \prod_{\substack{i\in S\\i>j}}b_i.
\end{align}
Each product has magnitude at most one, so the difference is bounded by $|S|n^{-t}\leq n^{1-t}$. Inserting this bound in Eq.~\eqref{eq:framework-mmd} and using Eq.~\eqref{eq:appendix-mmd-weight-law} proves Eq.~\eqref{eq:deployment-product-stability}. The vanishing-error claim follows by the triangle inequality and Proposition~\ref{jf:thm:mmd-product}. Under the approximate factorization assumption, the parities of $p$ and $p^\pi$ differ by at most $\epsilon(n)$ at order two and above and agree at orders zero and one. Using the normalized weights in Eq.~\eqref{eq:framework-mmd} gives $\mathrm{MMD}_\sigma(p,p^\pi)\leq \epsilon(n)$. The triangle inequality with Eq.~\eqref{eq:deployment-product-stability} proves Eq.~\eqref{eq:deployment-product-factorizable}.
\end{proof}

\subsection{Expected Fourier mass of random IQP circuits}
\label{jf:sec-apdx:alpha}

The uniform and product distribution guarantee above uses bounded Fourier mass. For random circuits, we can assess this condition by expressing the expected mass in terms of the connected components of induced subgraphs.

\begin{definition}[Random two-local IQP circuit]
\label{jf:def:setup}
Let $G=(V,E)$ be an interaction graph on $V=[n]$. Draw the angles $\theta_j$ for $j\in V$ and $\phi_{jk}$ for $\{j,k\}\in E$ independently, with $\mathbb E[e^{4\mathrm i\theta_j}]=0$ and $\mathbb E[e^{4\mathrm i\phi_{jk}}]=0$. We use the circuit in Eq.~\eqref{eq:iqp-circuit} with $\phi_{jk}=0$ for pairs outside $E$, and write $p(x)=|\bra{x}U\ket{0^n}|^2$ for its output law.
\end{definition}

For $S\subseteq V$, let $G[S]$ be the subgraph on $S$ containing the edges of $G$ with both endpoints in $S$. Let $\kappa_G(S)$ be the number of connected components of $G[S]$, with $\kappa_G(\varnothing)=0$.

\begin{theorem}[Expected Fourier mass]
\label{thm:iqp-random-fourier-mass}
For the ensemble in Definition~\ref{jf:def:setup}, the total Fourier mass $\alpha=M(p)$ satisfies
\begin{align}
\mathbb E_{\theta,\phi}[\alpha]
&=2^{-n}\sum_{S\subseteq V}2^{\kappa_G(S)}
=\mathbb E_{S\subseteq V}\bigl[2^{\kappa_G(S)}\bigr],
\label{eq:iqp-graph-fourier-mass}
\end{align}
where $S$ in the last expectation is a uniformly random subset.
\end{theorem}
\begin{proof}
For a computational-basis string $z$, write the phase of the diagonal part of $U$ as
\begin{align}
\beta(z)&=\sum_{j=1}^n\theta_j(-1)^{z_j}+\sum_{\{j,k\}\in E}\phi_{jk}(-1)^{z_j+z_k}.
\end{align}
Expanding the Hadamard gates gives
\begin{align}
\bra{x}U\ket{0^n}
&=2^{-n}\sum_{a\in\{0,1\}^n}(-1)^{x\cdot a}e^{\mathrm i\beta(a)},\\
p(x)&=4^{-n}\sum_{a,b\in\{0,1\}^n}(-1)^{x\cdot(a\oplus b)}e^{\mathrm i(\beta(a)-\beta(b))}.
\label{eq:iqp-random-output-law}
\end{align}
By Parseval, $\alpha=2^n\sum_x p(x)^2$. In the expansion of the square, the sum over $x$ vanishes unless $a\oplus b\oplus c\oplus d=0$. Setting $d=a\oplus b\oplus c$ gives
\begin{align}
\alpha
&=2^{-3n}\sum_{a,b,c,d}\left(\sum_x(-1)^{x\cdot(a\oplus b\oplus c\oplus d)}\right)
e^{\mathrm i(\beta(a)-\beta(b)+\beta(c)-\beta(d))}\\
&=4^{-n}\sum_{a,b,c}e^{\mathrm i(\beta(a)-\beta(b)+\beta(c)-\beta(a\oplus b\oplus c))}.
\label{eq:iqp-fourier-mass-phase-sum}
\end{align}

For bits $u,v,w$, the coefficient of an angle in the phase difference has the form
\begin{align}
g(u,v,w)
&=(-1)^u-(-1)^v+(-1)^w-(-1)^{u+v+w}\\
&=(-1)^u+(-1)^w-(-1)^v\bigl[1+(-1)^{u+w}\bigr].
\end{align}
If $u\ne w$, then $g=0$. If $u=w$, then $g=2((-1)^u-(-1)^v)$, so the possible values of $g$ are $0$ and $\pm4$. Independence and the moment conditions in Definition~\ref{jf:def:setup} leave precisely the terms for which all angle coefficients vanish:
\begin{align}
&\mathbb E_{\theta,\phi}\left[e^{\mathrm i(\beta(a)-\beta(b)+\beta(c)-\beta(a\oplus b\oplus c))}\right]\\
&\quad=\prod_{j=1}^n\mathbb E\left[e^{\mathrm i\theta_j g(a_j,b_j,c_j)}\right]
\prod_{\{j,k\}\in E}\mathbb E\left[e^{\mathrm i\phi_{jk}g(a_j\oplus a_k,b_j\oplus b_k,c_j\oplus c_k)}\right]\\
&\quad=\prod_{j=1}^n\mathbf 1_{\{g(a_j,b_j,c_j)=0\}}
\prod_{\{j,k\}\in E}\mathbf 1_{\{g(a_j\oplus a_k,b_j\oplus b_k,c_j\oplus c_k)=0\}}.
\label{eq:iqp-fourier-mass-surviving-terms}
\end{align}
The expectations for the exponent $-4\mathrm i\theta_j$ or $-4\mathrm i\phi_{jk}$ vanish by complex conjugation.

Fix $a,c$ and take $S=\{j:a_j\ne c_j\}$. The one-vertex conditions force $b_j=a_j$ on $V\setminus S$. On an edge with both endpoints outside $S$, these conditions already fix its parity. On an edge with one endpoint in $S$, the parities for $a$ and $c$ differ and $g$ vanishes for any $b$. On an edge $\{j,k\}$ in $G[S]$, the parities for $a$ and $c$ agree. The edge condition therefore requires $b_j\oplus b_k=a_j\oplus a_k$, or equivalently $b_j\oplus a_j=b_k\oplus a_k$. Hence $b$ must agree with either $a$ or $c$ throughout each connected component of $G[S]$. These choices are independent across components, so summing Eq.~\eqref{eq:iqp-fourier-mass-surviving-terms} over $b$ gives $2^{\kappa_G(S)}$.

For fixed $a$, each $S\subseteq V$ gives one string $c$. Substituting the count into Eq.~\eqref{eq:iqp-fourier-mass-phase-sum} gives
\begin{align}
\mathbb E_{\theta,\phi}[\alpha]
&=4^{-n}\sum_{a,c}2^{\kappa_G(\{j:a_j\ne c_j\})}\\
&=4^{-n}\sum_a\sum_{S\subseteq V}2^{\kappa_G(S)}
=2^{-n}\sum_{S\subseteq V}2^{\kappa_G(S)}.
\end{align}
\end{proof}

The independence number gives an upper bound on the graph average in Eq.~\eqref{eq:iqp-graph-fourier-mass} without summing over all subsets.

\begin{corollary}
Let $\bar\alpha(G)$ be the size of the largest independent vertex set in $G$. Under the same hypotheses,
\begin{align}
\mathbb E_{\theta,\phi}[\alpha]&\le 2^{\bar\alpha(G)}.
\end{align}
\end{corollary}
\begin{proof}
For any $S$, choose one vertex from each component of $G[S]$. These vertices are independent since any edge between two of them would also lie in $G[S]$ and connect their components. Thus $\kappa_G(S)\le\bar\alpha(G)$, and the bound follows from Eq.~\eqref{eq:iqp-graph-fourier-mass}.
\end{proof}

For the complete graph, $\kappa_G(S)=1$ for every nonempty $S$. Equation~\eqref{eq:iqp-graph-fourier-mass} gives $\mathbb E_{\theta,\phi}[\alpha]=2-2^{-n} \leq 2$. In particular, Markov's inequality gives $\Pr(\alpha>A)\le 2/A$ for every $A>0$. This in particular yields $\Pr(\alpha \leq 2^{cn}) \geq 1- 2\cdot2^{-cn}$ for any constant $c$, showing the hypothesis of Proposition~\ref{jf:thm:mmd-uniform} and~\ref{jf:thm:mmd-product} are reached by most such IQP circuits.

\section{Arguments against naive algorithms}\label{sec-apdx:arguments-against-naive-algorithms}

Theorem~\ref{thm:classical-deployment} shows that low-order Fourier coefficients suffice for classical sampling at fixed MMD accuracy. A reasonable question is whether we can turn these coefficients into a sampler by a more direct construction. We give arguments against naive implementations of these ideas.

\subsection{Truncation-reconstruction algorithms}
\label{jf:sec-apdx:changing-truncation-threshold-does-not-matter}

A natural approach to sampling from a distribution $p$ given its Fourier coefficients through order $k = \Theta(1)$ is to set all higher-order coefficients to zero. The resulting function $p^{\leq k}$ sums to one but can take negative values, so a second step is needed to turn it into a probability distribution. This is for instance similar to the strategy used by Ref.~\cite{bremner2017achieving}. In such a truncation-reconstruction strategy, one may hope that the amount of Fourier mass truncated in the first step is negligible. We prove that the truncation operation actually has to remove at least a constant fraction 
of the total Fourier mass of the function whenever the latter is $\omega(1)$, which can be proven to imply that $p^{\leq k}$ may be far from any actual probability distribution in the worst case. In particular, this prevents an analysis similar to Ref.~\cite{bremner2017achieving} to be naively applied to the general case.

For $0\le k\le n$, consider the truncations $p^{\le k}$ and $p^{>k}$ defined in Appendix~\ref{jf:apdx-sec:fourier}. Their Fourier supports are disjoint. Parseval gives
\begin{align}
M_{>k}(p)&=2^n\|p^{>k}\|_2^2,
\label{jf:eq:link-tail-truncation}\\
M_{\le k}(p)&=2^n\|p^{\le k}\|_2^2.
\label{jf:eq:link-head-truncation}
\end{align}

\begin{theorem}[Fourier tail at a fixed cutoff]
\label{jf:thm:tail-sandwich}
For any probability distribution $p$ on $\{0,1\}^n$ and any $0\le k\le n$,
\begin{align}
\max\{M_{>k}(p),1\}
&\le M(p)
\le M_{>k}(p)+9^k\bigl(1+\sqrt{M_{>k}(p)}\bigr)^2.
\end{align}
\end{theorem}
\begin{proof}
The total mass is the sum of the masses below and above the cutoff, and $\widetilde p(0)=1$. These two facts give the lower bound. By Eq.~\eqref{jf:eq:link-head-truncation} and Lemma~\ref{jf:lma:bonami-2-1},
\begin{align}
M_{\le k}(p)
&=2^n\|p^{\le k}\|_2^2\\
&\le 9^k\|p^{\le k}\|_1^2
=9^k\|p-p^{>k}\|_1^2\\
&\le 9^k\bigl(1+\|p^{>k}\|_1\bigr)^2.
\end{align}
The last inequality uses $\|p\|_1=1$. Cauchy--Schwarz and Eq.~\eqref{jf:eq:link-tail-truncation} give
\begin{align}
\|p^{>k}\|_1&\le 2^{n/2}\|p^{>k}\|_2=\sqrt{M_{>k}(p)}.
\end{align}
Adding $M_{>k}(p)$ gives the upper bound.
\end{proof}

When $k$ is fixed, the factor $9^k$ is independent of $n$, so Theorem~\ref{jf:thm:tail-sandwich} compares the growth of the discarded mass with that of the total mass.

\begin{corollary}
For fixed cutoffs $i,j,k = \Theta(1)$,
\begin{align}
M(p)&=\Theta\bigl(1+M_{>k}(p)\bigr),\\
M_{>i}(p)&=O\bigl(1+M_{>j}(p)\bigr).
\end{align}
In particular, if $M(p)$ diverges along a sequence of distributions, then $M_{>k}(p)=\Theta(M(p))$ for every fixed $k$.
\end{corollary}
\begin{proof}
The first relation follows from Theorem~\ref{jf:thm:tail-sandwich} and $(1+\sqrt{x})^2\le 2(1+x)$ for $x\ge0$. The second follows by bounding $M_{>i}(p)$ by $M(p)$ and applying the first relation at cutoff $j$. If $M(p)$ diverges, the first relation forces $M_{>k}(p)$ to diverge as well.
\end{proof}

$M_{> k}$ is precisely the amount of Fourier mass removed by truncation, proving the result claimed above.

\subsection{Block-product approximations}
\label{jf:sec-apdx:block-product}

We consider a class of approximation strategy that, given the Fourier coefficients of a distribution $p$, approximates it by, up to a change of basis, a product of independent marginal blocks of at most logarithmic size, so that each block can be sampled in polynomial time from the corresponding Fourier coefficients. Many intuitive ideas for approximations fall in this class of distributions: it is the case of any algorithm that makes groups of parities, sample from them independently according to the corresponding marginals of $p$, and reconstruct the bitstring matching all the parities. We prove that this is not a good approximation to general probability distributions, by showcasing a distribution that has constant distance to any such block-product distribution.

To identify the coefficients used by a block, we first express its marginal as the law of a binary linear image.

\begin{lemma}[Fourier coefficients of a binary linear image]
\label{jf:lma:probability-linear-transform}
Let $A\in\mathbb F_2^{m\times n}$ and $X\sim p$ on $\mathbb F_2^n$. For every $b\in\mathbb F_2^m$,
\begin{align}
\Pr(AX=b)&=2^{-m}\sum_{t\in\mathbb F_2^m}(-1)^{t\cdot b}\widetilde p(A^Tt).
\end{align}
\end{lemma}
\begin{proof}
Let $p_A$ be the law of $AX$. Its Fourier coefficients are
\begin{align}
\widetilde{p_A}(t)
&=\sum_{b\in\mathbb F_2^m}(-1)^{t\cdot b}\sum_{x:Ax=b}p(x)\\
&=\sum_{x\in\mathbb F_2^n}(-1)^{(A^Tt)\cdot x}p(x)
=\widetilde p(A^Tt).
\label{jf:eq:fourier-coef-linear-transform}
\end{align}
Applying Fourier inversion in Eq.~\eqref{eq:appendix-fourier-inversion} to $p_A$ proves the claim.
\end{proof}

The image laws in Lemma~\ref{jf:lma:probability-linear-transform} supply the marginals for the independent blocks.

\begin{definition}[Block-product distribution]
\label{jf:def:block-product-distrib}
Let $A_\ell\in\mathbb F_2^{a_\ell\times n}$ for $\ell=1,\ldots,L$, where $\sum_{\ell=1}^L a_\ell=n$ and $a_\ell\le C\log_2 n$ for a fixed constant $C$. Let $A$ be the $n\times n$ matrix obtained by stacking the $A_\ell$, and assume it is invertible. The block-product distribution $p_{A_1,\ldots,A_L}$ is the law of $A^{-1}b$, where the blocks $b_\ell$ of $b$ are drawn independently from the respective laws of $A_\ell X$ for $X\sim p$.
\end{definition}

Lemma~\ref{jf:lma:probability-linear-transform} determines each block law from at most $2^{a_\ell}$ Fourier coefficients. Call a coefficient indexed by $s$ \emph{used} if $s$ belongs to $\operatorname{im} A_\ell^T$ for some $\ell$. Independence then fixes the remaining coefficients as products of used ones.

\begin{lemma}[Block-product Fourier coefficients]
\label{jf:lma:fourier-coefficients-block-product}
For any $s\in\mathbb F_2^n$, write $s=\sum_{\ell=1}^L s_{(\ell)}$ with $s_{(\ell)}\in\operatorname{im} A_\ell^T$. This decomposition is unique, and
\begin{align}
\widetilde{p_{A_1,\ldots,A_L}}(s)&=\prod_{\ell=1}^L \widetilde p(s_{(\ell)}).
\label{eq:iqp-block-product-factorization}
\end{align}
In particular, $p_{A_1,\ldots,A_L}$ matches every used coefficient of $p$.
\end{lemma}
\begin{proof}
Since $A$ is invertible, the rows of $A$ form a basis of $\mathbb F_2^n$. Let $t=(A^{-1})^Ts$ and write $t_\ell$ for the block of $t$ corresponding to $A_\ell$. Then $s=A^Tt=\sum_{\ell=1}^L A_\ell^Tt_\ell$, and uniqueness follows from the basis property. In particular, $s_{(\ell)}=A_\ell^Tt_\ell$.

Let $q$ be the law of $b$ before applying $A^{-1}$ and let $q_\ell$ be the law of $b_\ell$. Independence of the blocks and Eq.~\eqref{jf:eq:fourier-coef-linear-transform} give
\begin{align}
\widetilde q(t)
&=\sum_{b_1,\ldots,b_L}\prod_{\ell=1}^L (-1)^{t_\ell\cdot b_\ell}q_\ell(b_\ell)\\
&=\prod_{\ell=1}^L\widetilde{q_\ell}(t_\ell)
=\prod_{\ell=1}^L\widetilde p(A_\ell^Tt_\ell).
\end{align}
Applying Eq.~\eqref{jf:eq:fourier-coef-linear-transform} to $A^{-1}$ gives $\widetilde{p_{A_1,\ldots,A_L}}(s)=\widetilde q((A^{-1})^Ts)$, which proves Eq.~\eqref{eq:iqp-block-product-factorization}. If $s$ is used, it lies in a single summand of the decomposition, and every other summand contributes $\widetilde p(0)=1$.
\end{proof}

The kernel assigns order two a nonvanishing total weight at $\sigma^2=\Theta(n)$. To count the order-two parities matched directly, we bound the number of weight-two vectors in a block's row space.

\begin{lemma}[Weight-two vectors in a binary subspace]
\label{jf:lma:upper-bound-weight-2-in-vector-space}
A subspace $V\subseteq\mathbb F_2^n$ of dimension $d$ contains at most $\binom{d+1}{2}$ weight-two vectors.
\end{lemma}
\begin{proof}
On the coordinate indices, define $i\sim j$ if $e_i+e_j\in V$, where the $e_i$ are the standard basis vectors. This is an equivalence relation since $0\in V$ and $(e_i+e_j)+(e_j+e_k)=e_i+e_k$. A weight-two vector belongs to $V$ exactly when its two indices are in the same equivalence class.

Choose a representative for each class and let $R$ be the set of nonrepresentatives. For each $i\in R$, let $r(i)$ be its class representative. The vectors $e_i+e_{r(i)}$ lie in $V$ and are linearly independent because only the vector indexed by $i$ has a nonzero entry at coordinate $i\in R$. Hence $|R|\le d$. Each pair of equivalent but distinct indices consists of either two members of $R$ or a single member of $R$ and its representative. There are therefore at most $\binom{|R|}{2}+|R|=\binom{|R|+1}{2}$ such pairs.
\end{proof}

Summing the subspace bound over the blocks relates the total count to their sizes.

\begin{corollary}
\label{jf:lma:small-fraction-is-used}
A block-product approximation as in Definition~\ref{jf:def:block-product-distrib} uses at most $(C\log_2 n+1)n/2$ order-two coefficients.
\end{corollary}
\begin{proof}
The rows of $A_\ell$ are linearly independent since they belong to the row basis of $A$. Therefore $\operatorname{im} A_\ell^T$ has dimension $a_\ell$. Summing the bound from Lemma~\ref{jf:lma:upper-bound-weight-2-in-vector-space} over the blocks gives
\begin{align}
\sum_{\ell=1}^L\binom{a_\ell+1}{2}
&\le \frac{C\log_2 n+1}{2}\sum_{\ell=1}^L a_\ell
=\frac{C\log_2 n+1}{2}n.
\end{align}
\end{proof}

The blocks therefore use an $O(\log n/n)$ fraction of the $\binom{n}{2}$ order-two parities. The example below gives a squared error bounded away from zero on each remaining order-two parity.

\begin{theorem}[Worst-case order-two error]
\label{jf:thm:block-product-does-not-work}
For $n\ge2$, there exists a distribution $p$ on $\{0,1\}^n$ such that every block-product approximation $p_{A_1,\ldots,A_L}$ in Definition~\ref{jf:def:block-product-distrib} satisfies
\begin{align}
\frac{1}{\binom{n}{2}}\sum_{|s|=2}\bigl(\widetilde p(s)-\widetilde{p_{A_1,\ldots,A_L}}(s)\bigr)^2
&\ge \frac{1}{16}-O\left(\frac{\log n}{n}\right).
\label{eq:iqp-block-product-order-two-lower-bound}
\end{align}
\end{theorem}
\begin{proof}
Take $p=\tfrac12\delta_{0^n}+\tfrac12 u$, where $u$ is uniform on $\{0,1\}^n$. Its Fourier coefficient at $s=0$ is one, and at every $s\ne0$ it is $1/2$. If an order-two coefficient $s$ is unused, its decomposition in Lemma~\ref{jf:lma:fourier-coefficients-block-product} contains at least two nonzero summands. Equation~\eqref{eq:iqp-block-product-factorization} gives
\begin{align}
\widetilde{p_{A_1,\ldots,A_L}}(s)
&=2^{-|\{\ell:s_{(\ell)}\ne0\}|}\le\frac14.
\end{align}
Its squared distance to $\widetilde{p}(s) = 1/2$ is therefore at least $1/16$. Writing $U$ for the set of used order-two coefficients and applying Corollary~\ref{jf:lma:small-fraction-is-used}, we obtain
\begin{align}
\frac{1}{\binom{n}{2}}\sum_{|s|=2}\bigl(\widetilde p(s)-\widetilde{p_{A_1,\ldots,A_L}}(s)\bigr)^2
&\ge\frac{\binom{n}{2}-|U|}{16\binom{n}{2}}\\
&\ge \frac{1}{16}-O\left(\frac{\log n}{n}\right).
\end{align}
\end{proof}

For $\sigma^2=\Theta(n)$, the total weight $\binom{n}{2}\lambda_\sigma(2)$ at order two is bounded below by a positive constant. Thus Eq.~\eqref{eq:iqp-block-product-order-two-lower-bound} gives a constant lower bound on the MMD for this target as $n$ grows, uniformly over the choice of the blocks and the binary change of basis.

\section{An empirical spoofer: mixture of product distributions}

To make spoofing viable in practice, we adapt the provable construction of Sec.~\ref{subsec:guaranteed-deployment} to allow the optimization step to be performed heuristically. In particular, the model is relaxed to a uniform mixture of $m$ product distributions,
\begin{equation}
    q_P(x) = \frac{1}{m}\sum_{r=1}^{m}\prod_{j=1}^{n} p_{jr}^{x_j}\,(1-p_{jr})^{1-x_j},
    \label{eq:model}
\end{equation}
where $p_{jr}=\mathrm{sigmoid}(\lambda_{jr})$, with $nm$ real parameters $\lambda_{jr}$. Sampling is exact and trivial: pick a component $r$ uniformly at random, then draw each bit $j$ independently with probability $p_{jr}$.

A point mass $\delta_{x}$ is the limit of component $r$ as $p_{jr}\to x_j$ for every bit $j$, so the model contains, as a limit case, the mixtures of point masses produced by the provable construction; here all components are optimized jointly, by gradient descent instead of being added greedily.
\subsection{Exact calculation of parities}
\label{sec:emp_spoofer}

\noindent The parities of the model (i.e. Fourier coefficients) are
\begin{equation*}
    \mu_{q_P}(S)=\sum_{x}(-1)^{\sum_{j \in S}x_j}\,q_P(x)=\langle Z_{S}\rangle_{q_P} .
\end{equation*}
By linearity, the transform of the mixture is the average of the transforms of its components:
\begin{equation*}
    \mu_{q_P}(S)=\frac1m\sum_{r=1}^m \mu_{q_r}(S),\qquad
    q_r(x)=\prod_j p_{jr}^{x_j}(1-p_{jr})^{1-x_j}.
\end{equation*}
For a single component, the character also factorizes, since $(-1)^{\sum_{j \in S}x_j} = \prod_j (-1)^{s_j x_j}$, where $s_j = 1$ if $j \in S$ and $0$ otherwise. The sum over $x\in\{0,1\}^n$ then splits into a product of single-bit sums:
\begin{equation*}
\begin{aligned}
    \mu_{q_r}(S) &= \sum_{x} \prod_j (-1)^{s_j x_j} p_{jr}^{x_j} (1-p_{jr})^{1-x_j} \\
    &= \prod_{j=1}^n \sum_{x_j\in\{0,1\}} (-1)^{s_j x_j} p_{jr}^{x_j} (1-p_{jr})^{1-x_j}.
\end{aligned}
\end{equation*}
Each single-bit factor has only two terms:
\begin{equation*}
    \sum_{x_j\in\{0,1\}}(\cdots)=(1-p_{jr})+(-1)^{s_j}p_{jr}=
    \begin{cases}1, & s_j=0,\\ 1-2p_{jr}, & s_j=1.\end{cases}
\end{equation*}
Only the bits with $s_j=1$ contribute a non-trivial factor, so
\begin{equation}
    \mu_{q_P}(S) = \frac{1}{m}\sum_{r=1}^{m}
    % \underbrace{
        \prod_{j \in S}\big(1-2p_{jr}\big)
        % }_{\displaystyle\equiv\,\phi_j(S)} .
    \label{eq:model_coeffs}
\end{equation}
The computational cost of one coefficient is $O(m|S|)$. The single-bit marginals are read off the weight-one coefficients, $\Pr[X_j=1]=\tfrac12(1-\mu_{q_P}(\boldsymbol e_j))$.

\subsection{Training protocol}
\label{sec:training}
We train the factorized mixture to match the low-weight Fourier spectrum of the 784-qubit IQP circuit of Ref.~\cite{recio2025train}, pre-trained on binarized MNIST. To verify that our results are not specific to this dataset or model, we also target an IQP circuit trained on the genomics dataset of the same reference, as well as two Gaussian bosonic Born machines (GBBMs) trained on USPS and on the genomics dataset, whose Fourier coefficients are likewise classically accessible~\cite{kolarovszki2026generative}. These targets serve two purposes. First, because MNIST and USPS consist of handwritten digits, the samples generated by our spoofers can be assessed visually, which makes the comparison with the data and with data-trained spoofers immediate. Second, because both an IQP circuit and a GBBM have been trained on the genomics dataset~\cite{recio2025train, kolarovszki2026generative}, we can compare how well each type of quantum model is spoofed against a common data reference. We did not attempt a spoofing of the larger 1000 qubit IQP model trained on the \emph{``scale free network''} dataset of \cite{recio2025train}, as it did not have these properties, although the same procedures would equally apply.

In what follows, we use the MNIST IQP spoofer as the running example. The circuit coefficients $ \mu_{p_\theta}(S)$ are available either as Monte Carlo estimates or, at low weight, exactly. We denote by $\hat \mu_{p_\theta}(S)=\mu_{p_\theta}(S)+\eta(S)$ the available target, where $\eta(S)$ is zero-mean noise of variance $v(S)$, and by $\Delta(S)=\hat \mu_{p_\theta}(S)-\mu_{q_P}(S)$ the error of the model, so that $\mathrm{MMD}_\sigma^2=\mathbb{E}_{S\sim w_\sigma}[\Delta^2 - v]$ is an unbiased estimator. When the IQP coefficients are Monte Carlo estimates, the variance of the MMD$^2$ estimator is dominated by their noise, which accounts for $82$--$95\%$ of the squared standard error. Removing the coefficient noise from the targets therefore removes most of the variance of the loss.
For the circuit of Ref.~\cite{recio2025train} this is possible at the weights that matter. The circuit has only one- and two-body generators, with angles $\theta_i$ and $\theta_{ij}$. We can get an exact estimate of the coefficient by:

\begin{equation}
    \langle Z_{S}\rangle=\frac{1}{2^{|S|}}\sum_{\boldsymbol z\in\{\pm1\}^{|S|}}
    \cos\Big(2\sum_{i\in S}z_i\theta_i\Big)
    \prod_{j\notin S}\cos\Big(2\sum_{i\in S}z_i\theta_{ij}\Big),
    \label{eq:exact_coeff}
\end{equation}
The cost of one coefficient is $O(2^{|S|}\,|S|\,n)$, exponential in the weight but not in $n$. 

We use these exact coefficients at the low weights that carry the training windows, and train with the bandwidth schedule $\sigma=9.8\to7.4\to5.4$. Down to $\sigma=5.4$ the binomial window $b_\sigma(| S|)=\binom{n}{|S|}a_\sigma^{|S|}(1-a_\sigma)^{n-| S|}$ is concentrated at low weight, with mean weight at most $6.7$, so that the computational costs of coefficient evaluation remain feasible. With exact targets $v(S)=0$: the loss is the plain average of $\Delta^2$ over the batch, and its only variance on a batch of $B$ frequencies is $\Var_{ S}[\Delta^2]/B$, which decreases together with the error of the model.

Going to higher weights with the same computational resources requires Monte Carlo estimates of the coefficients, which we compute from the IQP circuit with IQPopt~\cite{armengol2026}. Their noise sets a floor on the loss: with $10^3$ samples per coefficient, the batch-to-batch fluctuations are still $\approx0.8\times10^{-6}$ at $50,000$ parity subsets per batch, and once the loss reaches this level the training curves stop decreasing and only fluctuate. Monte Carlo targets could improve the fit by introducing contributions from higher weight coefficients, but the amount of samples required to overcome the Monte Carlo noise floor would greatly increase the already high computational cost of the stochastic procedure. Luckily, for our purposes this was not necessary: training on exact coefficients alone already gives $\mathrm{MMD}^2$ between $10^{-7}$ and $10^{-6}$ on unseen Fourier coefficients, also outside of the training bandwidth schedule window (Table~\ref{tab:hyperparameters}) and with far less parity subsets per batch.

\subsubsection{Procedure}
\label{sec:procedure}

Each pool contains $10^6$ triples of the form $( S, \hat\mu_{p_\theta}(S), v(S))$, with $\hat \mu_{p_\theta}(S)=\langle Z_{ S}\rangle$ computed by Eq.~\eqref{eq:exact_coeff} and $v(S)=0$. Training then goes as follows.
\begin{itemize}
    \item[\textit{a)}] \emph{Initialization.} All components are set to the product distribution with the target single-bit marginals, extracted from the weight-one coefficients. Each component is then independently perturbed to break symmetry, yielding trainable starting point near the optimum of the large-$\sigma$ loss.

    \item[\textit{b)}] \emph{Bandwidth schedule.} We go through $\sigma=9.8\to7.4\to5.4$: coarse structure first, higher-order structure afterwards, within the low weights at which exact coefficients are computed.

    \item[\textit{c)}] \emph{Steps.} At each step a batch of triples is drawn from the training pool at the current $\sigma$, the loss is computed and the logits are updated with Adam.
\end{itemize}
The hyperparameters are collected in Table~\ref{tab:hyperparameters}.

\begin{table}[h]
    \centering
    \small
    \begin{tabular}{lcc}
    \hline\hline
    \multicolumn{3}{c}{\textbf{Dataset-specific}} \\
    \hline
    \textbf{Dataset} & Bits $n$ & Bandwidth schedule $\sigma$ \\
    \hline
    MNIST    & 784 & 9.8, 7.4, 5.4 \\
    Genomics & 805 & 10.0, 7.7, 5.4 \\
    USPS     & 256 & 5.0, 4.0, 3.5 \\
    \hline
    \multicolumn{3}{c}{\textbf{Common to all datasets}} \\
    \hline
    \multicolumn{2}{l}{Mixture components $m$} & $10^4$, $10^3$ \\
    \multicolumn{2}{l}{Initialization noise} & Gaussian with variance $0.1$ \\
    \multicolumn{2}{l}{Optimizer} & Adam, learning rate 0.1 \\
    \multicolumn{2}{l}{Pool size per $\sigma$} & $10^6$ \\
    \multicolumn{2}{l}{Steps per bandwidth} & $5\times10^3$ \\
    \multicolumn{2}{l}{Parity subset per training step} & $5\times10^3$ \\
    \multicolumn{2}{l}{Target coefficients} & exact \\
    \multicolumn{2}{l}{Test bandwidths $\sigma$} & 4, 5, \dots, 15 \\
    \multicolumn{2}{l}{Test parity subsets} & $2\times10^5$ \\
    \hline\hline
    \end{tabular}
    \caption{\label{tab:hyperparameters} \textbf{Training and evaluation hyperparameters.} Only the number of bits and the training bandwidth schedule depend on the dataset; all other settings are shared.}
\end{table}

\subsubsection{Results}
\label{sec:results}

\begin{figure}[tbp]
    \centering
    \begin{minipage}[t]{0.4\linewidth}
        \centering
        \includegraphics[width=\linewidth]{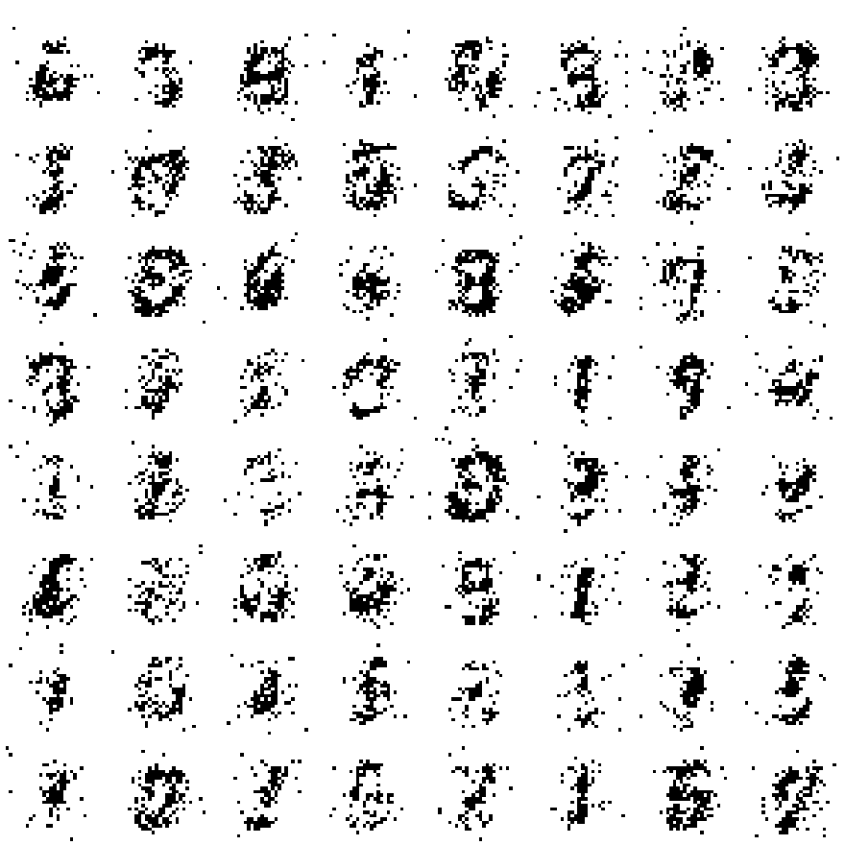}
    \end{minipage}
    \hfill
    \begin{minipage}[t]{0.4\linewidth}
        \centering
        \includegraphics[width=\linewidth]{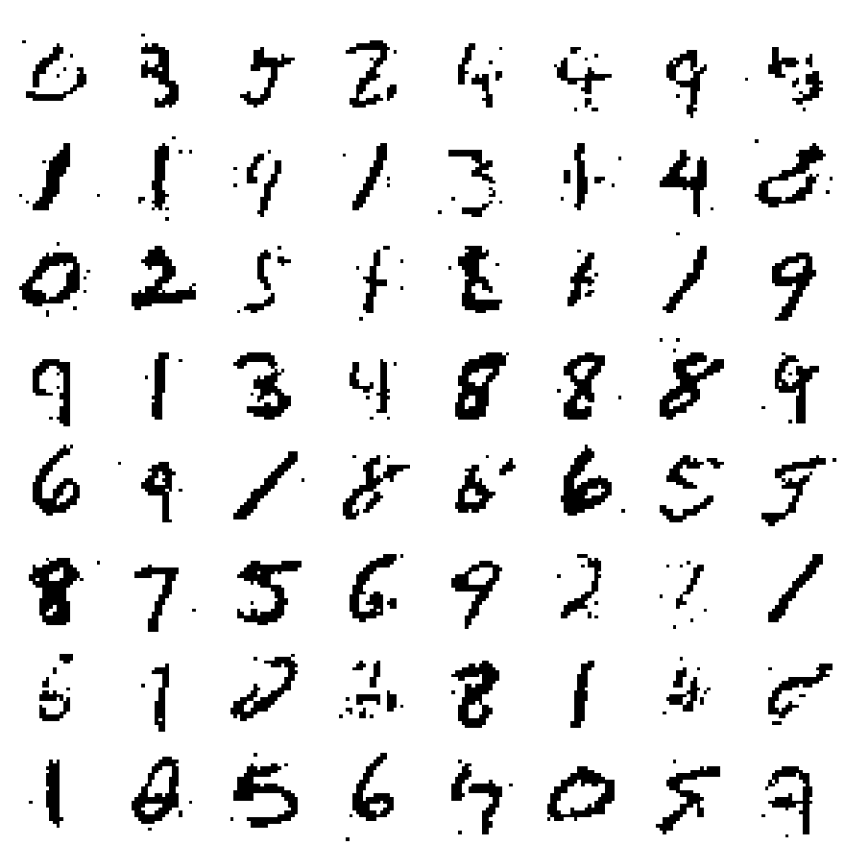}
    \end{minipage}
    \caption{\textbf{Samples of the spoofers.} Left: spoofer with $m=10^4$ components trained on the exact coefficients of the 784-qubit MNIST IQP circuit. Right: spoofer with $m=10^3$ components trained directly on the Fourier coefficients of binarized MNIST. Both are trained along the schedule $\sigma=9.8\to7.4\to5.4$.}
    \label{fig:samples}
\end{figure}

As a capacity check, the spoofer with $m=10^3$ is first trained directly on the Fourier coefficients of binarized MNIST. The samples are clean, recognizable digits (Fig.~\ref{fig:samples}, right), and training and validation losses both go down to low values with no significant gap. A modest number of product components is therefore enough to represent the structure of MNIST that the MMD sees at these bandwidths. We repeat this check with $m=10^4$ on MNIST, USPS and the genomics dataset.

With the MNIST-trained IQP circuit as target, we train mixtures with $m=10^4$ components on exact coefficients, following Sec.~\ref{sec:procedure}. The other quantum targets, namely the genomics IQP circuit and the two GBBMs, are spoofed by mixtures with the same number of components. We report their performance in Sec.~\ref{subsec:practical-deployment}.

\begin{figure}[tbp]
    \centering
    \includegraphics[width=0.6\linewidth]{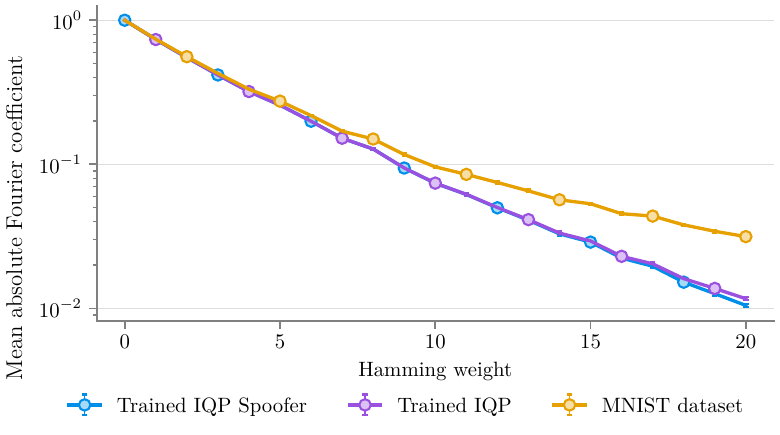}
    \caption{\textbf{Fourier spectrum by Hamming weight.} Mean absolute Fourier coefficient at Hamming weight $k$ for the IQP circuit (exact), the spoofer with $m=10^4$ trained on exact coefficients, and binarized MNIST.}
    \label{fig:fourier_decay}
\end{figure}

To assess the smoothness of the distribution, we compute the decay in magnitude of the Fourier coefficients with increasing Hamming weight. Figure~\ref{fig:fourier_decay} shows the mean absolute values of coefficients at each low Hamming weight $k=|S|$ for the IQP circuit, the spoofer with $m=10^4$ and the binarized MNIST dataset. The circuit spectrum decays clearly, roughly exponentially, from $\approx0.75$ at $k=1$ to $\approx0.03$ at the largest weight shown. Such a decay is consistent with a smooth distribution, in the sense that its high-order correlations are suppressed. The spoofer follows this decay up to the largest weight shown. The MNIST coefficients coincide with those of the circuit up to $k\approx5$ and decay more slowly beyond, ending about a factor two above at the largest weight shown. In other words, the circuit distribution is smoother than the data, with the spoofer roughly matching such smoothness.

We can now sample from the trained spoofer, and have a rough visual assessment of our solution's quality.
The samples of the spoofer trained on the circuit (Fig.~\ref{fig:samples}, left) are visibly worse than those trained on MNIST (Fig.~\ref{fig:samples}, right): the digits are recognizable but noisy. We attribute this degradation to the IQP circuit rather than to the spoofer, on the basis of three observations. First, the same model with the same hyperparameters, only with fewer components ($m=10^3$), produces clean digits when the target is MNIST, which indicates that it is not capacity-limited at this level. Second, the spoofer is at MMD$^2\lesssim10^{-6}$ from the circuit (Sec.~\ref{subsec:practical-deployment}), with errors below the percent level on the coefficients up to weight $10$ for $m=10^4$ (Appendix~\ref{sec:coeff_errors}). That is, it reproduces the circuit's distribution faithfully under this metric, so that, if the circuit's distribution were close to MNIST, the spoofer's samples would be close to MNIST as well. Third, the circuit's coefficients are consistently smaller than those of MNIST beyond weight $5$ (Fig.~\ref{fig:fourier_decay}).
This is consistent with Ref.~\cite{recio2025train}, where the test MMD$^2$ of the IQP model was comparable to MNIST corrupted by pixel noise at level $0.3$, with weaker correlations than the data.

\subsubsection{Coefficient errors by weight}
\label{sec:coeff_errors}
\begin{figure}[tbp]
    \centering
    \includegraphics[width=0.6\linewidth]{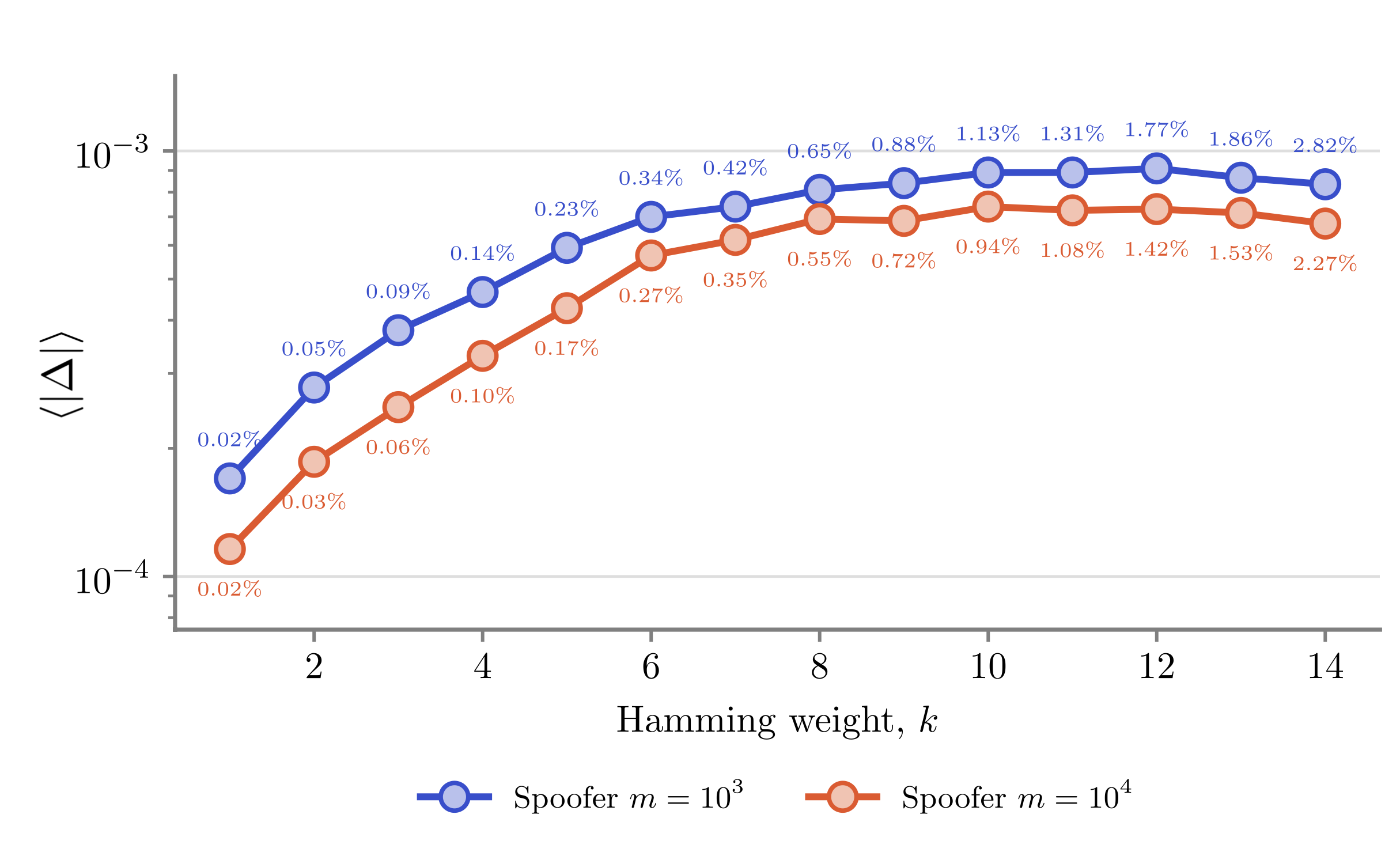}
    \caption{\textbf{Coefficient errors by Hamming weight.} Mean absolute error $\langle|\mu_{q_P}(S)-\mu_{p_\theta}( S)|\rangle$ between spoofer and exact IQP coefficients at Hamming weight $k$, for $m=10^3$ and $m=10^4$. The labels give the error relative to the average magnitude of the coefficients at that weight.}
    \label{fig:fourier_errors}
\end{figure}

We now report the Hamming-weight-wise errors of the spoofer trained on the IQP circuit, which are summarized in Sec.~\ref{sec:results}. Figure~\ref{fig:fourier_errors} shows the mean absolute error $\langle|\Delta|\rangle$ at each weight $k$; we discuss $m=10^4$, and the curve for $m=10^3$ is shown for reference. For $m=10^4$ the error grows from $\approx10^{-4}$ at $k=1$ to $\approx7\times10^{-4}$ at $k\approx10$, and then stays flat. Relative to the average magnitude of the coefficients $\langle|\mu_{p_\theta}|\rangle$, the error is below $0.3\%$ up to $k=6$ and reaches about $2\%$ at the largest weight shown, as the coefficients keep decreasing while the error saturates.

\section{A tree-based Bayesian sampler}
\label{app:bayesian-sampler}

\begin{figure}[!ht]
\centering
\begin{tikzpicture}[
  box/.style={line width=0.9pt, rounded corners=2pt, align=center, font=\small, text width=2.7cm, minimum height=1.9cm, inner sep=4pt},
  inputbox/.style={box, draw=paperPurple, fill=paperPurple!24!white},
  momentbox/.style={box, draw=paperBlue, fill=paperBlue!24!white},
  processingbox/.style={box, draw=paperTeal, fill=paperTeal!24!white},
  flow/.style={-{Stealth[length=2mm]}, line width=0.6pt},
  query/.style={flow, dashed}
]
\node[inputbox] (circuit) at (0,2.9) {Trained IQP circuit\\Parameters};
\node[momentbox] (provider) at (3.3,2.9) {Moment queries\\Parity expectations};
\node[inputbox] (data) at (6.6,2.9) {Training dataset\\Binary samples};
\node[momentbox] (pairs) at (0,0) {Unary and pair\\moments};
\node[processingbox] (graph) at (3.3,0) {Construct graph\\Order and parents};
\node[momentbox] (family) at (6.6,0) {Query all subset\\moments per family};
\node[processingbox] (tables) at (9.9,0) {Local inverse transform\\Joint to conditional tables};
\node[processingbox] (samples) at (13.2,0) {Sample in order\\Conditional draws};
\draw[flow] (circuit) -- (provider);
\draw[flow] (data) -- (provider);
\draw[query] (provider.south) -- (3.3,1.45) -| (pairs.north);
\draw[query] (provider.south) -- (3.3,1.45) -| (family.north);
\draw[flow] (pairs) -- (graph);
\draw[flow] (graph) -- (family);
\draw[flow] (family) -- (tables);
\draw[flow] (tables) -- (samples);
\end{tikzpicture}
\caption{\textbf{Construction of the tree-based sampler.} We obtain parity moments either from a trained circuit or by averaging over training samples. Purple denotes input sources, blue moment acquisition, and teal classical processing and sampling. Solid arrows indicate the construction sequence, and dashed arrows indicate the two stages at which we query moments. Unary and pair moments determine the ordering and parent sets. After selecting these sets, we query every subset moment of each family, reconstruct its joint table by an inverse Walsh--Hadamard transform, and form the conditional tables used for sequential sampling.}
\label{fig:bn-pipeline}
\end{figure}
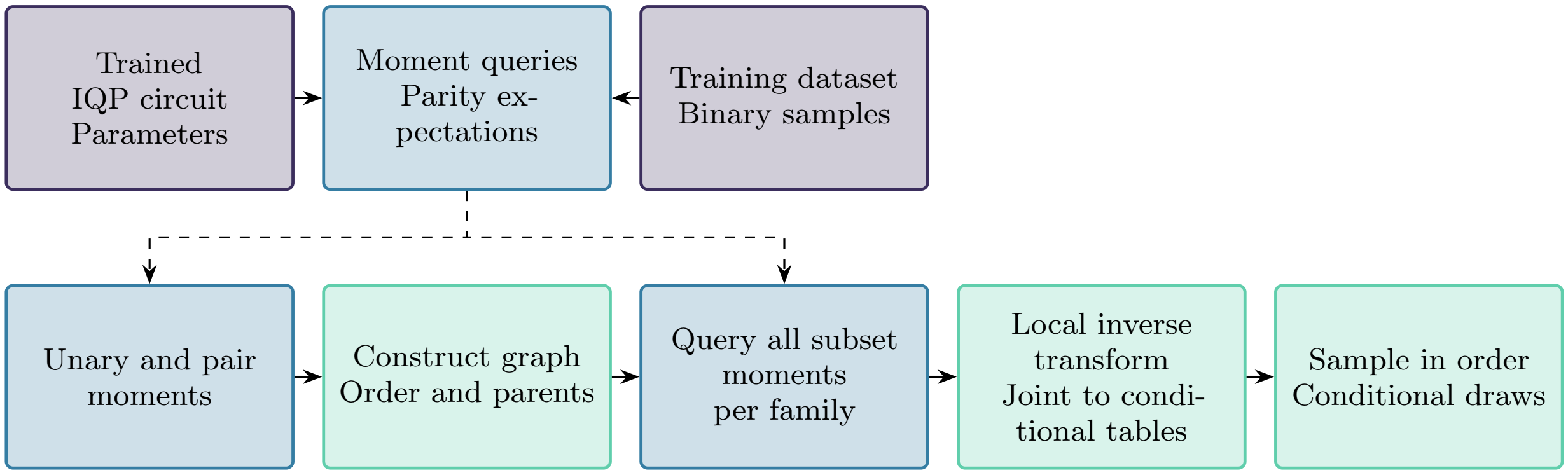

We construct a classical sampler for a binary distribution from moments on
small subsets of variables. The target may be the output distribution of a
trained instantaneous quantum polynomial (IQP) circuit or the empirical
distribution of a training dataset. We reconstruct local probability tables
from their complete Walsh--Hadamard spectra and use these tables to specify
a Bayesian network with at most $k$ parents per variable, following the
construction in Fig.~\ref{fig:bn-pipeline}. The resulting
sampler approximates the target by retaining selected dependencies in its
chain-rule factorization, while the local table size remains bounded by
$2^{k+1}$.

\subsection{From moments to local probabilities}

For a bit string $\bm b\in\{0,1\}^n$, we use spins $s_i=(-1)^{b_i}$ and
write $p(\bm s)$ for the target distribution. For an index set
$\mathcal S\subseteq\{1,\ldots,n\}$, we define the parity function and its
moment by
\begin{equation}
 \chi_{\mathcal S}(\bm s)=\prod_{i\in\mathcal S}s_i,
 \qquad
 m_{\mathcal S}=\mathbb E_p[\chi_{\mathcal S}(\bm s)],
 \qquad m_{\varnothing}=1.
 \label{eq:bn-moments}
\end{equation}
For a circuit output, $m_{\mathcal S}$ is the expectation value of the
Pauli string $Z_{\mathcal S}=\prod_{i\in\mathcal S}Z_i$. For $N$ training
samples, we replace the expectation in Eq.~\eqref{eq:bn-moments} by the
sample mean, so the same construction applies to either source of moments.

The parity functions form an orthogonal basis on the Boolean
cube~\cite{o2021analysis}. In particular, expanding the indicator of a local
configuration as $\prod_{i\in\mathcal B}(1+s_i S_i)/2$ and taking its
expectation over the random spins $S_i$ gives
\begin{equation}
 p(\bm s_{\mathcal B})
 =2^{-d}\sum_{\mathcal S\subseteq\mathcal B}
 m_{\mathcal S}\chi_{\mathcal S}(\bm s_{\mathcal B}),
 \qquad d=|\mathcal B|.
 \label{eq:bn-inversion}
\end{equation}
Thus the $2^d$ subset moments, including $m_{\varnothing}$, determine the
entire marginal on $\mathcal B$. We evaluate Eq.~\eqref{eq:bn-inversion}
with an inverse fast Walsh--Hadamard transform in $O(d2^d)$
operations~\cite{fino1976}.
Here locality refers to the number of variables in $\mathcal B$, which need
not be spatially adjacent. Using all empirical subset moments reconstructs
the empirical histogram on $\mathcal B$ exactly, before numerical repair.

\subsection{Selecting dependencies and constructing the sampler}

We fix an ordering $\pi=(v_1,\ldots,v_n)$ and select a parent set
$\mathcal P_{v_t}\subseteq\{v_1,\ldots,v_{t-1}\}$ with
$|\mathcal P_{v_t}|\leq k$. Restricting parents to earlier variables makes
the graph acyclic, as required for a Bayesian network~\cite{koller2009}.
For each variable $v$, we query every nonempty subset moment of its family
$\mathcal F_v=\{v\}\cup\mathcal P_v$. Applying
Eq.~\eqref{eq:bn-inversion} to this family gives the conditional table
\begin{equation}
 c_v(a\mid\bm s_{\mathcal P_v})
 =\frac{p(s_v=a,\bm s_{\mathcal P_v})}
 {\sum_{a'\in\{-1,+1\}}p(s_v=a',\bm s_{\mathcal P_v})},
 \qquad a\in\{-1,+1\},
 \label{eq:bn-conditional}
\end{equation}
whenever the denominator is positive. We then define
\begin{equation}
 p_{\mathrm{BN}}(\bm s)
 =\prod_{t=1}^{n}c_{v_t}(s_{v_t}\mid\bm s_{\mathcal P_{v_t}}).
 \label{eq:bn-factorization}
\end{equation}
We generate independent samples by visiting the variables in the order
$\pi$ and drawing each spin from its conditional table, using the parent
values already drawn. Successively summing Eq.~\eqref{eq:bn-factorization}
in reverse order gives unity, so the sampler is normalized without a global
partition-function calculation.

To choose the ordering and parents, we first query all unary and pair
moments. These moments determine the pair distributions through
\begin{equation}
 p(s_i=a,s_j=b)=\frac{1+a m_{\{i\}}+b m_{\{j\}}+ab m_{\{i,j\}}}{4},
 \label{eq:bn-pairs}
\end{equation}
from which we compute the pairwise mutual information $I_p(s_i,s_j)$.
We order variables by decreasing $\sum_{j\ne i}I_p(s_i,s_j)$ and select up
to $k$ predecessors per variable by their mutual information with that
variable. An optional threshold excludes weak dependencies. We also
construct a maximum-weight spanning tree with mutual-information edge
weights, following Chow and Liu~\cite{chow1968}, and retain a node's rooted
tree parent whenever it precedes that node and passes the chosen threshold.
The remaining parent slots are filled by the ranking above. Pairwise
ranking is a heuristic because it can select redundant parents or miss
dependencies that appear only at higher order.

With exact moments and unmodified tables, each conditional in
Eq.~\eqref{eq:bn-conditional} agrees with the target on parent configurations
of positive target probability. Global agreement additionally requires
that each variable be conditionally independent of its omitted predecessors
given its parents. Taking every predecessor as a parent recovers the full
chain rule, whereas a smaller parent set can change even unary marginals
because the parents are themselves sampled from $p_{\mathrm{BN}}$.

\subsection{Estimated moments and empty configurations}

Estimated moments can produce negative entries in a reconstructed family
table. We replace entries below a positive floor $\varepsilon$ by
$\varepsilon$ and normalize each table before forming its conditionals.
This repair gives valid conditional distributions but changes the supplied
moments, so the exactness statements above apply to unmodified exact
tables. For an unobserved parent configuration, flooring both child entries
would give an arbitrary probability of $1/2$. We instead use the child's
unary marginal when the repaired parent mass is at most $4\varepsilon$.
The floor
must be small relative to resolved probability masses, particularly when
the number of parent configurations approaches the training sample count.

\subsection{A numerical example}

\begin{figure}[t]
\centering
\includegraphics[width=\linewidth]{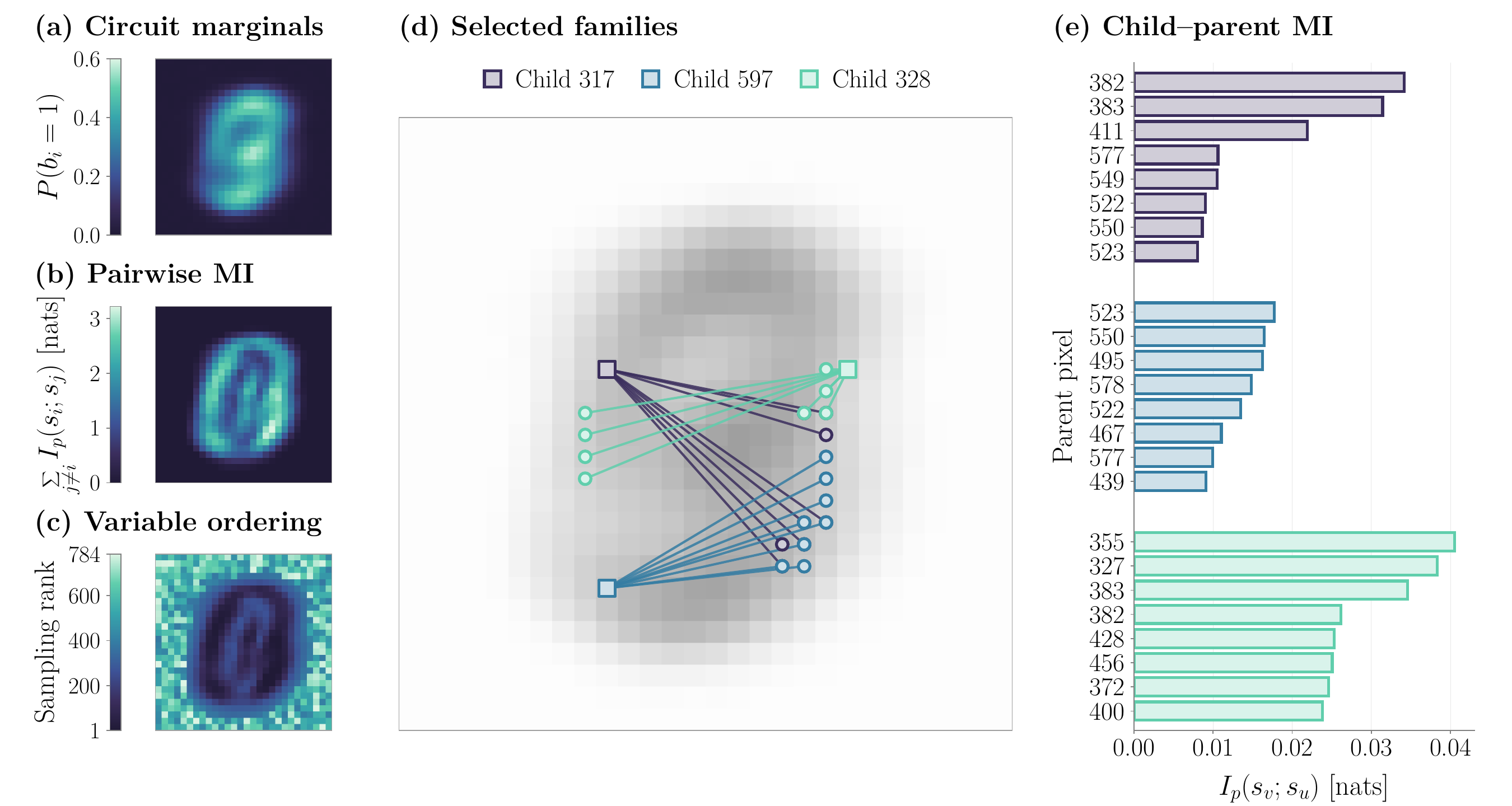}
\caption{\textbf{A demonstration of Bayesian-network construction.}
We construct the sampler from moments of the trained 784-qubit MNIST IQP
circuit, with at most eight parents per variable.
(a) Circuit pixel marginals $\Pr(b_i=1)$.
(b) Total pairwise mutual information
$\sum_{j\ne i}I_p(s_i,s_j)$ for each pixel, in nats.
(c) Sampling rank obtained by ordering pixels by decreasing total mutual
information, with dark pixels sampled earlier.
(d) Three example families overlaid on the circuit marginal image in gray.
Colored squares indicate child pixels, circles indicate their parents,
and lines connect each child to its parents. Blue, orange, and green
identify the three children listed in the legend.
(e) Child--parent mutual information for the same families, sorted within
each family. Bar colors match panel (d), and the vertical axis gives the
parent pixel index. Pixel indices are zero-based in row-major order,
whereas sampling ranks start at one. All links use the same styling
irrespective of their spatial extent.}
\label{fig:bn-mnist-structure}
\end{figure}

We consider IQP circuit trained binarized MNIST dataset from Ref.~\cite{recio2025train}. 
The pairwise moments determine both the ordering and the selected parent sets shown in
Fig.~\ref{fig:bn-mnist-structure}. We use these sets to specify the families
whose complete subset moments enter the local reconstruction in
Eq.~\eqref{eq:bn-inversion}.

\subsection{Results on different datasets}

\begin{figure}[!t]
    \centering
    \includegraphics[width=\linewidth]{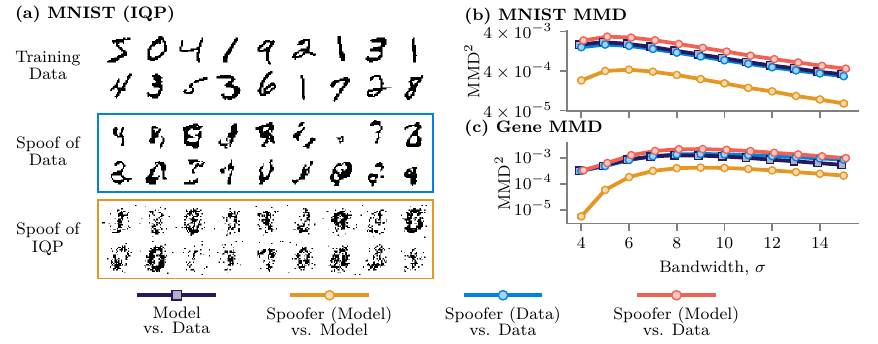}
    \caption{\textbf{Tree-based sampler performance for trained IQP circuits.}
    We evaluate the tree-based sampler constructed from moments of a trained IQP circuit or from empirical moments of the training dataset.
    (a) Twelve binarized MNIST digits in $2\times 6$ grids drawn from the training dataset (top, black label), the sampler built from training-data moments (middle, teal label ``Tree-based (data)''), and the sampler built from circuit moments (bottom, orange label ``Tree-based (IQP)'').
    (b) Estimated squared Maximum Mean Discrepancy ($\mathrm{MMD}^2$) on binarized MNIST as a function of the kernel bandwidth $\sigma \in \{4,\ldots,15\}$ on a logarithmic vertical scale.
    (c) Estimated $\mathrm{MMD}^2$ on the Gene dataset over the same bandwidth range.
    In panels (b) and (c), solid curves with circular markers show the trained IQP circuit against the training dataset (blue, ``IQP vs.\ train''), the circuit-moment sampler against the trained IQP circuit (orange, ``Spoofer (IQP) vs.\ IQP''), and the data-moment sampler against the training dataset (teal, ``Spoofer (data) vs.\ train'').
    Vertical error bars indicate one standard error of the $\mathrm{MMD}^2$ estimator and are smaller than the markers where not visible.}
    \label{fig:tree_based_iqp_mmd}
\end{figure}

We consider four quantum targets: IQP circuits trained on MNIST and genomic data~\cite{recio2025train}, and Gaussian bosonic models trained on USPS digits and genomic data~\cite{kolarovszki2026generative}. We fit the tree-based sampler (with $k=12$) on multiple datasets and QCBM models. In Fig.~\ref{fig:tree_based_iqp_mmd}, across all tested bandwidths on both datasets (MNIST and Genomic), the tree-based sampler applied to the IQP circuit is closer to the trained IQP circuit in $\mathrm{MMD}^2$ than the trained IQP circuit is to the training dataset, whereas the tree-based sampler applied directly to the data yields $\mathrm{MMD}^2$ values close to those of the trained IQP circuit relative to the training dataset.

\begin{figure}[!h]
    \centering
    \includegraphics[width=\linewidth]{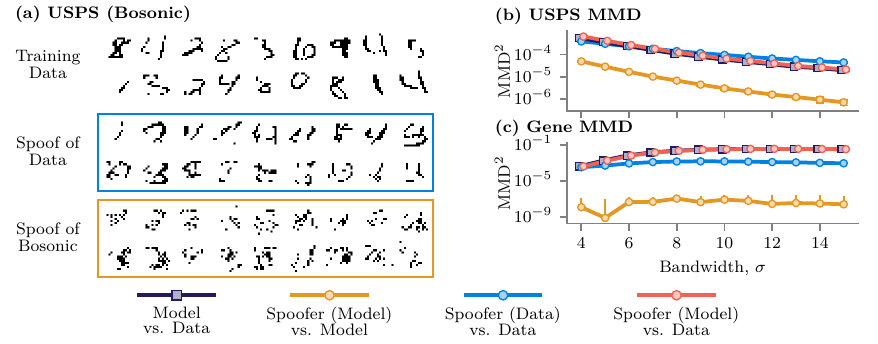}
    \caption{\textbf{Tree-based sampler performance for trained bosonic models.}
    We evaluate the tree-based sampler constructed from moments of a trained bosonic model or from empirical moments of the training dataset.
    (a) Twelve binarized USPS digits in $2\times 6$ grids drawn from the training dataset (top, black label), the sampler built from training-data moments (middle, teal label ``Tree-based (data)''), and the sampler built from bosonic-model moments (bottom, orange label ``Tree-based (bosons)'').
    (b) Estimated squared MMD ($\mathrm{MMD}^2$) on binarized USPS as a function of the kernel bandwidth $\sigma \in \{4,\ldots,15\}$ on a symmetric logarithmic vertical scale.
    (c) Estimated $\mathrm{MMD}^2$ on the Gene dataset over the same bandwidth range, plotted on a symmetric logarithmic vertical scale that accommodates small negative estimates near zero.
    In panels (b) and (c), solid curves with circular markers show the trained bosonic model against the training dataset (blue, ``bosons vs.\ train''), the bosonic-moment sampler against the trained bosonic model (orange, ``Spoofer (bosons) vs.\ bosons''), and the data-moment sampler against the training dataset (teal, ``Spoofer (data) vs.\ train'').
    Vertical error bars indicate one standard error of the $\mathrm{MMD}^2$ estimator and are smaller than the markers where not visible.}
    \label{fig:tree_based_bosons_mmd}
\end{figure}

Next, we consider bosonic circuits in Fig.~\ref{fig:tree_based_bosons_mmd}. On USPS, the tree-based sampler applied to the bosonic circuits stays more than an order of magnitude below the $\mathrm{MMD}^2$ between the trained bosonic model and the training dataset across all tested bandwidths, while the tree-based sampler applied to the dataset lies above the trained bosonic model relative to the training dataset. On the Gene dataset, the tree-based sampler applied to the bosonic circuits fluctuates around zero within error bars across the entire tested bandwidth range, and the tree-based sampler applied to the dataset remains below the trained bosonic model relative to the training dataset.

\section{Hardness of matching selected moments}
\label{app:moment-matching-hardness}

Theorem~\ref{thm:classical-deployment} concerns the Gaussian weights in Eq.~\eqref{eq:framework-mmd}. Here we consider weights concentrated on parities selected by a graph. We encode colorings by bit strings and average over color relabelings to obtain the target moments. The deviation from these moments bounds the expected number of monochromatic edges, which connects moment matching to approximate coloring.

Let $G=(V,E)$ be a finite simple undirected graph with $n=|V|$ and $|E|\ge 1$. A $4$-coloring is a map $c:V\to\mathcal C=\{A,B,C,D\}$. It is proper if adjacent vertices have distinct colors. We encode the four colors by the bit pairs
\begin{align}
    \phi(A)&=(0,0),\qquad \phi(B)=(1,0),\qquad
    \phi(C)=(0,1),\qquad \phi(D)=(1,1).
    \label{eq:hardness-color-encoding}
\end{align}
A string $b\in\{0,1\}^{2n}$ records the color of $v$ in $(b_{v,1},b_{v,2})=\phi(c(v))$. Because $\phi$ is a bijection,
\begin{align}
    c(v)=c(w)&\quad\Longleftrightarrow\quad (b_{v,1},b_{v,2})=(b_{w,1},b_{w,2}).
\end{align}
Write $Z_{v,a}=(-1)^{b_{v,a}}$ when evaluating the bit parity on $b$. Expectations of products of these signs are the moments $\mu_p(S)$ of Eq.~\eqref{eq:framework-parities}.

We associate with each edge $e=\{v,w\}$ the functional
\begin{align}
    E_e(b)&=Z_{v,1}Z_{v,2}Z_{w,1}Z_{w,2}+Z_{v,1}Z_{w,1}+Z_{v,2}Z_{w,2}.
    \label{eq:hardness-edge-functional}
\end{align}

\begin{lemma}[Parity characterization of proper edges]
\label{lem:hardness-edge-parities}
Let $c$ be the coloring encoded by $b$. For every edge $e=\{v,w\}$,
\begin{align}
    E_e(b)&=4\delta_{c(v),c(w)}-1
    =\begin{cases}
        3, & c(v)=c(w),\\
        -1, & c(v)\ne c(w).
    \end{cases}
    \label{eq:hardness-edge-identity}
\end{align}
Consequently, $b$ encodes a proper coloring if and only if $E_e(b)=-1$ for every edge.
\end{lemma}
\begin{proof}
Fix an edge and write $x=Z_{v,1}Z_{w,1}$ and $y=Z_{v,2}Z_{w,2}$. The four-bit term in Eq.~\eqref{eq:hardness-edge-functional} is $xy$, so
\begin{align}
    E_e(b)&=xy+x+y=(1+x)(1+y)-1.
\end{align}
Each factor is either zero or two. Both factors equal two precisely when $x=y=1$, which means that the two bit pairs agree. The product is then four, giving $E_e(b)=3$. For different bit pairs the product vanishes, giving $E_e(b)=-1$. Applying this identity to every edge gives the characterization.
\end{proof}

Relabeling the colors of a proper coloring by any permutation gives another proper coloring. Let $p_c^\star$ be the law obtained by drawing $\pi$ uniformly from the group $S_4$ of color permutations and returning the string $b^{(\pi\circ c)}$ that encodes $\pi\circ c$. Thus for a function $F$ of the encoded string,
\begin{align}
    \mathbb E_{b\sim p_c^\star}[F(b)]&=\frac{1}{24}\sum_{\pi\in S_4}F(b^{(\pi\circ c)}).
    \label{eq:hardness-permutation-average}
\end{align}
The sum is over permutations, so any repeated colorings are included with their multiplicities.

\begin{lemma}[Color-symmetrized parity averages]
\label{lem:hardness-symmetrized-moments}
For any coloring $c$ and each vertex $v$, the one-vertex averages satisfy
\begin{align}
    \mathbb E_{p_c^\star}[Z_{v,1}]&=\mathbb E_{p_c^\star}[Z_{v,2}]
    =\mathbb E_{p_c^\star}[Z_{v,1}Z_{v,2}]=0.
    \label{eq:hardness-single-vertex-moments}
\end{align}
If $c$ is proper, then on each edge $\{v,w\}$,
\begin{align}
    \mathbb E_{p_c^\star}[Z_{v,1}Z_{w,1}]
    &=\mathbb E_{p_c^\star}[Z_{v,2}Z_{w,2}]
     =\mathbb E_{p_c^\star}[Z_{v,1}Z_{v,2}Z_{w,1}Z_{w,2}]
     =-\frac{1}{3}.
    \label{eq:hardness-symmetrized-edge-moments}
\end{align}
\end{lemma}
\begin{proof}
Write $\phi_a(X)$ for bit $a$ of a color $X$. Equation~\eqref{eq:hardness-color-encoding} gives the values of $\zeta_a(X)=(-1)^{\phi_a(X)}$ for $a=1,2$ and of $\zeta_{12}=\zeta_1\zeta_2$.
\begin{align}
    &\begin{array}{c|rrrr}
       & A & B & C & D\\ \hline
       \zeta_1 & +1 & -1 & +1 & -1\\
       \zeta_2 & +1 & +1 & -1 & -1\\
       \zeta_{12} & +1 & -1 & -1 & +1
    \end{array}
\end{align}
Each row sums to zero. On the relabeled coloring $\pi\circ c$, the corresponding one-vertex parities are $\zeta_a(\pi(c(v)))$ and $\zeta_{12}(\pi(c(v)))$. For a fixed color $X_0$, each image $\pi(X_0)$ occurs under $3!$ permutations. Thus $\pi(c(v))$ is uniform on $\mathcal C$, and the zero row sums make the one-vertex averages vanish in Eq.~\eqref{eq:hardness-permutation-average}.

For distinct $X_0,Y_0$, every ordered pair of distinct images occurs under $2!$ permutations. Hence $(\pi(X_0),\pi(Y_0))$ is uniform over the $12$ ordered pairs of distinct colors. For any row $f$ of the table, completing the sum to all ordered pairs gives
\begin{align}
    \sum_{\substack{X,Y\in\mathcal C\\X\ne Y}} f(X)f(Y)
    &=\left(\sum_{X\in\mathcal C}f(X)\right)^2-\sum_{X\in\mathcal C} f(X)^2\\
    &=-4.
    \label{eq:hardness-balanced-pair-sum}
\end{align}
For an edge of a proper coloring, take $X_0=c(v)$ and $Y_0=c(w)$. Each of the three products in Eq.~\eqref{eq:hardness-edge-functional} has the form $f(\pi(X_0))f(\pi(Y_0))$, with $f=\zeta_{12},\zeta_1,\zeta_2$, respectively. Dividing Eq.~\eqref{eq:hardness-balanced-pair-sum} by $12$ gives $-1/3$ for each average.
\end{proof}

The pair calculation applies to any two vertices with distinct colors. For vertices of the same color, the products equal one for every relabeling. On a properly colored edge the three averages sum to $-1$, as required by Eq.~\eqref{eq:hardness-edge-identity}. The permutation average gives the individual values.

We use the edge values in Eq.~\eqref{eq:hardness-symmetrized-edge-moments} as targets. For each edge $e=\{v,w\}$, let $\mathcal S_e$ contain the three supports in Eq.~\eqref{eq:hardness-edge-functional}, namely $\{(v,1),(w,1)\}$, $\{(v,2),(w,2)\}$, and $\{(v,1),(v,2),(w,1),(w,2)\}$. Assign weight $1/(3|E|)$ to each of these supports over all edges and zero to the others. The generalized squared MMD and the mean-square deviation from the ideal edge moments are
\begin{align}
    \Delta_G(p,q)
    &=\frac{1}{3|E|}\sum_{e\in E}\sum_{S\in\mathcal S_e}
        [\mu_p(S)-\mu_q(S)]^2,
    \label{eq:hardness-generalized-mmd}\\
    \Delta_G(q)
    &=\frac{1}{3|E|}\sum_{e\in E}\sum_{S\in\mathcal S_e}
        [\mu_q(S)+1/3]^2.
    \label{eq:hardness-moment-deviation}
\end{align}
If $G$ is $4$-colorable, the relabeling ensemble of any proper coloring attains $\min_p\Delta_G(p)=0$ by Lemma~\ref{lem:hardness-symmetrized-moments}. Moreover, $\Delta_G(q)=\Delta_G(p_c^\star,q)$ for any such $c$. The selected target values are therefore exactly realizable and specified by $G$ alone.

Let $m(b)$ denote the number of monochromatic edges in the coloring encoded by $b$. Taking the expectation of the edge identity in Lemma~\ref{lem:hardness-edge-parities} relates the sum of the three deviations on an edge to the probability that it is monochromatic.

\begin{lemma}[Deviation and monochromatic edges]
\label{lem:hardness-deviation}
For every probability law $p$ on $\{0,1\}^{2n}$,
\begin{align}
    \mathbb E_{b\sim p}[m(b)]&\le \frac{3}{4}|E|\sqrt{\Delta_G(p)}.
    \label{eq:hardness-deviation-defect}
\end{align}
In particular, the support of $p$ contains a string with at most $\frac{3}{4}|E|\sqrt{\Delta_G(p)}$ monochromatic edges.
\end{lemma}
\begin{proof}
For each edge $e$, write $x_e,y_e,z_e$ for the three deviations $\mu_p(S)+1/3$ in Eq.~\eqref{eq:hardness-moment-deviation}. Let $q_e$ be the probability under $p$ that $e$ is monochromatic. Since $E_e$ takes the values $3$ and $-1$ in Eq.~\eqref{eq:hardness-edge-identity},
\begin{align}
    \mathbb E_{b\sim p}[E_e(b)]&=3q_e-(1-q_e)=4q_e-1,\\
    x_e+y_e+z_e&=1+\mathbb E_{b\sim p}[E_e(b)]=4q_e.
    \label{eq:hardness-deviation-sum}
\end{align}
Summing the second identity over edges gives $4\mathbb E_{b\sim p}[m(b)]$. Applying Cauchy--Schwarz to the $3|E|$ deviations yields
\begin{align}
    4\mathbb E_{b\sim p}[m(b)]
    &=\sum_{e\in E}(x_e+y_e+z_e)\\
    &\le \sqrt{3|E|}\left(\sum_{e\in E}(x_e^2+y_e^2+z_e^2)\right)^{1/2}\\
    &=3|E|\sqrt{\Delta_G(p)}.
\end{align}
The minimum of $m(b)$ on the support of $p$ is at most its expectation.
\end{proof}

The per-correlator normalization makes a constant loss correspond to a bound on the fraction of monochromatic edges. The same inequality gives $O(\sqrt{|E|})$ expected monochromatic edges when the unnormalized sum is bounded by a constant.

We use the hardness gap at the satisfiable end of Max $4$-Colorable Subgraph~\cite{guruswami2013improved}. For any fixed $0<\epsilon_0<1/166$, it is NP-hard to distinguish the following cases.
\begin{enumerate}
    \item[(YES)] $G$ admits a proper $4$-coloring.
    \item[(NO)] Every $4$-coloring of $G$ has more than $\epsilon_0|E|$ monochromatic edges.
\end{enumerate}
This is the $k=4$ case of Theorem~2.9 of Ref.~\cite{guruswami2013improved}, with the unweighted form in Remark~2.6 of that reference. The gap test accepts a valid coloring with at most $\epsilon_0|E|$ monochromatic edges. Counting these edges takes $O(|V|+|E|)$ time.

\subsection{Hardness of approximate moment matching}

\begin{samepage}
\begin{theorem}[Hardness of matching selected moments (formal)]
\label{thm:hardness-moment-matching}
Fix $0<\epsilon_0<1/166$ and let $a_0=4\epsilon_0^2/9$. The input is a graph $G$ with $|E|\ge 1$ together with the exact target value $-1/3$ for each selected moment in Eq.~\eqref{eq:hardness-moment-deviation}.
\begin{enumerate}
    \item \textit{Deterministic setting.} Unless $\mathrm P=\mathrm{NP}$, no deterministic polynomial-time algorithm outputs, on every $4$-colorable $G$, a nonempty explicit list $\mathcal L$ of strings whose empirical law $p_{\mathcal L}$ satisfies $\Delta_G(p_{\mathcal L})<4a_0$. The empirical law is uniform over the list entries, as in Eq.~\eqref{eq:guaranteed-list-sampler}.
    \item \textit{Randomized setting.} Unless $\mathrm{NP}\subseteq\mathrm{RP}$, no randomized polynomial-time sampler has output law $p_G$ satisfying $\Delta_G(p_G)<a_0$ on every $4$-colorable $G$.
\end{enumerate}
\end{theorem}
\end{samepage}
\begin{proof}
It suffices to prove both parts for rational $\epsilon_0$. An algorithm satisfying either bound at a given $\epsilon_0$ also satisfies it at any larger rational value below $1/166$.

Suppose a deterministic algorithm produces such a list on every $4$-colorable graph. By Lemma~\ref{lem:hardness-deviation}, on a YES instance,
\begin{align}
    \frac{1}{|\mathcal L|}\sum_{b\in\mathcal L}m(b)
    &=\mathbb E_{b\sim p_{\mathcal L}}[m(b)]\\
    &\le\frac{3}{4}|E|\sqrt{\Delta_G(p_{\mathcal L})}
      <\frac{3}{4}|E|\frac{4\epsilon_0}{3}
      =\epsilon_0|E|.
\end{align}
Thus the list contains a coloring with fewer than $\epsilon_0|E|$ monochromatic edges. The list has polynomial length, so we can count the monochromatic edges of every valid entry and accept if one passes the gap test. At least one entry passes on a YES instance. Every valid coloring fails the test on a NO instance, giving a polynomial-time decision algorithm for the gap problem.

Now suppose a randomized sampler satisfies the second guarantee. On a YES instance,
\begin{align}
    \mathbb E_{b\sim p_G}[m(b)]
    &\le\frac{3}{4}|E|\sqrt{\Delta_G(p_G)}
      <\frac{3}{4}|E|\frac{2\epsilon_0}{3}
      =\frac{\epsilon_0|E|}{2}.
\end{align}
By Markov's inequality,
\begin{align}
    \Pr_{b\sim p_G}\bigl(m(b)\ge\epsilon_0|E|\bigr)
    &\le\frac{\mathbb E_{b\sim p_G}[m(b)]}{\epsilon_0|E|}<\frac12.
\end{align}
Draw $k$ independent samples and accept if a sample passes the gap test. The probability that all samples fail on a YES instance is less than $2^{-k}$, so even one sample gives success probability greater than $1/2$. On a NO instance the test rejects every sample. This gives a randomized polynomial-time algorithm with one-sided error, implying $\mathrm{NP}\subseteq\mathrm{RP}$.
\end{proof}

\end{document}